\documentclass[aps,prx,reprint,floatfix,amsmath,amssymb,nofootinbib,superscriptaddress]{revtex4-2}
\usepackage{microtype}
\usepackage{graphicx}
\usepackage{array}
\usepackage[colorlinks=true,citecolor=blue!55!black,linkcolor=blue!55!black,urlcolor=blue!55!black]{hyperref}
\usepackage{xcolor}
\usepackage{amsthm}
\newtheoremstyle{runin}{0pt}{0pt}{\itshape}{\parindent}{\bfseries}{.}{ }{\thmname{#1}\thmnumber{ #2}\thmnote{ (#3)}}
\theoremstyle{runin}
\newtheorem{theorem}{Theorem}
\newtheorem{proposition}{Proposition}
\newtheorem{lemma}{Lemma}

\newcommand{\run}[1]{\emph{#1.}\ }
\newcommand{\tit}{Local Filtering Makes Quantum Steering One-Way for Any Given Number of Pairs}
\hypersetup{pdftitle={Local Filtering Makes Quantum Steering One-Way for Any Given Number of Pairs},pdfauthor={Qiu-Cheng Song, Joonwoo Bae}}

\newcommand{\Tr}{\operatorname{Tr}}
\newcommand{\id}{\mathbb I}
\newcommand{\ket}[1]{\lvert #1\rangle}
\newcommand{\bra}[1]{\langle #1\rvert}
\newcommand{\pr}[1]{\ket{#1}\!\langle #1\rvert}
\newcommand{\nab}{n_{A\to B}}
\newcommand{\nba}{n_{B\to A}}
\newcommand{\nbell}{n_{\mathrm{Bell}}}
\newcommand{\Cs}{C_*}
\newcommand{\FN}{\mathsf F}
\newcommand{\LN}{\mathsf L}
\newcommand{\cD}{\mathcal D}
\newcommand{\ew}{w}
\newenvironment{statement}[1]{\par\textbf{#1.}\ \itshape\ignorespaces}{\par}
\makeatletter
\def\l@subsection#1#2{}
\def\l@subsubsection#1#2{}
\def\l@f@section{\addpenalty{\@secpenalty}\addvspace{\z@ plus\p@}}
\newcommand{\backmatter}[1]{\let\savedtocline\addcontentsline\def\addcontentsline##1##2##3{}\section*{#1}\let\addcontentsline\savedtocline}
\makeatother
\begin{document}
\title{\tit}
\author{Qiu-Cheng Song}
\email{songqiucheng@kaist.ac.kr}
\affiliation{Information $\&$ Electronics Research Institute, Korea Advanced Institute of Science and Technology (KAIST), 291 Daehak-ro, Yuseong-gu, Daejeon 34141, Republic of Korea}
\author{Joonwoo Bae}
\email{joonwoo.bae@kaist.ac.kr}
\affiliation{School of Electrical Engineering, Korea Advanced Institute of Science and Technology (KAIST), 291 Daehak-ro, Yuseong-gu, Daejeon 34141, Republic of Korea}
\begin{abstract}
Quantum steering allows two parties to certify entanglement when only one measurement device is trusted. Some entangled pairs allow this in one direction only: Alice can steer Bob, but Bob cannot steer Alice. For two qubits this asymmetry is known to vanish if enough pairs are measured jointly. We show that a local filter on Bob's qubits restores it: For every entangled two-qubit source with white noise and every number of pairs with which Alice can steer Bob, a strong enough filter prevents Bob from steering Alice, whereas Alice can steer Bob as before. The reason is that a trusted Bob can undo the filter and discard the failures, whereas the failures of an untrusted Bob count as results. Behind a fixed filter, which weakens the amplitude of one of two basis states by a factor $r<1$, he can still steer Alice with enough pairs. We determine what he needs for this as $r\to0$. First, the least number of ebits that he must measure jointly is $\log_2\log(1/r)$ to leading order, counted by the zero-error entanglement cost. Second, he needs at least of order $1/r^2$ measurement settings, however many pairs he measures jointly. Third, he needs at least of order $1/r^2$ pairs in total, as does Alice. Blocks of order $\log(1/r)$ pairs reach the last two limits, whereas much smaller blocks need at least of order $1/r^4$ settings and pairs in total, up to powers of $\log(1/r)$. For Bell pairs with $2\%$ white noise and $r=0.01$ Alice can steer with single pairs and two settings. Bob needs at least two pairs per block and at least $105$ settings, and two pairs with $126$ settings are enough. We also extend a recent formula for the zero-error entanglement cost to all entangled two-qubit states. Filters that become stronger from pair to pair can block Bob for all numbers of pairs at once. Communication before the settings are chosen can undo a filter, but for a given number of noisy pairs the complete records that let Bob steer have a total probability of order $r^2$ at most.
\end{abstract}
\maketitle

\section{Introduction}
\label{secintro}

Two parties can certify entanglement even if one of them does not trust the device of the other. The basis for this is quantum steering, a nonclassical correlation with a direction \cite{epr,sch,wiseman,review}. Alice steers Bob if her measurements change the state of his system in a way that no ensemble of predetermined local states can explain \cite{wiseman}. Bob then has to trust his own laboratory but not hers. The direction of steering thus decides whose device may be untrusted, for example in quantum key distribution \cite{branciard}.

The two directions are not equivalent. Some entangled pairs let Alice steer Bob but not Bob steer Alice \cite{bowles14,bowles16,quintino,unlimited}, as experiments have confirmed \cite{handchen,wollmann,tischler}. Most results on such one-way steering concern one pair at a time. Joint measurements on several pairs reveal Bell nonlocality \cite{palazuelos,cabv} and steering \cite{superactivation,hsieh} that single pairs do not show. For every entangled two-qubit state, enough jointly measured pairs allow steering in both directions \cite{superactivation}. The number that is needed depends on the state, and for every $n$ some entangled state allows no steering with $n$ pairs \cite{critical}. Is one-way steering of qubits only an artifact of measuring one pair at a time?

\begin{figure}[t]
\includegraphics{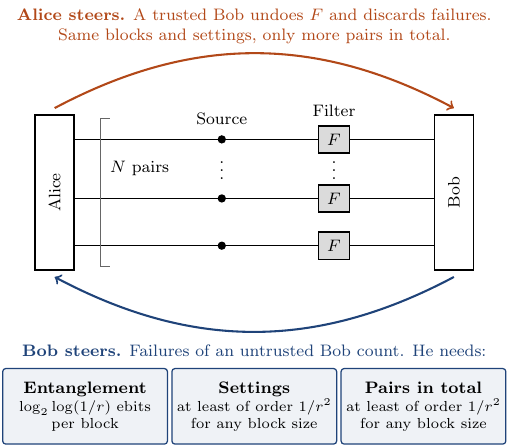}
\caption{Setting. A source emits qubit pairs, and each of Bob's qubits passes the filter $F=\pr0+r\pr1$. A block of $N$ pairs is measured jointly. A trusted Bob can undo the filter and discard the failures. If he is untrusted, his failures count as results, and for sources with white noise he needs the resources at the bottom. Small blocks need more settings and pairs (Fig.~\ref{figtrade}).}
\label{figscheme}
\end{figure}

We study this question for a simple local operation. Bob's qubit passes a filter that transmits $\ket0$ and weakens the amplitude of $\ket1$ by a factor $r$, and the pair is kept only if the qubit gets through (Fig.~\ref{figscheme}). A second filter can undo the change, but for small $r$ it rarely succeeds. If Bob is trusted, he may discard the failures, and the first filter only costs more pairs. If he is untrusted, failures count as results, because his device could hide a classical strategy behind them \cite{quintino,hidden}. A strong filter on one side can therefore make steering one-way. For a single Werner pair behind a filter that is not too strong the steering threshold of projective measurements is known \cite{waves}, and experiments have used filters to reveal steering \cite{pramanik}, to distill it \cite{nery}, and to reverse its direction in tests with three settings \cite{hao}.

We show that for every entangled two-qubit source with white noise a local filter makes steering one-way for any given number of jointly measured pairs with which Alice can steer Bob, if the filter is strong enough for this number. Behind a fixed filter with $r>0$ Bob can steer Alice once he measures enough pairs jointly, and we determine what he needs for this as $r\to0$. He faces three requirements, whereas Alice needs only more pairs in total. Without white noise the same holds unless one pair suffices behind every filter, as for ideal Bell pairs.

\run{Pairs per block} Jointly measured pairs must together contain at least $\log_2\log(1/r)$ ebits to leading order. We count the ebits of a pair by its zero-error entanglement cost $E$, the number of Bell pairs per copy needed to prepare many copies of the source exactly by local operations and classical communication (LOCC). Wang found this cost for isotropic states and mixtures of two Bell states \cite{wangiso}. We extend this result to all entangled two-qubit states.

\run{Settings} Bob needs at least of order $1/r^2$ measurement settings. With fewer settings no number of pairs is enough, so that a larger quantum memory does not help. The reason is that the filter makes $\ket1$ rare: $S$ settings never suffice if his filtered qubit is in $\ket1$ with a probability of at most $1/S$ whatever Alice finds. For Bell pairs with weak white noise a slightly stronger rule is almost exact: With $2\%$ noise and $r=0.01$ the least number is $105$, and $126$ settings suffice on blocks of two pairs.

\run{Pairs in total} Every successful test of steering behind the filter, in either direction, uses at least of order $1/r^2$ pairs in total. This number also suffices, for Bob in blocks of order $\log(1/r)$ jointly measured pairs and with a number of settings of order $1/r^2$. With white noise smaller blocks need more of both, in steps (Fig.~\ref{figtrade}): Blocks of about $[\log(1/r)]^{1/(n+1)}$ pairs, $n=0,1,2,\dots$, need $r^{-2n-2}$ settings and as many pairs in total, up to powers of $\log(1/r)$, if the noise is weak, and we find the exact noise above which a step with $n\geq1$ is higher.

No fixed filter with $r>0$ blocks Bob for all numbers of pairs, but filters that become stronger from pair to pair can do so. For pairs of qubits LOCC before the settings can open both directions or neither. One ebit in total then suffices behind every filter, whereas Werner pairs with at most $0.32$ ebits in total never do. But with white noise the complete records of LOCC on a given number of filtered pairs that let Bob steer have a total probability of order $r^2$ at most.

Bounds on the necessary number of pairs are known for erasure, which destroys Bob's qubit with a fixed probability and records this event in a third level. Strong erasure blocks Bob's steering for any given number of pairs (Proposition~4 of Ref.~\cite{critical}). For one source the number of pairs needed to violate a Bell inequality was shown to grow doubly logarithmically with the inverse survival probability, but the leading coefficient was left open \cite{zwc}. A filter keeps two levels and leaves no record of a loss, so that the arguments for erasure do not apply. Our methods cover both operations and give the coefficient. A companion Letter \cite{comp} asks what sets the direction of one-way steering with single pairs. For two qubits it always comes from local filters on a symmetric state, so that filters are more than an example.

Section~\ref{secresults} states the results (Table~\ref{tabresults}). Sections~\ref{secfew} to \ref{sectime} contain the main ideas and the shorter proofs. The other proofs are in the Appendixes and, for Proposition~\ref{prweak} and Theorem~\ref{thtrade}(c) and (d), in the Supplemental Material \cite{supp} (Secs.~\ref{appweak} to \ref{smremarks}), which also contains extensions.

\section{Setting}
\label{secsetting}

\subsection{Source, noise, and filter}

A source emits independent pairs of qubits in the state $\rho$, one qubit to Alice and one to Bob. We say that the source contains white noise of weight $\nu$ on Bob's side if
\begin{equation}
 \rho\geq\nu\,\rho_A\otimes\frac\id2 ,
 \label{noisedef}
\end{equation}
where $\rho_A$ is Alice's reduced state. Every state of full rank contains some. Our example is the Werner state \cite{werner}
\begin{equation}
 \rho_v=v\pr{\psi^-}+(1-v)\,\frac\id4
 \label{wernerstate}
\end{equation}
with the singlet $\psi^-$ and $\nu=1-v$, entangled for $v>1/3$. A rotation of Alice's qubit turns the singlet into the Bell state $\ket\Phi=(\ket{00}+\ket{11})/\sqrt2$. In calculations we use $\rho_v$ in this form.

Each of Bob's qubits passes the filter
\begin{equation}
 F=\pr0+r\pr1,\qquad 0<r\leq1.
 \label{filter}
\end{equation}
Every invertible filter has this form up to a factor and rotations of the qubit. The basis $\ket0,\ket1$ fixes the orientation of the filter. A small $r$ means a strong filter. The pairs that pass are in the state
\begin{equation}
 \omega=\frac{(\id\otimes F)\,\rho\,(\id\otimes F)}Z,\qquad Z=\Tr[(\id\otimes F^2)\rho].
 \label{omega}
\end{equation}
The other pairs are discarded before any measurement setting is chosen. This step belongs to the preparation, and the rest of the paper concerns the state $\omega$ (Fig.~\ref{figscheme}).

\subsection{Steering with blocks of pairs}
\label{secblocks}

The parties take $N$ filtered pairs as a block. Let Bob be the steering party. He measures the $N$ qubits of a block jointly. Setting $x$ and outcome $b$ correspond to a positive operator $M_{b|x}$ with $\sum_bM_{b|x}=\id$ and prepare
\begin{equation}
 \sigma_{b|x}=\Tr_B[(\id\otimes M_{b|x})\,\omega^{\otimes N}]
 \label{assemblage}
\end{equation}
on Alice's side. The trace of $\sigma_{b|x}$ is the probability of the outcome. Bob steers Alice with these measurements unless there is a local-hidden-state (LHS) model
\begin{equation}
 \sigma_{b|x}=\int p(b|x,\lambda)\,\sigma_\lambda\,d\lambda
 \label{lhs}
\end{equation}
with the same operators $\sigma_\lambda\geq0$ for all settings and with probabilities $p(b|x,\lambda)$.

Let $\nba$ be the smallest $N$ for which some finite set of settings lets Bob steer Alice, and let $\nab$ be the corresponding number for steering by Alice. They are infinite if no number of pairs suffices. Steering is one-way for $N$ pairs if $\nab\leq N<\nba$.

\subsection{Rules of the test}
\label{sectests}

The numbers $\nab$ and $\nba$ count the pairs of one block. A joint measurement on several blocks counts as a measurement on one larger block. An experiment has two more costs. One is the number $S$ of different settings. The other is the total number $M$ of filtered pairs in all blocks, which is fixed before the test. It includes the pairs that a trusted party discards and the blocks in which a device reports a failure.

We call a test of steering successful if it accepts the filtered pairs and rejects every LHS model, each with a probability of at least $2/3$. In an LHS model the hidden states of a block may depend on everything that happened in earlier blocks, but not on the setting of the block.

The events in a block have a fixed order. The filter $F$ acts, and its success is announced. The trusted party may apply filters of its own and announce the results. The setting is chosen, the untrusted device answers, and the trusted party measures. An LHS model and the choice of the setting may depend on the results that the trusted party has announced, and $S$ is the largest number of settings for one such result. Communication from the trusted to the untrusted party cannot create steering \cite{gallego}, and all lower bounds below cover such tests.

\run{Failures} As usual for steering with many pairs \cite{superactivation}, a device answers only after it has received its setting, and a failure counts as a result. If Bob's device were allowed to filter its qubits and to report failures before the setting is chosen, it could undo the filter $F$ in advance. Only the total number of pairs would then grow, as it does for Alice. For single pairs this effect of an early filter is known as hidden nonlocality \cite{popescu,gisin,hidden} and hidden steering \cite{quintino,pramanik}. Our statements about an untrusted Bob refer to devices that answer after the setting, with two exceptions: Theorem~\ref{thtotal} holds in both cases, and Theorem~\ref{thheralded} is about LOCC before the setting.

Throughout, $\log$ is the natural logarithm, and $x_+=\max(x,0)$. The filter on a block is $\FN=F^{\otimes N}$. Unless stated otherwise, projectors $\lambda$ project on pure states, and $\int d\lambda$ is the uniform average over all of them.

\section{Results}
\label{secresults}

Proposition~\ref{prfew} is the basic statement: For any given number of pairs a strong enough filter blocks Bob, whereas Alice can steer him as without it. Theorems~\ref{thpairs} to \ref{thtrade} state what an untrusted Bob needs to overcome a filter. Theorems~\ref{thgrowing} to \ref{thheralded} concern filters that grow from pair to pair, other filters and larger systems, and LOCC before the settings. Table~\ref{tabresults} compares the two directions.

\begin{table*}[t]
\caption{Resources for steering behind the filter, for entangled two-qubit sources with white noise. Rows 1 to 4 concern successful tests (Sec.~\ref{sectests}) as $r\to0$. Alice needs only more pairs in total. For Bob each row limits one resource and leaves the others free. Row 4 leaves out constant factors of the block size and powers of $\ell$. Rows 5 and 6 concern the state of one block. In row 5 Bob may measure any number of its pairs. In row 6 LOCC acts before the setting is chosen and has to let Bob steer with a nonzero probability, and $0.32$ holds for Werner pairs. Here $\ell=\log(1/r)$, no $c$ depends on $r$, and $y$ is the number of Eq.~\eqref{ydef}. For weak noise, $h_*<1$ [below Eq.~\eqref{accuracy}], $\log_2\ell+O(1)$ in row 1 and $c_{\rm b}\,j\,2^{jE}$ in row 5 are enough.}
\label{tabresults}
\begin{ruledtabular}
\begin{tabular}{@{}llllll@{}}
Resource & Alice needs & Bob fails with & Bob can succeed with & Theorem & Proof in\\ \hline
Ebits per block & as without filter & less than $\log_2\ell-O(1)$ & $\log_2\ell+\log_2\log_2\ell+O(1)$ & \ref{thpairs} & \ref{seccost}, \ref{secmore}, \ref{appcodes}, \ref{appstock}\\
Settings & as without filter & at most $\frac\nu{2-\nu}\,r^{-2}$ & $c_0\,r^{-2}$ & \ref{thsettings}, \ref{thtrade}(a) & \ref{secshare}, \ref{appone}\\
Pairs in total & of order $r^{-2}$ & less than $c\,r^{-2}$ & $c_0\,r^{-2}$ in blocks of $c_0\ell$ pairs & \ref{thtotal}, \ref{thtrade}(a) & \ref{secproduct}, \ref{appone}\\
Both, in blocks of $\ell^{1/(n+1)}$ & as above & less than $r^{-2n-2}$ & $c_n\,r^{-2n-2}$ if $(1+y)^{n+1}<2$ & \ref{thtrade}(b)--(d) & \ref{appsmall}, \ref{strongnoise}\\ \hline
$\log(1/r_j)$ of filter $j$ & no condition & at least $c_{\rm a}\,j\,2^{jE}$ & at most $c_{\rm c}\,2^{jE}$ & \ref{thgrowing} & \ref{appgrowing}\\
Ebits, LOCC first & as for Bob & at most $0.32$ & $1$ & \ref{thheralded} & \ref{appsplit}\\
\end{tabular}
\end{ruledtabular}
\end{table*}

\subsection{The trusted side can undo the filter}

Suppose first that Alice steers and Bob is trusted. Any filter of Bob's maps the hidden states $\sigma_\lambda$ to other hidden states and thus preserves an LHS model. The filter $rF^{-1}=r\pr0+\pr1$ restores the source state with the probability $p=r^2/Z$. Alice can therefore steer Bob with $\omega$ if and only if she can do so with $\rho$ \cite{bowles16,quintino,ku}. She needs blocks of the same size, $\nab(\omega)=\nab(\rho)$, and the same settings. Bob undoes the filter pair by pair before the settings are chosen, and the pairs that pass form the blocks. Only the total number of pairs thus grows, by a factor of order $1/p$.

\subsection{Pairs per block}
\label{secebits}

Now Bob steers and Alice is trusted. A strong filter blocks him for every given number of pairs.

\begin{proposition}[One-way steering]
\label{prfew}
Let the source contain white noise of weight $\nu>0$, and let $N\geq1$. If
\begin{equation}
 r\leq\Bigl(\frac\nu8\Bigr)^{N2^N},
 \label{few}
\end{equation}
then Bob cannot steer Alice with $N$ pairs. If $N\geq\nab$, which does not depend on the filter, Alice can steer Bob, and steering is one-way for $N$ pairs.
\end{proposition}

All pairs from an entangled source nevertheless stay entangled, because the filter can be undone. The bound in Eq.~\eqref{few} holds for all sources with the same noise. For a given source the number of pairs depends on the entanglement. We count it by the zero-error entanglement cost $E$, the number of Bell pairs, or ebits, needed per copy to prepare many copies of $\rho$ exactly by LOCC \cite{yue}.

\begin{theorem}[Pairs]
\label{thpairs}
Let $\rho$ be an entangled two-qubit state with the zero-error entanglement cost $E$. We call $\rho$ exempt if some outcome of a measurement on Bob's qubit leaves Alice's qubit in a pure state. For exempt sources $\nba=1$ behind every invertible filter. For all others $0<E<1$ and
\begin{equation}
 \lim_{r\to0}\frac{\nba}{\log_2\log(1/r)}=\frac1E
 \label{law}
\end{equation}
for every orientation of the filter.
\end{theorem}

The leading term of $\nba$ thus grows by $1/E$ pairs, that is, by one ebit, each time $r$ is squared. The cost $E$ has a closed formula. For isotropic states, which include Werner pairs up to a local rotation, and for mixtures of two Bell states, also for several pairs with different parameters, it is due to Wang \cite{wangiso}. With the normal form of two-qubit states under local filters \cite{kent,vdd} it extends to all of them (direct proof in Sec.~\ref{seccost}).

\begin{theorem}[Ebits]
\label{thebits}
Let $\rho$ be an entangled two-qubit state, and let $w_1\geq w_2\geq w_3\geq w_4$ be the square roots of the eigenvalues of $\rho\,(\sigma_y\otimes\sigma_y)\rho^*(\sigma_y\otimes\sigma_y)$, where $\rho^*$ is the complex conjugate in the product basis $\ket{kl}$. With the concurrence $C=w_1-w_2-w_3-w_4$ \cite{wootters} the zero-error entanglement cost of $\rho$ is
\begin{equation}
 E=\log_2(1+\Cs),\qquad\Cs=\frac{C}{w_1+w_2+w_3+w_4}.
 \label{cost}
\end{equation}
For every $N$ the least number of Bell pairs from which LOCC prepares $N$ copies of $\rho$ exactly is $\lceil NE\rceil$. For one copy each of entangled two-qubit states $\rho_1,\dots,\rho_N$ it is $\lceil E(\rho_1)+\dots+E(\rho_N)\rceil$.
\end{theorem}

For the Werner state $\Cs=C=(3v-1)/2$. To leading order a block then needs $1.02\log_2\log(1/r)$ pairs for $v=0.98$ and $3.1\log_2\log(1/r)$ pairs for $v=1/2$, where a pair contains only $0.32$ ebits. The corrections to Eq.~\eqref{law} are of lower order: With $\ell=\log(1/r)$
\begin{equation}
 -O(1)\leq E\,\nba-\log_2\ell\leq\log_2\log_2\ell+O(1)
 \label{accuracy}
\end{equation}
(Sec.~\ref{secupper} and Appendix~\ref{appstock}). For weak noise, namely if $h_*<1$, the right side is $O(1)$ as well (Appendix~\ref{appcodes}). Here $h_*$ is the entropy in bits of the most entangled state $\rho_*$ that local filters can make from one pair, a mixture of Bell states. For $\rho_v$ it is below one if $v\geq0.748$.

The exempt sources are the entangled sources whose kernel contains a product vector, for example ideal Bell pairs. If an outcome leaves Alice's qubit in a pure state, only this state can serve it as a hidden state. Outcomes close to this one need other hidden states. These differ for outcomes at different distances, so that with many such settings the required weights add up to more than the total, however rare the outcomes are \cite{song,boundary}. With white noise of any weight no outcome leaves a pure state. Of the states $\rho_v$ thus only the singlet is exempt.

Theorem~\ref{thebits} is of interest beyond steering. The usual entanglement cost, which allows an error that vanishes for many copies, equals the entanglement of formation for two qubits according to recent work \cite{lin,dong}, which we do not use here, and is then a function of $C$ alone \cite{wootters}. The zero-error cost is in general larger. It depends on $\Cs$, the largest concurrence that local filters can reach or approach \cite{kent,vdd}. Invertible filters do not change it, so that $\rho$ and $\omega$ have equally many ebits.

\subsection{Settings}

\begin{theorem}[Settings]
\label{thsettings}
Let Bob's filtered qubit be in $\ket1$ with a probability of at most $1/S$ whatever Alice finds when she measures her qubit, that is, let
\begin{equation}
 S\,\langle1|\omega|1\rangle\leq\omega_A
 \label{settings}
\end{equation}
as operators on Alice's qubit, whose reduced state is $\omega_A$. Then Bob cannot steer Alice with $S$ settings, however many pairs he measures jointly. If the source contains white noise of weight $\nu$, Eq.~\eqref{settings} holds for
\begin{equation}
 (S-1)\,r^2\leq\frac\nu{2-\nu} .
 \label{whitesettings}
\end{equation}
\end{theorem}

Behind a strong filter Bob thus needs at least of order $1/r^2$ settings. The pairs of a block may be in different states, whatever has produced them, but have to be independent (Sec.~\ref{smsettings}). The number $1/S$ is optimal: If Bob's qubit of a Bell pair loses its excitation $\ket1$ with a probability below $1-1/S$, $S$ settings suffice (Sec.~\ref{secreach}). White noise is not necessary: With the operators $\rho_{kl}=\langle k|\rho|l\rangle$ on Alice's qubit Eq.~\eqref{settings} reads $(S-1)\,r^2\rho_{11}\leq\rho_{00}$, so that Bob needs at least of order $1/r^2$ settings if $\rho_{00}$ is invertible. If the source is entangled and $\rho_{00}$ is singular, two settings on single pairs suffice for small $r$ (Sec.~\ref{smremarks}).

With white noise of weight $\nu<\frac23$ Bob cannot steer Alice with $S$ settings even if only $(S-1)\,r^2\leq\nu/(2-3\nu)$ (Sec.~\ref{smsettings}). For $\rho_v$ with weak noise this limit is almost exact. For $\nu\to0$ the least number of settings is $1+\nu/(2r^2)$, up to rounding and a relative error that tends to zero, if $r\leq\nu^{1/2}$ and $\log(1/r)$ is small compared with $1/\nu^2$. Blocks of order $\log(1/r)$ pairs are enough for this, as are blocks of a fixed number $N$ of pairs if $r$ is large compared with $\nu^{(N+1)/2}$ (Sec.~\ref{smsettings}). Behind much stronger filters small blocks need many more settings (Theorem~\ref{thtrade}). As an example let $v=0.98$. For $r=0.1$ two settings fail with any number of pairs, whereas three suffice, even with single pairs. For $r=0.01$ Bob cannot steer Alice with $104$ settings, however many pairs he measures jointly, but he can with $105$ settings on blocks of $107$ pairs and with $126$ settings on blocks of two pairs (Secs.~\ref{secreach} and \ref{smsettings}).

\subsection{The total number of pairs}
\label{sectimeprice}

\begin{theorem}[Total number of pairs]
\label{thtotal}
Let the source be an entangled two-qubit state $\rho$, and let $C(\omega)=rC(\rho)/Z$ be the concurrence of a filtered pair. Every successful test of steering, by Alice or by Bob, uses in total at least
\begin{equation}
 \frac{\log(9/8)}{\log\bigl[2/\bigl(1+\sqrt{1-C(\omega)^2}\,\bigr)\bigr]}\simeq\frac{0.47}{C(\omega)^2}
 \label{totalbound}
\end{equation}
filtered pairs, where the approximation holds for small $C(\omega)$. As $r\to0$ this number grows in proportion to $1/r^2$. The bound also holds if the devices may report failures before the settings are chosen.
\end{theorem}

Behind a strong filter the pairs have a concurrence of order $r$, so that a few of them cannot be distinguished from separable pairs. Alice reaches the order $1/r^2$ with blocks of $\nab$ pairs: A trusted Bob undoes the filter on each pair before the setting is chosen, divides the pairs that pass into blocks for a test of the source with smaller errors, and rejects if too few pass. For an untrusted Bob the total number of pairs depends on the size of his blocks and on the noise, which enters through a single number $y$. For an entangled source of full rank let $y^2$ be the largest number for which
\begin{equation}
 \rho_{11}\geq(1-y^2)\,\rho_{10}\,\rho_{00}^{-1}\rho_{01}+y^2\,\rho_{01}\,\rho_{00}^{-1}\rho_{10} .
 \label{ydef}
\end{equation}
For $y=0$ this inequality says that $\rho$ is nonnegative, and for $y=1$ that its partial transpose is. Hence $0<y<1$ \cite{ph}. For $\rho_v$ we have $y=(1-v)/(2v)$ for every orientation.

\begin{theorem}[Trade-off]
\label{thtrade}
Let $\rho$ be an entangled two-qubit state of full rank, let $y$ be its number in Eq.~\eqref{ydef}, let $n\geq1$ be an integer, and put $\ell=\log(1/r)$. There are constants $c_0$ and $c_n$, which depend on $\rho$ and on the orientation of the filter but not on $r$, such that for all sufficiently small $r$ the following holds for successful tests of steering by Bob.\\
(a) There is such a test with at most $c_0\ell$ pairs per block, $c_0r^{-2}$ settings, and $c_0r^{-2}$ pairs in total.\\
(b) Every such test with at most $\ell^{1/n}/c_n$ pairs per block needs more than $r^{-2n-2}/\ell^{c_n}$ settings and more than this number of pairs in total.\\
(c) If $(1+y)^{n+1}<2$, there is such a test with at most $c_n\ell^{1/(n+1)}$ pairs per block, $c_nr^{-2n-2}$ settings, and $c_nr^{-2n-2}$ pairs in total.\\
(d) If $(1+y)^{n+1}>2$, every such test with at most $[\ell/(c_n\log\ell)]^{1/n}$ pairs per block needs more than $r^{-2n-4}/\ell^{c_n}$ settings and more than this number of pairs in total.
\end{theorem}

\begin{figure}[t]
\includegraphics[width=\columnwidth]{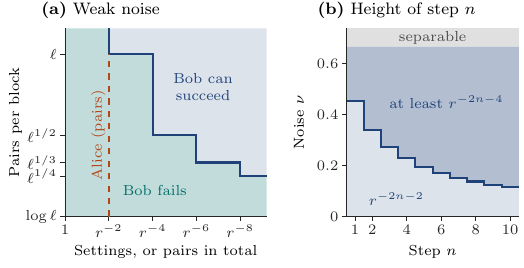}
\caption{Trade-off as $r\to0$ (Theorem~\ref{thtrade}): In smaller blocks Bob needs more settings and more pairs in total. Here $\ell=\log(1/r)$. (a) Weak noise, with $(1+y)^{n+1}<2$ for the steps shown. Bob has a successful test in the light blue area and none in the teal one. Alice's pairs in total stay of order $r^{-2}$ in smaller blocks (dashed line). Constant factors of the block size and powers of $\ell$ in the other numbers are left out. (b) Height of step $n$ for $\rho_v$. On the line, where $(1+y)^{n+1}=2$, the height is open.}
\label{figtrade}
\end{figure}

With blocks of order $\log(1/r)$ pairs Bob thus needs as few pairs in total as Alice, up to a constant factor. Part (a) holds for every entangled two-qubit source, because Alice can add a little white noise to her qubits, which gives the source full rank and leaves it entangled. With the smallest blocks, those of Theorem~\ref{thpairs}, the numbers of settings and of pairs grow faster than every power of $1/r$ if the source has full rank [part (b)].

In between the trade-off for such a source has steps [Fig.~\ref{figtrade}(a)]. Step $n$ lies at blocks of about $\ell^{1/(n+1)}$ pairs. By its height we mean the number of settings, or of pairs in total, that such blocks need, up to powers of $\ell$. If $(1+y)^{n+1}<2$, the height is $r^{-2n-2}$, the least one that part (b) allows. If $(1+y)^{n+1}>2$, it is at least $r^{-2n-4}$. For $\rho_v$ the change occurs at the noise $\nu=0.45$, $0.34$, and $0.27$ for $n=1$, $2$, and $3$ and at about $2\log2/n$ for large $n$ [Fig.~\ref{figtrade}(b)]. Every fixed amount of noise thus raises all steps but finitely many.

For strong noise the steps rise further. As $y\to1$, which for $\rho_v$ is the limit $v\to\frac13$ of separable pairs, the exponent of $1/r$ at every step with $n\geq1$ diverges like $1/(1-y)$, up to a constant factor (Sec.~\ref{strongnoise}).

\subsection{All numbers of pairs at once}
\label{secgrowing}

By Theorem~\ref{thpairs} no single filter with $r>0$ blocks Bob for all numbers of pairs. Filters that become stronger from pair to pair can do so.

\begin{theorem}[All numbers of pairs]
\label{thgrowing}
Let $\rho$ be an entangled two-qubit state that is not exempt, let $E$ be its zero-error entanglement cost, and let pair $j=1,2,\dots$ of a block pass a filter with the parameter $r_j$ and any orientation. The constants depend only on $\rho$.\\
(a) There is a constant $c_{\rm a}$ such that Bob cannot steer Alice with any number of pairs of the block if
\begin{equation}
 \log\frac1{r_j}\geq c_{\rm a}\,j\,2^{jE}\quad\text{for all }j .
 \label{growing}
\end{equation}
(b) If $h_*<1$ [see below Eq.~\eqref{accuracy}], there is a constant $c_{\rm b}>0$ such that Bob can steer Alice with finitely many pairs of the block if $\log(1/r_j)\leq c_{\rm b}\,j\,2^{jE}$ for all but finitely many $j$.\\
(c) Whatever $h_*$ is, he can do so if $\log(1/r_j)\leq c_{\rm c}\,2^{jE}$ for all but finitely many $j$ with a constant $c_{\rm c}<(1-2^{-E})/2$.
\end{theorem}

For weak noise ($h_*<1$) $j2^{jE}$ is thus the critical growth, up to a constant factor (Appendix~\ref{appgrowing}). Alice can still steer Bob with the first $\nab$ pairs of each block, however many pairs follow. This concerns one block. Against joint measurements on several blocks the filters must grow along the whole sequence.

\subsection{Filters of finite strength}
\label{secfinite}

\begin{proposition}[One and two pairs]
\label{prweak}
Let the source be $\rho_v$ with $\nu=1-v$, and let $0<\epsilon<1$. There are constants $c,c'>0$ such that the following holds for all sufficiently small $\nu$. With single pairs Bob cannot steer Alice if $r\leq(1-\epsilon)\,\nu/\sqrt2$, whatever he measures, but he can if $r\geq(1+\epsilon)\,\nu/\sqrt2$. With blocks of two pairs he cannot steer her if $r\leq c\,\nu^{3/2}/\sqrt{\log(1/\nu)}$, whatever he measures, but he can if $r\geq c'\nu^{3/2}/\sqrt{\log(1/\nu)}$.
\end{proposition}

\begin{figure*}[t]
\includegraphics{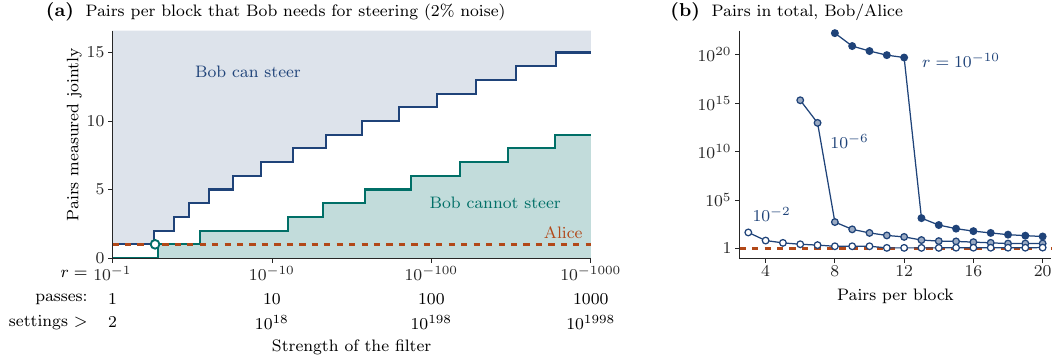}
\caption{Example with $2\%$ white noise, source $\rho_v$ with $v=0.98$. (a) Bob needs more pairs per block behind stronger filters, Alice always one (dashed line). On and below the teal steps he cannot steer, on and above the blue steps he can, and between them these two bounds do not decide. The circle marks $r=\nu/\sqrt2$, the limiting form of the threshold for one pair and weak noise. The rows below the axis give the equivalent number of passes through a filter with $r=0.1$ and the number of settings that Bob must exceed (Theorem~\ref{thsettings}). (b) Total number of pairs in explicit tests of Bob's (circles, Sec.~\ref{smnumbers}) divided by the number in Alice's test with one pair per block (dashed line), for three filters. In larger blocks than shown a simpler test reaches ratios below two for each of them (see text). The circles are not lower bounds.}
\label{figexample}
\end{figure*}

Section~\ref{appweak} contains the proof. As an example with fixed noise we take $v=0.98$, that is, $2\%$ white noise [Fig.~\ref{figexample}(a) and Table~\ref{tabthresholds}]. Alice can steer with one pair per block, because $v>1/2$ \cite{wiseman}. For $3.6\times10^{-3}\leq r\leq1.2\times10^{-2}$ Bob needs exactly two pairs, that is, $\nab=1$ and $\nba=2$ (Sec.~\ref{appweak}). Behind stronger filters this number grows slowly: Ten pairs per block suffice even at $r=1.1\times10^{-63}$. The number of settings grows much faster: Alice needs only two, because $v>1/\sqrt2$, but Bob at least $105$ at $r=10^{-2}$ and, by Theorem~\ref{thsettings}, more than $10^6$ at $r=10^{-4}$.

Figure~\ref{figexample}(b) shows the total number of pairs in explicit tests of Bob's, divided by the number in a test of Alice's. For the two stronger filters it falls by more than ten orders of magnitude where the blocks become large enough for tests that use outcomes with a single qubit in $\ket1$. Our tests of this kind need $3$, $8$, and $13$ pairs per block for $r=10^{-2}$, $10^{-6}$, and $10^{-10}$, in line with the order $\log(1/r)$ in Theorem~\ref{thtrade}(a). For the three filters a simpler test needs at most $1.6/r^2$, $2.6/r^2$, and $4.4/r^2$ pairs in total, in blocks of $30$, $80$, and $130$ pairs (Sec.~\ref{smnumbers}). Alice's test, which is not optimized, uses $2.5/r^2$. In these tests the two directions thus differ in the total number of pairs by less than a factor of two, although $r$ covers eight orders of magnitude. Both need at least $0.125/r^2$ [Eq.~\eqref{totalbound}].

\begin{table}[t]
\caption{Bounds on the thresholds of $r$ for blocks of $N$ pairs with the source $\rho_v$ and $v=0.98$. Bob cannot steer Alice for $r\leq r_{\rm no}$, and he can for $r\geq r_{\rm yes}$. All entries are rounded to the safe side (Secs.~\ref{appweak} and \ref{smnumbers}).}
\label{tabthresholds}
\begin{ruledtabular}
\begin{tabular}{@{}cll@{}}
$N$ & \multicolumn{1}{c}{$r_{\rm no}$} & \multicolumn{1}{c}{$r_{\rm yes}$}\\ \hline
1 & $1.2\times10^{-2}$ & $1.5\times10^{-2}$\\
2 & $2.8\times10^{-4}$ & $3.6\times10^{-3}$\\
3 & $2.3\times10^{-13}$ & $1.1\times10^{-3}$\\
4 & $1.6\times10^{-21}$ & $9.1\times10^{-5}$\\
5 & $3.2\times10^{-39}$ & $2.0\times10^{-6}$\\
6 & $1.5\times10^{-75}$ & $3.1\times10^{-9}$\\
8 & $2.3\times10^{-303}$ & $1.2\times10^{-22}$\\
10 & $1.0\times10^{-1218}$ & $1.1\times10^{-63}$\\
\end{tabular}
\end{ruledtabular}
\end{table}

\subsection{Other operations and larger systems}
\label{secbeyond}

For sources that are not exempt the lower bound of Theorem~\ref{thpairs} extends to all local operations on Bob's side that nearly break entanglement \cite{hsr}, with the number $q$ of Eq.~\eqref{q} in place of $r^2$. For erasure Theorem~\ref{thpairs} holds with the survival probability $\eta$ in place of $r$ (Appendix~\ref{appgeneral} and Sec.~\ref{smremarks}). For sources that are not exempt the least number of pairs that violate a Bell inequality obeys Eq.~\eqref{law} with the same constant, even for measurements with two outcomes (Sec.~\ref{bellsection}). This settles the open coefficient of Ref.~\cite{zwc}, which is $1/\log_2(5/4)\simeq3.1$ for the erased state studied there. If the qubits of both parties are filtered, $\nab$ depends only on Alice's filter and $\nba$ only on Bob's.

\begin{theorem}[All filters]
\label{thgeneral}
Let Alice and Bob hold systems of any finite dimension, $d$ for Bob's, and let Bob use filters $F_r$ with a limit $F_0\neq0$ and $\|F_r-F_0\|\leq r$. Let the source $\rho$ be entangled and contain white noise on Bob's side, $\rho=(1-\nu)\rho'+\nu\rho_A\otimes\id/d$ with any $\nu>0$ so small that the state $\rho'$ still contains some. Let $\omega_0$ and $\omega_0'$ be the normalized states that $F_0$ makes from $\rho$ and $\rho'$.\\
(a) If Bob can steer Alice with $N$ pairs in the state $\omega_0$, then for all sufficiently small $r$ he can do so with $N$ pairs behind $F_r$ and a number of settings that does not depend on $r$. If he cannot steer her with $N$ pairs in the state $\omega_0'$, then for all sufficiently small $r$ he cannot do so with $N$ pairs behind $F_r$.\\
(b) If $\omega_0'$ is separable, $\liminf_{r\to0}\nba/\log_2\log(1/r)\geq1/E$ with the zero-error entanglement cost $E$ of $\rho$. There is then a constant $c>0$ such that Bob needs at least $c/r^2$ settings, however many pairs he measures jointly, and that every successful test of steering, by Alice or by Bob, uses at least $c/r^2$ pairs in total.\\
(c) For $F_r=\pr0+r(\id-\pr0)$ and isotropic states of two $d$-level systems with the overlap $1/d<f<1$ with a maximally entangled state, Eq.~\eqref{law} holds with their zero-error entanglement cost $E=\log_2(df)$ \cite{wangiso}.
\end{theorem}

Behind strong filters $N$ pairs thus suffice if they do so behind $F_0$, and they fail if they would fail there even with a little less noise. For the filter of part (c) $\nba$ is of order $\log\log(1/r)$ for all distillable sources with white noise. If Bob holds a qubit and $r$ is the parameter of the filter in Eq.~\eqref{filter}, white noise is not necessary: For every entangled source either one pair allows steering behind every filter, or $\nba$ is of order $\log\log(1/r)$ and Bob needs at least of order $1/r^2$ settings. Entangled sources with a positive partial transpose belong to the second kind (Sec.~\ref{qubitsection}). For single pairs of any finite dimension Theorem~1 of Ref.~\cite{comp} gives the exact condition under which some invertible filter blocks Bob.

\subsection{Communication before the settings}
\label{secsplit}

Now let the parties apply LOCC to a block before the settings are chosen, jointly on all qubits of each party. They may discard the block. A branch is a complete record of their results, including those that a party keeps to itself, so that one operator $A\otimes B$ acts on the state of the block. We say that LOCC lets a party steer if for some operation the branches in which this party can steer have together a nonzero probability. LOCC can reveal steering and nonlocality that a state does not show by itself \cite{hidden,quintino}, above all on several pairs \cite{peres,masanes}. It can undo $\FN$, and a constant number of ebits then suffices.

\begin{theorem}[LOCC before the settings]
\label{thheralded}
(a) Let $\rho_1,\dots,\rho_N$ be entangled two-qubit states with $E(\rho_1)+\dots+E(\rho_N)>\log_2[2-3/(2^N+2)]$, for example with one ebit in total. Then local filters, one on the $N$ qubits of each party, can leave a pair of qubits with which Alice can steer Bob and Bob can steer Alice.\\
(b) Let $N$ qubits of Bob's be in any joint state with a system of Alice's, and let white noise replace them independently with the probabilities $\nu_1,\dots,\nu_N$. If $\prod_i\max(1,2-\frac32\nu_i)\leq\frac54$, that is, if Werner pairs with these weights of noise together contain at most $\log_2\frac54\simeq0.32$ ebits, then in every branch of LOCC neither party can steer the other and no Bell inequality is violated, whatever the parties measure. For steering the constant $\frac54$ is optimal.\\
(c) If LOCC on one copy each of two-qubit states $\rho_1,\dots,\rho_N$ lets one party steer the other, then local filters, one on the $N$ qubits of each party, can leave a state with which each party can steer the other.\\
(d) Let the source be an entangled two-qubit state that is not exempt. For every LOCC operation on $N$ filtered pairs the branches in which Bob can steer Alice have together at most the probability $c_Nr^2$, where $c_N$ depends only on $N$ and the source.
\end{theorem}

By part (a) $\lceil1/E\rceil$ pairs per block suffice for every entangled state of two qubits and behind every invertible filter. The requirement of Theorem~\ref{thpairs} therefore comes from the rule that late failures count as results. The total number of pairs, including the blocks that do not pass, is still at least of order $1/r^2$ (Theorem~\ref{thtotal}).

The probability in part (d) is at most $r^2\mathrm e^{c2^{NE}}$ for all $N$ and $r$, where $c$ depends only on the source, and for every sufficiently large $N$ a measurement of Bob's reaches the order $r^2$ (Sec.~\ref{smremarks}). A probability of $r^{2-\epsilon}$ with a fixed $0<\epsilon<2$ thus requires at least $\log_2\log(1/r)-O(1)$ ebits per block, about as many as without LOCC [Eq.~\eqref{accuracy}].

Part (c) rests on a symmetry, which the companion Letter uses for single pairs \cite{comp}. An exempt pair suffices in both directions. Every other entangled state of two qubits is a mixture of Bell states behind local filters \cite{kent,vdd}, and such a mixture does not change if the parties are exchanged. With independent qubit pairs, however many, one-way steering thus always comes from local filters on a symmetric state. LOCC can undo these filters, but by part (d) this rarely succeeds if Bob's filter is strong. Larger systems differ. For every $N$ there are bound entangled states of two three-level systems with which one party can steer, whereas no LOCC on $N$ pairs enables the other [Theorem~4(b) of Ref.~\cite{comp}].

For $N=1$ part (b) covers all states with white noise of weight $\frac12$ on a qubit of Bob's. For steering by the party with the noisy qubit and without LOCC this was known, because such noise makes all measurements on a qubit compatible \cite{zhangw,renner}, which excludes steering \cite{quintino14,uola14}, and for one Werner pair it is shown for both directions in the companion Letter \cite{comp}. Parts (a) and (b) then give the exact threshold $v=\frac12$. That the noise is white matters, because every entangled mixture of two Bell states violates a Bell inequality \cite{hhhchsh}, however small its cost is. The best constant for Bell inequalities is open. For one Werner pair local models behind all filters were known for $v\leq0.3656$ \cite{hirsch16}.

\begin{figure}[t]
\includegraphics[width=\columnwidth]{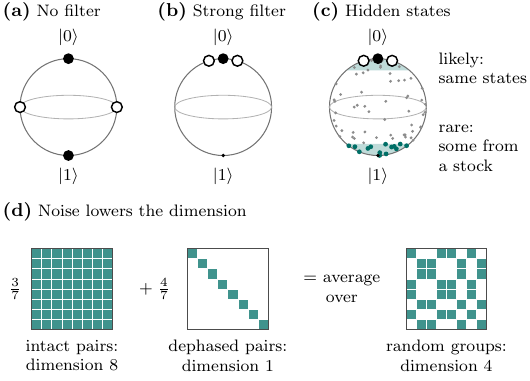}
\caption{Why few pairs fail (schematic). (a)--(c) Pure states of one of Bob's qubits at the source that correspond to the outcomes of two measurements (filled and open circles). (b) A strong filter moves all likely outcomes close to $\ket0$. The small dot marks an outcome with a probability of order $r^2$. (c) Random hidden states (gray dots) within the error $\varepsilon$ that the noise allows (cap) serve the rare outcome. The likely outcomes differ by less than the noise. (d) Coherence between the eight basis strings of three Bell pairs. A mixture of intact and dephased pairs is also an average over random groups of four strings, with dimension four instead of eight (Sec.~\ref{seccost}).}
\label{figmech}
\end{figure}

\section{Why few pairs fail}
\label{secfew}

\subsection{One rule behind all results}
\label{secrule}

Trace Bob's joint measurement back through the filter to the source (Fig.~\ref{figmech}). If the measurement is refined to outcomes of rank one, each outcome corresponds to a pure state of his qubits at the source, and each measurement to an ensemble of such states. For one qubit the outcome $\alpha\ket0+\beta\ket1$ corresponds to $\alpha\ket0+r\beta\ket1$ before the filter. A strong filter thus moves almost all outcomes of all measurements close to $\ket0$. Outcomes that are clearly different from $\ket0$ are rare, with a probability of order $r^2$.

White noise hides both kinds of outcomes. Likely outcomes differ by less than the noise, so that the same hidden states serve them with slightly different probabilities. A rare outcome needs hidden states close to its own state. Consider a class of rare outcomes with the total probability $w$ that correspond to arbitrary pure states in a space of dimension $K$. A random hidden state in this space is close enough to a given one with a probability of about $\varepsilon^{K-1}$, where $\varepsilon$ is the error that the noise allows. The same random hidden states, which we call a stock, can serve all measurements at once. Noise therefore conceals the class if $w\ll\varepsilon^{K-1}$, that is, if
\begin{equation}
 K\log\frac1\varepsilon\lesssim\log\frac1w .
 \label{rule}
\end{equation}
Bob can steer only if he uses a class of outcomes that violates this relation. In the cases that we can solve, a violation by a constant factor is also sufficient.

The three requirements follow from this rule. The first one concerns tests that use all dimensions. The noise lowers the dimension of $N$ pairs from $2^N$ to about $K=2^{NE}$ (Sec.~\ref{seccost}), and $\log(1/\varepsilon)$ is of order $N$. To use all these dimensions Bob needs outcomes in which a fixed share of his $N$ qubits is in $\ket1$. Their $\log(1/w)$ is of order $N\log(1/r)$. The factors $N$ cancel, and $2^{NE}$ has to reach the order of $\log(1/r)$. This gives Theorem~\ref{thpairs} and is the origin of the double logarithm. The other two requirements concern outcomes in which exactly $k$ of Bob's qubits are in $\ket1$. They have a probability of order $N^kr^{2k}$, lie in a space whose dimension is of order $N^k$, and become useful once $N^k$ exceeds a multiple of $\log(1/r)$. A test must wait for these outcomes. Up to logarithms it therefore needs of order $r^{-2k}$ blocks, and it also needs as many settings, because one hidden state can serve only a few settings. For $k=1$ this gives blocks of order $\log(1/r)$ pairs and a total number of order $1/r^2$, and for larger $k$ the steps of Theorem~\ref{thtrade}.

\subsection{Hidden states for one block}
\label{secblock}

The following statement leads to Proposition~\ref{prfew} and to the lower bound in Theorem~\ref{thpairs}.

\begin{lemma}[One block]
\label{leblock}
Put $D=2^N$, and let $N$ pairs of qubits be in the state
\begin{equation}
 (1-\delta)\,\tau+\delta\,\tau_A\otimes\frac\id D,\qquad0<\delta<1,
 \label{noisy}
\end{equation}
where $\tau$ is a mixture of pure states of Schmidt rank at most $K$ with $2\leq K\leq D$, and $\tau_A$ is its reduced state on Alice's side. Then Bob cannot steer Alice behind the filter $\FN=F^{\otimes N}$ if
\begin{equation}
 Nr^2\leq\frac{\varepsilon^{K+2}}{[2K(K+1)]^3},\qquad\varepsilon=\frac{K\delta}D .
 \label{block}
\end{equation}
\end{lemma}

If the source contains white noise of weight $\nu$, $N$ pairs are in such a state with $K=D$ and $\delta=\nu^N$. Then $\varepsilon=\nu^N$, and Eq.~\eqref{block} holds if $r\leq(\nu/8)^{ND}$, because $N[2D(D+1)]^3\leq8^{2ND}$. This proves Proposition~\ref{prfew}. A better stock, which also counts how many qubits are in $\ket1$, removes the factor $N$ in the exponent (Appendix~\ref{appstock}).

\run{Reduction} A mixture of LHS models is an LHS model, and the noise in Eq.~\eqref{noisy} is divided among the pure states in $\tau$ in proportion to their weights. We may therefore take $\tau$ to be a single pure state $\psi$. Let $\Pi$ project on a space of dimension $K$ that contains the support of Bob's reduced state and has the orthonormal basis $\{\ket{e_k}\}$. Then $\ket\psi=\sum_k(G\ket k)\otimes\ket{e_k}$ with a linear map $G$ into Alice's space, and an operator $X$ of Bob's prepares
\begin{multline}
 \Tr_B\{(\id\otimes X)[(1-\delta)\psi+\delta\,\psi_A\otimes\id/D]\}\\
 =G\,[(1-\delta)X_\Pi+\delta\Tr(X)\,\id/D]^{\mathsf T}\,G^\dagger ,
 \label{actsas}
\end{multline}
where $X_\Pi$ is the matrix $\langle e_k|X|e_l\rangle$. Behind the filter $X=\FN M_{b|x}\FN$. Split these operators into terms proportional to $\pi_jQ_j$ with projectors $Q_j$ on pure states and $\sum_j\pi_j=1$. By Eq.~\eqref{actsas} we need pure hidden states $\lambda$ in the range of $\Pi$, with the same distribution for all $x$, that supply the operators $\pi_jT_j$, that is, add up to them if divided among the outcomes with suitable probabilities. Here
\begin{equation}
 T_j=(1-\delta)\,\Pi Q_j\Pi+\delta\,\frac\Pi D .
 \label{target}
\end{equation}
Then $G\lambda^{\mathsf T}G^\dagger$ are (unnormalized) hidden states of Alice's.

\run{Two kinds of outcomes} Let $P_0$ project on $\ket{0\cdots0}$ and put $u_j=1-\Tr Q_jP_0$. Since $\sum_bM_{b|x}=\id$, the average of the $Q_j$ is the same for every setting,
\begin{equation}
 \sum_j\pi_jQ_j=\frac{\FN^2}{\Tr\FN^2},\qquad\Tr\FN^2=(1+r^2)^N .
 \label{average}
\end{equation}
Hence
\begin{equation}
 \sum_j\pi_ju_j=1-(1+r^2)^{-N}\leq Nr^2 .
 \label{near}
\end{equation}
We call outcomes with $u_j>\theta$ rare, with a total weight of at most $w=Nr^2/\theta$, and the others likely.

\run{Rare outcomes} For a projector $P$ on a pure state in the range of $\Pi$, the states $\lambda$ with $1-\Tr P\lambda\leq\varepsilon$ form a cap. The variable $u=1-\Tr P\lambda$ has the density $(K-1)u^{K-2}$ on $[0,1]$. The cap thus contains the share $\varepsilon^{K-1}$ of all states, and by symmetry its mean is $(1-\varepsilon)P+\varepsilon\Pi/K$. Write $\Pi Q_j\Pi=x_jP$ and put $a_j=(1-\delta)x_j/(1-\varepsilon)$. Since $\varepsilon\leq\delta$, we have $a_j\leq1$, and
\begin{equation}
 T_j=a_j\Bigl[(1-\varepsilon)P+\varepsilon\,\frac\Pi K\Bigr]+(1-a_j)\,\varepsilon\,\frac\Pi K .
 \label{captarget}
\end{equation}
Thus $T_j$ is a mixture of the states in a cap and of all states, with a total weight of at most one and a density of at most $\varepsilon^{1-K}$ relative to the uniform distribution. A uniform stock with the density $w\,\varepsilon^{1-K}$ therefore serves the rare outcomes of every measurement.

\run{Likely outcomes} Let the total operator of the stock be at most $s\,\Pi$. For the uniform stock $s=w\,\varepsilon^{1-K}/K$. For a likely outcome the part $(1-\delta)(1-u_j)\Pi P_0\Pi$ of $T_j$ is proportional to a fixed pure state. This state serves as a hidden state and goes to outcome $j$ with a probability proportional to $\pi_j(1-u_j)$. What a measurement leaves unused of this state and of the stock is divided among the likely outcomes in proportion to $\pi_j$. The missing part of $T_j$ is then $(\delta/D)(\Pi+Z_j)$ with a small operator $Z_j$. Uniform hidden states with the density $\varepsilon\,m_j(\lambda)$ and
\begin{equation}
 m_j(\lambda)=1+(K+1)\Tr Z_j\lambda-\Tr Z_j
 \label{linear}
\end{equation}
supply it, because $\int m_j\lambda\,d\lambda=(\Pi+Z_j)/K$ and $\varepsilon=K\delta/D$. It remains to check that $m_j\geq0$. Let outcome $j$ correspond to the vector $a\ket{0\cdots0}+\ket v$ with $\langle0\cdots0|v\rangle=0$ and $\langle v|v\rangle=u_j\leq\theta$. Then $Q_j-(1-u_j)P_0=Y_j+\pr v$ with the cross terms $Y_j=a\ket{0\cdots0}\!\langle v|+a^*\ket v\!\langle0\cdots0|$, which have the nonzero eigenvalues $\pm\sqrt{u_j(1-u_j)}$. The projection $\Pi Y_j\Pi$ has at most two nonzero eigenvalues, with moduli of at most $\sqrt\theta$. The cross terms therefore lower $(\delta/D)m_j$ by at most $(K+1)\sqrt\theta$, and $\pr v$ lowers it by at most $\theta$. The unused operators, divided by the total weight of the likely outcomes, add up to at most $(s+w)\Pi/(1-w)$ and lower it by at most $K(s+w)/(1-w)$. Hence $m_j\geq0$ if
\begin{equation}
 (K+1)\sqrt\theta+\theta+\frac{K(s+w)}{1-w}\leq\frac\delta D .
 \label{likely}
\end{equation}
Take $\sqrt\theta=0.65\,g$ with $g=\delta/[D(K+1)]\leq1/6$. Then Eq.~\eqref{block} states that $w\leq0.296\,\varepsilon^{K-1}g$, and the three terms on the left are at most $0.65$, $0.024$, and $0.312$ times $\delta/D$.

\run{Common hidden states} The likely outcomes together require the density $\varepsilon\sum_j\pi_jm_j$, where the sum runs over the likely outcomes. It is linear in $\sum_j\pi_j(\Pi+Z_j)$, which is what the total $\sum_j\pi_jT_j$ leaves after the fixed state and the stock are subtracted. By Eq.~\eqref{average} this total is the same for all settings, which thus share their hidden states. \qed

The proof does not require identical pairs or filters. It also holds for local operations with several Kraus operators if each of them is close to rank one (Appendix~\ref{appgeneral}). Measurements with continuous outcomes are included, because with respect to the trace measure they have a density of positive operators, which split into terms of rank one in a measurable way.

\run{Noise of every pair} The Lemma uses only that the noise replaces all of Bob's qubits at once. The Appendixes also use the noise of every pair. Write $\rho=(1-\nu)\rho'+\nu\rho_A\otimes\id/2$ with a state $\rho'$, which has the reduced state $\rho_A$. For every operator $X$ on Bob's $N$ qubits
\begin{gather}
 \Tr_B[(\id\otimes X)\rho^{\otimes N}]=\Tr_B[(\id\otimes\cD(X))\rho'^{\otimes N}],\label{product}\\
 \cD=\cD_\nu^{\otimes N},\qquad\cD_\nu(X)=(1-\nu)X+\nu\Tr(X)\,\frac\id2 .\nonumber
\end{gather}
It is therefore enough to supply the operators $\pi_j\cD(Q_j)$ for all outcomes $j$ from a set of positive operators $\Lambda$ on Bob's qubits that is the same for all settings. The hidden states are then $\Tr_B[(\id\otimes\Lambda)\rho'^{\otimes N}]$.

\section{Why the entanglement cost appears}
\label{seccost}

\subsection{Intact and dephased pairs}

Theorems~\ref{thpairs} and \ref{thebits} need a better count of dimensions than $2^N$. Up to product states, every entangled two-qubit state consists of a pure entangled state with the share $\Cs$ and of states that arise from it by dephasing between two product states, which leaves no entanglement. Expand $N$ pairs in the $2^N$ strings of these product states. If some pairs are dephased, only groups of strings remain coherent [Fig.~\ref{figmech}(d)]. An intact pair doubles the size of the groups and a dephased pair does not, so that their mean size is $(1+\Cs)^N=2^{NE}$. Larger groups, combined with smaller ones, amount to random groups of intermediate size. We show that no group needs more strings than the smallest power of two that is not below the mean size, and that the mean size is also a lower limit.

The size is measured by the Schmidt number, the least number $K$ for which a state is a mixture of pure states of Schmidt rank at most $K$ \cite{terhal}. LOCC turns a maximally entangled state of dimension $K$ exactly into any such mixture \cite{nielsen}, and it cannot increase the Schmidt number \cite{terhal}. With the Schmidt number $K_N$ of $\rho^{\otimes N}$, whose logarithm is subadditive, the zero-error cost is therefore \cite{yue}
\begin{equation}
 E=\lim_{N\to\infty}\frac1N\log_2K_N .
 \label{costdef}
\end{equation}

\subsection{Random groups of strings}

\begin{lemma}[Dimension]
\label{ledim}
Let $\rho_1,\dots,\rho_N$ be entangled two-qubit states, and put $\Gamma=\prod_i[1+\Cs(\rho_i)]$ [Eq.~\eqref{cost}]. The Schmidt number of $\rho_1\otimes\dots\otimes\rho_N$ is at most $2^{\lceil\log_2\Gamma\rceil}$.
\end{lemma}

Wang proved this for isotropic pairs and for mixtures of two Bell states, also by merging groups at random (Theorem~2 and Corollary~4 of Ref.~\cite{wangiso}).

\run{Proof} Put $\ket{\tilde x}=(\sigma_y\otimes\sigma_y)\ket{x^*}$. A vector $\ket x$ is a product vector if and only if $\langle x|\tilde x\rangle=0$. Wootters \cite{wootters} showed that every two-qubit state is a sum $\sum_i\pr{x_i}$ with $\langle x_i|\tilde x_j\rangle=w_i\delta_{ij}$. For $i\geq2$ and $w_i>0$ it follows that
\begin{equation}
 \pr{x_i}+\frac{w_i}{w_1}\pr{x_1}=\frac{2w_i}{w_1}\bigl(\pr{p_+}+\pr{p_-}\bigr)
 \label{dephased}
\end{equation}
with the product vectors $\ket{p_\pm}=\frac12(\ket{x_1}\pm\mathrm i\sqrt{w_1/w_i}\,\ket{x_i})$. Since $\ket{p_+}+\ket{p_-}=\ket{x_1}$, the right side is proportional to the state $\ket{x_1}$ after dephasing. Equation~\eqref{dephased} is an identity between positive operators. The vectors are not normalized, and $\ket{p_\pm}$ need not be orthogonal, so that dephasing only means dropping the cross terms. The state thus consists of the intact state $\pr{x_1}$ with the coefficient $C/w_1$ and of dephased states with the coefficients $2w_i/w_1$. The intact state has the share $C/(w_1+w_2+w_3+w_4)=\Cs$ of all coefficients. (The shares are not probabilities if the terms have different traces, but the proof needs only the shares.) If $w_i=0$, $\ket{x_i}$ is itself a product vector. Terms with such vectors leave fewer pairs and a smaller bound.

Draw one $i\geq2$ for each of the $N$ pairs in advance, with a probability proportional to $w_i$ and independently of whether the pair is intact. (If $\Cs=1$, the Schmidt decomposition of $\ket{x_1}$ replaces $\ket{p_\pm}$.) Then the product of the vectors $\ket{x_1}$ of all pairs is a sum of $2^N$ product vectors, labeled by binary strings. If the pairs in a set $Y$ are dephased, only strings that agree on $Y$ remain coherent. They form groups of $m_Y=2^{N-|Y|}$ strings, and the sum over a group has at most this Schmidt rank.

Let $P(Y)$ be the share of $Y$. The mean $\sum_YP(Y)\,m_Y$ is $\Gamma$, because pair $j$ is intact with the share $\Cs(\rho_j)$. Put $K_\Gamma=2^{\lceil\log_2\Gamma\rceil}$. Only sets with $m_Y>K_\Gamma$ lead to groups of more than $K_\Gamma$ strings. Combine such a $Y$ with a larger set $Y'\supset Y$ with $m_{Y'}<K_\Gamma$. Each group of $Y$ consists of $m_Y/m_{Y'}$ groups of $Y'$. Merge these at random into groups of $K_\Gamma$ strings. Two given groups of $Y'$ in the same group of $Y$ end up together with the probability $\mu=(K_\Gamma-m_{Y'})/(m_Y-m_{Y'})$. The average state is therefore the mixture of the states for $Y$ and $Y'$ with the weights $\mu$ and $1-\mu$. A weight $a$ of $Y$ thus uses the weight $a\,(m_Y-K_\Gamma)/(K_\Gamma-m_{Y'})$ of $Y'$.

It remains to distribute what the large sets need among their supersets. By a theorem on flows \cite{gale} this is possible if for every family $\mathcal U$ of sets that contains all their supersets
\begin{equation}
 \sum_{\substack{Y\in\mathcal U\\m_Y>K_\Gamma}}(m_Y-K_\Gamma)\,P(Y)\leq\sum_{\substack{Y'\in\mathcal U\\m_{Y'}<K_\Gamma}}(K_\Gamma-m_{Y'})\,P(Y') ,
 \label{hall}
\end{equation}
that is, if $\sum_{Y\in\mathcal U}m_YP(Y)\leq K_\Gamma\,P(\mathcal U)$. The weights $P(Y)$ form a product measure, $m_Y$ decreases as $Y$ grows, and the indicator of $\mathcal U$ increases. Harris's inequality \cite{harris} gives $\sum_{Y\in\mathcal U}m_YP(Y)\leq \Gamma P(\mathcal U)\leq K_\Gamma\,P(\mathcal U)$. Thus all large sets can be removed, and no group exceeds $K_\Gamma$ strings. \qed

\subsection{Proof of Theorem~\ref{thebits}}

Local filters bring the overlap of an entangled two-qubit state with a Bell state as close as desired to $(1+\Cs)/2$ \cite{kent,vdd} (Appendix~\ref{appcost}). They cannot raise the Schmidt number, and a state of Schmidt number $K$ has at most the overlap $K/2^N$ with a maximally entangled state of dimension $2^N$ \cite{terhal}. Together with Lemma~\ref{ledim} the Schmidt number $K$ of $\rho_1\otimes\dots\otimes\rho_N$ therefore obeys
\begin{equation}
 \Gamma\leq K\leq2^{\lceil\log_2\Gamma\rceil} .
 \label{snbounds}
\end{equation}
The least number of Bell pairs for an exact preparation is thus $\lceil\log_2K\rceil=\lceil\log_2\Gamma\rceil$. For $N$ copies of $\rho$ we have $\Gamma=(1+\Cs)^N$, and Eq.~\eqref{costdef} gives $E=\log_2(1+\Cs)$. Hence $\log_2\Gamma=E(\rho_1)+\dots+E(\rho_N)$. \qed

\subsection{Lower bound in Theorem~\ref{thpairs}}
\label{seclower}

Let $\rho$ have full rank and hence contain white noise of some weight $\nu>0$. In $\rho^{\otimes N}$ the noise replaces all of Bob's qubits with the probability $\delta=\nu^N$. The rest is a difference of two tensor powers. For operators $A$ and $B$
\begin{equation}
 A^{\otimes N}-B^{\otimes N}=\sum_{i=1}^NB^{\otimes(i-1)}\otimes(A-B)\otimes A^{\otimes(N-i)} .
 \label{telescope}
\end{equation}
Take $A=\rho$ and $B=\nu\rho_A\otimes\id/2$. In the $i$th term the first $i-1$ pairs are separable, pair $i$ has a Schmidt number of at most two, and the other pairs are in the state $\rho$. By Lemma~\ref{ledim} the rest is thus a mixture of pure states of Schmidt rank at most
\begin{equation}
 K=2^{1+\lceil(N-1)E\rceil}\leq2^N ,
 \label{ranks}
\end{equation}
which is of order $2^{NE}$. By Lemma~\ref{leblock} Bob cannot steer if $\log(1/r)$ exceeds a multiple of $N2^{NE}$. This is the lower bound in Eq.~\eqref{law}. The better stock of Appendix~\ref{appstock} removes the factor $N$ and gives the one in Eq.~\eqref{accuracy}. The only other sources that are not exempt have rank three. Appendix~\ref{apprank} treats them with a partial transposition.

\section{Why more pairs succeed}
\label{secmore}

\subsection{A test with random bases}
\label{sectest}

Bob can undo the filter on each of his $N$ qubits with the operation $rF^{-1}$. All attempts succeed with probability $p^N$, and then the pairs are as good as those of the source. Since he is untrusted, a failure counts as a result. An LHS model may also announce failures and wait until a hidden state happens to fit the setting. The test has to show that Bob does better than this. Let $D=2^N$.

(i) A setting is a random orthonormal basis $\{\ket{t_j}\}$ of $\mathbb C^D$. It is announced to both parties when the qubits of the block are in their laboratories.

(ii) Bob applies a filter that succeeds with probability $p$ to each of his $N$ qubits. If all pass, he measures the block in the basis with the complex conjugate components and announces his result $j$. Otherwise he announces a failure.

(iii) Alice measures her $N$ qubits in the basis $\{\ket{t_j}\}$ and notes whether her result agrees with Bob's.

\begin{proposition}[More pairs succeed]
\label{prmore}
Suppose that a filter of Bob's, applied to one pair, succeeds with probability $p$ and leaves a state of two qubits whose overlap with a maximally entangled state is $f>1/2$. Then Bob can steer Alice with $N$ pairs if
\begin{equation}
 (2f)^N>1+N\log(2/p).
 \label{more}
\end{equation}
\end{proposition}

The $N$ pairs that pass have the overlap $f^N$ with a maximally entangled state of dimension $2^N$, so that the results of Alice and Bob agree about $(2f)^N$ times more often than random guesses. Waiting for an event of probability $p^N$ improves the guess of an LHS model at most by the factor $1+N\log(2/p)$. The first gain is exponential in $N$, the second one linear.

\run{Proof} Choose local bases in which the maximally entangled state of each pair is $\ket\Phi$. Let $\mathcal S_0$ be the probability that Bob announces a result and $\mathcal S_1$ that Alice also finds it. The average of $\sum_j\pr{t_j}\otimes\pr{t_j^*}$ over all bases is $(\id+D\pr{\Phi_D})/(D+1)$ with the maximally entangled state $\ket{\Phi_D}=D^{-1/2}\sum_k\ket{kk}$. Hence
\begin{equation}
 \mathcal S_0=p^N,\qquad \mathcal S_1=p^N\,\frac{1+(2f)^N}{D+1}.
 \label{scores}
\end{equation}
In an LHS model Bob's announcement is a guess for a system in a hidden state $\psi$. For any $\zeta\geq0$,
\begin{equation}
 \mathcal S_1-\zeta \mathcal S_0\leq\Bigl\langle\max_j\bigl(|\langle t_j|\psi\rangle|^2-\zeta\bigr)_+\Bigr\rangle\leq(1-\zeta)_+^D .
 \label{penalty}
\end{equation}
The second step bounds the maximum by the sum and uses that $|\langle t|\psi\rangle|^2$ exceeds $z$ with probability $(1-z)^{D-1}$. Since $(1-\zeta)_+^D\leq\mathrm e^{-D\zeta}$, the choice $\zeta=D^{-1}\log(D/p^N)$ shows that an LHS model requires
\begin{equation}
 \frac{D[1+(2f)^N]}{D+1}\leq1+N\log(2/p).
 \label{requires}
\end{equation}
The left side is at least $(2f)^N$, because $(2f)^N\leq D$. Equation~\eqref{more} therefore excludes an LHS model. By continuity, finitely many bases suffice (Appendix~\ref{apptests}). \qed

The number $\zeta$ is a penalty for every announcement, as in steering tests that tolerate loss \cite{losstol,loss}.

\subsection{Upper bound in Theorem~\ref{thpairs}}
\label{secupper}

For $\rho_v$ the filter $rF^{-1}$ gives $f=(1+3v)/4$ and $p=2r^2/(1+r^2)$. For other sources further filters help. Suppose first that Bob's outcome $\phi_B$ leaves Alice's qubit in the pure state orthogonal to $\phi_A$. Then $\ket{\phi_A,\phi_B}$ is a null vector of $\rho$, and conversely. The filter turns it into the null vector $\ket{\phi_A}\otimes F^{-1}\ket{\phi_B}$ of $\omega$. One of Bob's outcomes thus still leaves Alice's qubit pure, and this allows steering with one pair \cite{song,boundary}, even with finitely many settings (Sec.~\ref{smremarks}). These are the exempt sources.

For all other sources invertible local filters on both sides, which do not depend on $r$, lead to the overlap $f=(1+\Cs)/2$ \cite{kent,vdd} (Appendix~\ref{appcost}). Bob undoes the filter and applies his part of these filters. Alice's part is allowed, because she is trusted, and it does not change $\nba$. Bob succeeds with a probability $p$ of order $r^2$, so that Eq.~\eqref{more} holds once $2^{NE}$ exceeds a multiple of $N\log(1/r)$. This gives the upper bounds in Eqs.~\eqref{law} and \eqref{accuracy} and completes the proof of Theorem~\ref{thpairs}. \qed

For weak noise a better test removes the factor $N$ (Appendix~\ref{appcodes}). Both parties first project their qubits on a random error-detecting code of dimension about $2^{NE}$, which leaves only few different errors. Alice can then check Bob's result with an accuracy that improves exponentially with $N$ and that hidden states rarely reach.

\subsection{Tests with few excitations}
\label{secfewex}

Bob need not undo the filter on all qubits. If he tests states in which at most $k$ of them are in $\ket1$, his operation succeeds with a probability of order $r^{2k}$ instead of $r^{2N}$, but the smaller dimension gives a smaller quantum gain. With the best $k$ and weights for the number of excitations such tests lead to the blue steps in Fig.~\ref{figexample}(a) (Sec.~\ref{smnumbers}).

\section{Settings and the total number of pairs}
\label{sectime}

The first three subsections concern the number of settings, the others the total number of pairs.

\subsection{Filtered pairs can be shared: proof of Theorem~\ref{thsettings}}
\label{secshare}

If Bob had $S$ qubits, each of them in the state $\omega$ with Alice's qubit, he could measure setting $x$ on the $x$th of them. The results of all settings would then exist at the same time and could serve as hidden variables \cite{terhal03}. Behind a strong filter such sharing is possible.

\run{The shared state} Let $S\geq2$ and $\omega_{kl}=\langle k|\omega|l\rangle$. Since $\omega_A=\omega_{00}+\omega_{11}$, Eq.~\eqref{settings} reads $(S-1)\,\omega_{11}\leq\omega_{00}$. We first assume the stronger condition $(S-1)\,\omega_{11}\leq\mu^2\omega_{00}$ with some $0<\mu<1$. On the support of $\omega_A$, to which we restrict Alice's space, $\omega_{00}$ is then invertible. Put $\mathsf A=\omega_{10}\omega_{00}^{-1}$. For a vector $\ket\phi=\ket{\phi_0}\ket0+\ket{\phi_1}\ket1$ let $\ket{\phi_{k+1}}=\mathsf A\ket{\phi_k}$ for $k\geq1$ and
\begin{equation}
 \ket{\Psi_\phi}=\sum_{\mathbf s}\ket{\phi_{|\mathbf s|}}\ket{\mathbf s},\quad\mathsf V\ket\phi=\ket{\phi_1}\ket0+\ket{\phi_2}\ket1 ,
 \label{extension}
\end{equation}
where $\mathbf s$ runs over the strings of $S$ qubits of Bob's and $|\mathbf s|$ is the number of ones in $\mathbf s$. If all but one of these qubits are traced out, every string of the others with $k$ ones leaves the vector $\mathsf V^k\ket\phi$. Put $T(X)=\mathsf VX\mathsf V^\dagger$. For $X=\sum\pr\phi$ the operator $\Omega=\sum\pr{\Psi_\phi}$ thus has the reduced state $\omega$ for Alice's qubit and any single qubit of Bob's if $(1+T)^{S-1}(X)=\omega$. This holds for
\begin{equation}
 X=\sum_{k=0}^\infty(-1)^k\binom{S-2+k}k\,T^k(\omega)
 \label{alternating}
\end{equation}
if the sum converges. It remains to show that it does and that $X$ is positive. Let $\mathsf W=\id\otimes\ket0+\mathsf A\otimes\ket1$. Then $T(\omega)=\mathsf W\omega_{11}\mathsf W^\dagger$ and $\omega=\mathsf W\omega_{00}\mathsf W^\dagger+(\omega_{11}-\omega_{10}\omega_{00}^{-1}\omega_{01})\otimes\pr1$, where the last term is positive. Hence $(S-1)\,T(\omega)\leq\mu^2\omega$, and $T$ preserves this inequality. Since the binomial coefficient grows at most by the factor $(S-1+k)/(k+1)\leq S-1$ from one term to the next, the positive operators $\binom{S-2+k}k\,T^k(\omega)$ shrink at least by the factor $\mu^2$. The sum therefore converges, and every negative term is compensated by the one before it.

If only Eq.~\eqref{settings} holds, a further filter $\pr0+\mu\pr1$ on Bob's qubit gives the stronger condition. For $\mu\to1$ the resulting operators $\Omega$, which are positive and normalized, have a limit point with the reduced states $\omega$.

For $N$ pairs take $N$ copies of $\Omega$ and measure setting $x$ jointly on the $x$th qubits of all copies. The operators that all $S$ results together prepare on Alice's side are positive, and their sum over all results except $b_x$ is $\sigma_{b_x|x}$. They thus form an LHS model for $N$ pairs. In terms of the source $\omega_{00}=\rho_{00}/Z$ and $\omega_{11}=r^2\rho_{11}/Z$. White noise of weight $\nu$ gives $\rho_{00}\geq\frac\nu2\rho_A$ and hence $\nu\rho_{11}\leq(2-\nu)\rho_{00}$, which proves Eq.~\eqref{whitesettings}. \qed

\subsection{Tests that almost reach the limit}
\label{secreach}

Let $\ket{1_i}$ be the string with a single one at position $i$. Bob measures whether exactly one of the $N$ qubits of a block is in $\ket1$ and, if so, in which state $\ket{1_\beta}=\sum_i\beta_i\ket{1_i}$ of an orthonormal basis. He announces $\beta$ or a failure. The $S$ settings are fixed bases of this kind, and no overlap $|\langle\beta|\beta'\rangle|$ of vectors from different bases exceeds the number $\zeta<1$. If Bob announces $\beta$, Alice evaluates $W_\beta=\pr{1_{\beta^*}}-\zeta\,\Pi$, where $\beta^*$ has the complex conjugate components and $\Pi$ projects her qubits on the span of the strings $\ket{1_i}$. As in Eq.~\eqref{penalty}, $\zeta$ is a penalty for every announcement. The test is the one of Ref.~\cite{losstol} for these bases: The projectors on $m$ unit vectors with overlaps of at most $\zeta$ add up to at most $1+(m-1)\zeta$. The operators $W_\beta$ for one announcement each in $m\geq1$ settings therefore add up to at most $(1-\zeta)\,\Pi$, and an LHS model requires
\begin{equation}
 \sum_{x,\beta}\Tr[W_\beta\,\sigma_{\beta|x}]\leq(1-\zeta)\Tr[\Pi\,\omega_A^{\otimes N}] .
 \label{penalties}
\end{equation}

\run{Noisy pairs} For filtered pairs from the source $\rho_v$ the result $\beta$ prepares on the range of $\Pi$, up to a common factor, the operator $v^2\pr{1_{\beta^*}}+v\nu\sum_i|\beta_i|^2\pr{1_i}+\frac{\nu^2}4\,\Pi$. In the same units $\Tr[\Pi\,\omega_A^{\otimes N}]$ is $N(1-\nu/2)^2$ times the right side of the following condition. With the mean $\bar q$ of $\sum_i|\beta_i|^4$ over all vectors $\beta$ Bob can steer Alice with $S$ settings if
\begin{gather}
 S\,(1-L)>\Bigl[1+\frac\nu{(2-\nu)\,r^2}\Bigr]\Bigl(1+\frac{\nu r^2}{2-\nu}\Bigr)^{N-1},\nonumber\\
 L=\frac{4(1-\bar q)\,v\nu+(N-1)\,\zeta\nu^2}{(1-\zeta)(2-\nu)^2} .
 \label{reach}
\end{gather}
Equation~\eqref{whitesettings} excludes all $S$ up to the factor in square brackets. The noise costs only a small fraction $L$ of them.

\run{Example} If $N$ is an odd prime number, the $N$ bases with the components $\beta_i=N^{-1/2}\exp[2\pi\mathrm i(xi^2+ki)/N]$, where $x=1,\dots,N$ labels the setting and $k=1,\dots,N$ the result, are mutually unbiased \cite{wf}, so that $\zeta=N^{-1/2}$ and $\bar q=1/N$. For $\nu=0.02$, $r=0.01$, and $N=107$ Eq.~\eqref{reach} then holds for $S=105$ of these bases. Since Sec.~\ref{smsettings} excludes $104$ settings for every number of pairs, the least number is exactly $105$. In the same way the bases for $N=293$ give the least number up to one for all $0.006\leq r\leq0.1$, and exactly for $r=0.1$, $0.05$, $0.03$, and $0.02$, where it is $3$, $6$, $13$, and $27$.

\run{Few pairs} Blocks of few pairs have only few bases with small overlaps. Bob has more choices if he uses superpositions of $\ket{0\cdots0}$ and $\ket{1_\beta}$. For a fixed number $N$ of pairs his results then lie in a space of $2N$ real dimensions. If $r$ is large compared with $\nu^{(N+1)/2}$, about $\nu/r^2$ of them have room there with squared distances that are large compared with $\nu$, and the noise costs only few settings. On blocks of two pairs $126$ settings are enough for $\nu=0.02$ and $r=0.01$ (Sec.~\ref{smsettings}).

\run{Loss} If Bob's qubit of a Bell pair loses its excitation with the probability $1-\eta$, the result $\beta$ prepares a multiple of $\pr{1_{\beta^*}}$ on the range of $\Pi$. The left side of Eq.~\eqref{penalties} is then $S\eta$ times the right side, so that Bob can steer Alice with $S$ settings if $\eta>1/S$. This shows that the number $1/S$ in Theorem~\ref{thsettings} is optimal.

\subsection{One-way steering with few settings}
\label{secexperiment}

A simple experiment on single pairs can show that Alice steers Bob with two settings, while by Theorem~\ref{thsettings} Bob cannot steer Alice with four settings, however many pairs he measures jointly. Trusted devices can ensure for every input state that his filtered qubit is in $\ket1$ with a probability of at most $\frac14$. Four settings then do not suffice for any source, even if its pairs are correlated (Sec.~\ref{smsettings}). For example, let a device exchange $\ket0$ and $\ket1$ before the filter with the probability $0.04$, independently for each qubit and without a record. With $r=0.1$ a qubit that passes is then in $\ket1$ with a probability of at most $\frac6{31}<\frac15$. This excludes even five settings, so that four leave a margin for errors of the devices. More settings help Bob: Six suffice on single Bell pairs. For the noisy source below he needs seven, which suffice on blocks of two pairs (Sec.~\ref{smsettings}).

Let the source emit pairs in the state $\rho_v$ with $v=0.98$. Bob tries to undo the filter on each filtered pair. He succeeds with the probability $2r^2/(1+r^2)\simeq0.020$, independently for each pair, and then chooses $\sigma_x$ or $\sigma_z$ at random as the setting. On average Alice predicts his result correctly with the probability $0.970$, whereas a hidden state allows at most $(1+1/\sqrt2)/2\simeq0.854$ \cite{review}. With $2\times10^4$ filtered pairs both error probabilities of a test can be below $1\%$, even if each prediction, given all earlier events, is wrong or missing with a probability of up to $6\%$ on average over the two settings (Sec.~\ref{smsettings}).

\subsection{Filtered pairs are nearly separable: proof of Theorem~\ref{thtotal}}
\label{secproduct}

The filter multiplies the concurrence by $r/Z$ \cite{vdd}. The state $\omega$ is a mixture of pure states that all have its concurrence \cite{wootters}. Their squared Schmidt coefficients are $1-q$ and $q$ with $2q=1-\sqrt{1-C(\omega)^2}$, so that each of them has the squared overlap $1-q$ with a product state. Replace each one by this product state. The result is a separable state whose squared fidelity with $\omega$ is at least $1-q$, because the purifications of the two mixtures have the overlap $\sqrt{1-q}$. For $M$ pairs it is at least $(1-q)^M$. Separable pairs lead to LHS models in both directions, also if devices report failures before the settings are chosen. A test may err with a probability of at most $\epsilon<\frac12$ for both kinds of pairs. The squared fidelity of the two distributions of its decision is then at most $4\epsilon(1-\epsilon)$. Since no operation lowers the fidelity, $(1-q)^M\leq4\epsilon(1-\epsilon)$, however the pairs are grouped. For $\epsilon=\frac13$ this is Eq.~\eqref{totalbound}. \qed

\subsection{A test with one excitation}
\label{secone}

\begin{figure*}[t]
\includegraphics[width=\textwidth]{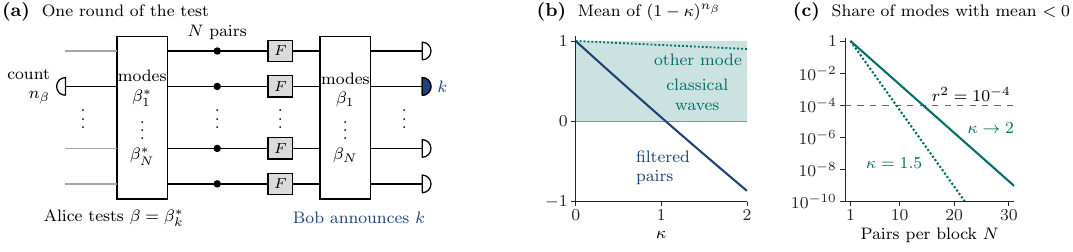}
\caption{Test with one excitation. (a) Bob announces $k$ if exactly one of his $N$ qubits is in $\ket1$, in the superposition $\beta_k$ of the positions. Alice then counts the excitations of her $N$ qubits in the complex conjugate mode. (b) Mean value of $(1-\kappa)^{n_\beta}$ for large blocks. A classical wave of any intensity gives a value in the shaded range. The blue line shows filtered pairs with $2\%$ noise. The dotted line is a hidden state with one excitation in another one of $20$ modes, for the mean squared overlap $1/20$. (c) Share of the modes $\beta$ in which this mean value is negative for a hidden state with one excitation in a fixed mode. It falls to $r^2$ (dashed line for $r=10^{-2}$) in blocks of order $\log(1/r)$ pairs. Lemma~\ref{lemodes} covers all hidden states, for mean values below any fixed $-\delta$.}
\label{figone}
\end{figure*}

At a fixed noise Eq.~\eqref{reach} limits the size of the blocks, and for $r\to0$ they do not have enough bases. The following test works for all small $r$ and every entangled source of full rank. It reaches the limits of Theorems~\ref{thsettings} and \ref{thtotal} up to constant factors. If Bob uses only of order $1/r^2$ pairs in total, divided into much smaller blocks, hardly any block has two of his qubits in $\ket1$. We therefore keep the outcomes in which a single qubit is in $\ket1$. In a small block noise conceals such outcomes. The test uses that a large block has many different ones (Fig.~\ref{figone}).

(i) A setting is a random unitary matrix with the orthonormal columns $\beta_1,\dots,\beta_N\in\mathbb C^N$. It is announced when the qubits of the block are in the laboratories.

(ii) Bob checks whether exactly one of his qubits is in $\ket1$. If so, he measures in which state $\ket{1_{\beta_k}}$ they are and announces $k$.

(iii) If he announces $k$, Alice reads the strings of her $N$ qubits as occupation numbers of $N$ bosonic modes with the annihilation operators $a_i$. She measures the number of excitations $n_\beta=a_\beta^\dagger a_\beta$ in the mode $a_\beta=\sum_i\beta_i^*a_i$ with $\beta=\beta_k^*$. For weak noise she evaluates $G=(1-\kappa)^{n_\beta}$ with a fixed $1<\kappa<2$. For stronger noise she filters her qubits before the setting is chosen and evaluates another function of $n_\beta$ (Appendix~\ref{appone}).

\run{The filtered pairs} Since $\FN\ket{1_\beta}=r\ket{1_\beta}$, Bob announces a result with a probability of order $Nr^2$ if $N\leq1/r^2$. For ideal pairs his result leaves exactly one excitation on Alice's side, in the mode $\beta$, and the value is $1-\kappa<0$. Noise removes this excitation with a small probability and adds a thermal background. For $\rho_v$ and random $\beta$ the mean value of $G$ after an announcement tends for $N\to\infty$ to
\begin{equation}
 \bar G=\frac1{1+\kappa\nu/2}\Bigl[1-\frac{\kappa v^2}{1+\kappa\nu/2}\Bigr] .
 \label{onewerner}
\end{equation}
Only the background in this one mode matters, and its mean number $\nu/2$ does not grow with $N$. For $\nu=0.02$ and $\kappa\to2$, $\bar G$ tends to $-0.87$.

\run{Hidden states} A classical wave, that is, a coherent state with the intensity $x$ in the mode $\beta$, has the mean value $\mathrm e^{-\kappa x}>0$. The mean of $G$ is, up to a positive factor, the value of a smoothed Wigner function of the mode at the origin \cite{cahill}. A negative value is a sign of nonclassical light. A hidden state may be nonclassical, too, but it has to contain its excitations in the right mode without knowing the setting. A single excitation in the mode $\beta_0$, for example, has the mean value $1-\kappa|\langle\beta|\beta_0\rangle|^2$. For a random $\beta$ this is negative only with the probability $(1-1/\kappa)^{N-1}$. A similar statement holds for all states.

\begin{lemma}[Random modes]
\label{lemodes}
Let $X$ be a Hermitian operator of one bosonic mode with finitely many nonzero matrix elements in the number basis and with a nonnegative mean value in every coherent state. For every $\delta>0$ there are numbers $A>0$ and $N_0$, which depend only on $X$ and $\delta$, with the following property: Let $N\geq N_0$ modes with the annihilation operators $a_i$ be in a state with at most $N$ excitations on average, and let $\beta\in\mathbb C^N$ be a uniformly random unit vector. Then the mean value of $X$ in the mode $a_\beta=\sum_i\beta_i^*a_i$ is at most $-\delta$ with a probability of at most $\mathrm e^{-AN}$.
\end{lemma}

Appendix~\ref{appmodes} proves this, also for the operators $(1-\kappa)^{n_\beta}$. Alice's states are included, because $N$ qubits contain at most $N$ excitations. Such a state thus looks classical to a fixed test in all but exponentially few modes.

\run{Settings and pairs in total} An LHS model may still prepare its hidden states for some of the settings. An argument from the online learning of quantum states \cite{online} shows that a state of $N$ qubits can be prepared for only a number of settings of order $N$. By Lemma~\ref{lemodes} one fixed list of $S$ settings has this property for all hidden states at once, provided that $S^2\,\mathrm e^{-AN}\lesssim1$. In these settings the LHS model may give the ideal answer in every block, while the filtered pairs do so only in a share $Nr^2$ of the blocks. The model thus falls behind if $S$ exceeds a multiple of $1/r^2$. The condition on the list then requires $N\geq c_0\log(1/r)$, which is the origin of the block size in Theorem~\ref{thtrade}(a). A constant number of announcements, from about $1/r^2$ pairs, is enough for a decision (Appendix~\ref{appone}).

\subsection{Optical implementation}
\label{secoptics}

This test of Bob's steering needs joint measurements, but no quantum computer. Let $\ket0$ and $\ket1$ be the vacuum and the one-photon state of an optical mode. The filter $F$ is a beam splitter with the amplitude transmission $r$ if no photon is found in its second output. This noiseless attenuation has been demonstrated \cite{micuda}. Bob's $N$ modes enter an interferometer that maps the mode $\beta_k$ to output $k$. One photon in output $k$ and none in the others is the result $k$. Alice uses the interferometer for the complex conjugate modes and counts photons. The source has to emit $\ket\Phi$ instead of the singlet, because interferometers cannot exchange the vacuum and one photon. A new setting adjusts both interferometers. Programmable ones with 20 modes exist \cite{taballione}.

For few modes we use a version of the test in which Alice judges Bob's results only if she finds exactly one photon in all outputs together. The result $k$ is right if this photon is in output $k$, and wrong otherwise. An LHS model cannot profit from this selection, because the total number of her photons does not depend on the setting. The test has an explicit threshold for $r$ (Sec.~\ref{smnumbers}). For $\rho_v$ with $2\%$ noise four modes on each side suffice for $r\geq4.3\times10^{-4}$, eight modes for $r\geq2.5\times10^{-7}$, and $20$ modes for $r\geq5.3\times10^{-17}$. At $r=1.0\times10^{-2}$, for example, no measurements on single pairs of this source let Bob steer Alice (Table~\ref{tabthresholds}), whereas complete tests with four and with eight modes on each side succeed with $1.6\times10^5$ and $4.1\times10^4$ pairs in total. Section~\ref{smnumbers} also treats a parametric source with loss and dark counts.

\subsection{Small blocks}
\label{secslow}

Now let the blocks contain at most $\ell^{1/n}/c_n$ pairs, where $\ell=\log(1/r)$. We count for every outcome the largest number of Bob's qubits in $\ket1$ that has a noticeable weight in it (Appendix~\ref{appsmall}). Outcomes for which this number exceeds $n$ have together a probability of at most $r^{2n+2}$, up to powers of $N$. With fewer than about $r^{-2n-2}$ blocks no test notices if an LHS model never produces them. Up to small parts that the noise conceals, the other outcomes lie in a space with a dimension of order $N^n$. A common stock of hidden states serves them if $N^n$ is small compared with $\ell$ [Eq.~\eqref{rule}]. This yields an LHS model for any number of settings that reproduces the filtered pairs up to an error of about $r^{2n+2}$ per block. For up to about $r^{-2n-2}$ settings the rare outcomes can be included exactly, with separate hidden states per setting. This gives part (b) (Appendix~\ref{appsmall}).

\run{Tests with $n+1$ excitations} Part (c) needs outcomes with $n+1$ excitations. Divide a block into $n+1$ groups of modes. Bob asks for one excitation in each group and announces in which superposition of the positions he finds them. This is a tensor $q$ with $n+1$ indices, and a setting is a random basis of such tensors. Alice projects all her modes on coherent states, inserts the results into $q$, and obtains a single complex number $\alpha$. If no group loses its excitation, the distribution of $\alpha$ has a hole at $\alpha=0$. A hidden state can predict only a part of $\alpha$. The rest comes from the vacuum fluctuations of all groups, and for a random tensor it is Gaussian noise that would fill such a hole. In the limit of large modes the hole remains visible in this test exactly if $(1+y)^{n+1}<2$. The rest is as for one excitation (Sec.~\ref{strongnoise}).

\run{Strong noise} For $(1+y)^{n+1}>2$ the noisy states with $n+1$ excitations are mixtures of states that contain at most $n$ collective excitations. In suitable units the terms of the noisy state in which noise has removed $m$ of the excitations have the weight $y^{2m}$. In a state with at most $n$ collective excitations the corresponding amplitude is a polynomial $A(m)$ of degree at most $n$ with $A(0)=1$. The mixture must not contain more noise than the noisy state, which requires $|A(m)|\leq y^m$ for $1\leq m\leq n+1$. Since the finite difference of order $n+1$ of the values $A(0),\dots,A(n+1)$ vanishes, this is possible if and only if $(1+y)^{n+1}\geq2$. If the inequality is strict, a part of the noise is left over, and the stock only has to fill spaces of about $N^n$ dimensions, although the outcomes contain $n+1$ excitations. This gives part (d) (Sec.~\ref{strongnoise}).

\section{Relation to earlier work}
\label{secrelation}

\run{Many pairs} Enough pairs of every distillable state violate a Bell inequality \cite{zwc,barizien}, even with two outcomes \cite{barizien}, and if Bob holds a qubit, enough pairs of every entangled state let him steer \cite{multicopy}. Where one Werner pair just fails to show steering, two pairs suffice, for qubits \cite{cz,critical} and in every dimension \cite{wernerd}. The LHS models for erasure \cite{critical,zwc} use the record of the lost systems. Filtered pairs have no such record, and the weight of their entangled part does not vanish as $r\to0$ (Sec.~\ref{smremarks}). Our model uses instead that all likely outcomes lie close to one state. The caps in the stock were used before for lossy measurements \cite{unlimited,loss}.

\run{Entanglement cost} The factor $1/E$ comes from the reduction of the dimension in Lemma~\ref{ledim}, which has no counterpart in the works on many pairs. Before the work of Wang \cite{wangiso} the zero-error cost itself was known for mixtures of two Bell states if $1/E$ is an integer \cite{yue} and for flower states \cite{flower}. The proof of the Lemma starts from Wootters' vectors \cite{wootters}, which were used before to construct best separable approximations \cite{akhtar}. If all operations that preserve a positive partial transpose are allowed \cite{mele}, the zero-error cost of two-qubit states is the logarithmic negativity \cite{ape,ishizaka}, which can be smaller than $E$. With catalysts that may stay correlated with the output it equals the usual cost for every state of full rank \cite{parentin}.

\run{Settings and pairs in total} That a state with an extension to $S$ systems of one party allows no steering by this party with $S$ settings is known \cite{terhal03}, and also that this holds for every number of pairs \cite{critical}. For losses it is known that $S$ settings require a transmission or an efficiency above $1/S$ \cite{bennet,losstol,mehboudi}. Theorem~\ref{thsettings} extends this rule to all states in which Bob holds a qubit. For every $S$ some entangled state of two qubits allows no steering with $S$ settings, whatever the number of copies (Proposition~3 of Ref.~\cite{critical}). For a given source behind a filter we found no earlier result on the least number of settings. For tests that certify the entanglement of Werner states close to the separable ones, a bound on the total number of pairs of the same form as Theorem~\ref{thtotal} is known \cite{selfcert}. That single modes of large interferometers look thermal or Gaussian is known in other contexts \cite{becker,seitz}, but we found no statement that holds for every single state, as Lemma~\ref{lemodes} does. We also found no earlier bound that links the size of the blocks to the number of settings or the total number of pairs.

\section{Conclusions}
\label{secdiscussion}

One-way steering of qubits is more than an artifact of measuring one pair at a time. For every entangled two-qubit source with white noise and any given number of jointly measured pairs with which Alice can steer Bob, a strong enough local filter on his qubits blocks his steering but not hers. All pairs stay entangled. The two directions differ because a trusted Bob can undo the filter and discard the failures, whereas the failures of an untrusted Bob count as results.

Behind a fixed filter Bob can still steer Alice, and for strong filters we know what this takes. The least number of pairs that he must measure jointly grows only as $\log_2\log(1/r)/E$. The settings and the pairs in total cost more: He needs at least of order $1/r^2$ of both. Blocks of order $\log(1/r)$ pairs reach this order, whereas much smaller blocks need more. In the total number of pairs Bob thus matches Alice up to a constant factor. The lasting difference lies in the settings. Alice needs no more of them than without the filter, whereas for any given number of settings a strong enough filter blocks Bob on blocks of every size. For Bell pairs with weak white noise we know his least number of settings almost exactly.

The zero-error entanglement cost $E$, which Eq.~\eqref{cost} gives for all entangled states of two qubits, was introduced for the preparation of states. Here it has a second meaning: To leading order it determines how many pairs Bob must measure jointly behind a strong filter and how fast filters must grow from pair to pair to keep blocking him.

The three lower bounds also hold for noisy sources of any finite dimension if the filters approach an operator of rank one, with their distance from it in place of $r$ (Theorem~\ref{thgeneral}). For noisy pairs of qubits LOCC before the settings can undo a filter, but for a given number of pairs the complete records that let Bob steer have a total probability of order $r^2$ at most (Theorem~\ref{thheralded}).

\subsection{Scope}

Three assumptions matter. (i) Devices answer after they have received the setting, and a failure counts as a result (Sec.~\ref{sectests}). (ii) The pairs are independent and noisy. White noise of any weight is enough, and every two-qubit state of full rank contains some. For exempt sources, such as Bell pairs, one pair suffices behind every filter, and correlated pairs can need fewer settings (Sec.~\ref{smsettings}). (iii) The scaling laws are asymptotic. The coefficient $1/E$ in Eq.~\eqref{law} is exact, as is to leading order the number of settings for Bell pairs with weak white noise, but other constants are far from optimal. For three and more pairs the thresholds of $r$ are known only roughly (Table~\ref{tabthresholds}).

\subsection{Open problems}

Two questions concern larger systems. (i) Can one state keep its direction of steering for all numbers of pairs, with LOCC or at least without it? For every given number some states do \cite{comp}. If the party that cannot steer holds a qubit, it is impossible \cite{multicopy}. (ii) What is the coefficient of $\log\log(1/r)$ for the filters of Theorem~\ref{thgeneral}(c) and sources that are not isotropic?

For two qubits the open questions are quantitative. (iii) How many settings does Bob need for blocks of a given size? For two pairs with $v=0.98$ and $r=0.01$ the least number lies between $105$ and $126$. What are the thresholds of three and more pairs? (iv) How high exactly are the steps of the trade-off for strong noise? (v) How fast must the filters of Theorem~\ref{thgrowing} grow if the entropy of $\rho_*$ is at least one bit? The answer lies between $2^{jE}$ and $j2^{jE}$. (vi) How many ebits must weakly entangled Werner pairs contain for steering? The answer lies between $0.32$ and one with LOCC before the settings, and between $0.32$ and about $\log_2(1/E)$ without.

\begingroup\def\addcontentsline#1#2#3{}
\begin{acknowledgments}
This work is supported by the Institute for Information \& Communication Technology Promotion (RS-2025-02304540, RS-2025-25464876, RS-2025-25464616).
\end{acknowledgments}
\endgroup

\backmatter{Data Availability}
The data that support the findings of this article are contained in the article. The scripts (folder \texttt{code}) with tables of the tests in Fig.~\ref{figexample}(b) and of the settings in Sec.~\ref{smsettings} are part of the Supplemental Material \cite{supp}.

\backmatter{AI Use Disclosure}
The authors conceived the study and formulated the initial research approach. They used ChatGPT and Codex (OpenAI) and Claude (Anthropic) to refine the approach, assist with derivations, calculations and proofs, write programs, search the literature and prepare the manuscript. The authors verified the manuscript and take responsibility for its contents.

\begingroup 
\appendix

\section{Filters that grow: proof of Theorem~\ref{thgrowing}}
\label{appgrowing}

\subsection{Part (a)}

The proof adds one pair at a time. An invertible filter of Alice's changes neither $\nba$ nor $E$. By Appendix~\ref{appcost} we may therefore assume Eq.~\eqref{rankthreen} with a constant $t>0$. For a source of full rank it holds with $R_2=0$. Since the source is not exempt, the expectation value of $\rho$ in product states is at least $2a$ for some $a>0$, and we choose $a\leq t/12$. For blocks of the first $j$ pairs put $D=2^j$ and
\begin{equation}
 \Delta_j=\rho^{\otimes j}-a^j\id,\qquad\sigma_j(X)=\Tr_B[(\id\otimes X)\,\Delta_j] .
 \label{remainder}
\end{equation}
We show by induction that the operators $\sigma_j(X)$ that belong to measurements behind the filters $F_1,\dots,F_j$ have an LHS model if the filters are strong enough. Since the rest $a^j\id$ of $\rho^{\otimes j}$ is a product, Bob then cannot steer Alice with these pairs. For $j=0$ we have $\Delta_0=0$.

\run{The operator $\Delta_j$} Let $K=2^{1+\lceil(j-1)E\rceil}$, $\delta=\frac12D[(t/6)^j-a^j]$, and $\varepsilon=K\delta/D$. By Eq.~\eqref{rankthreen} $\Delta_j=T_1+T_2^{\mathsf T_B}$ with $T_i=R_i+\delta\,\id/D$. As in Appendix~\ref{appcost} both $T_i$ have the form of Eq.~\eqref{noisy}, up to normalization. By Eq.~\eqref{transposed} $\sigma_j(X)\geq0$ for $X\geq0$, and $\sigma_j(\id)\leq\id$.

\run{Two kinds of outcomes} Let $\FN_j=F_1\otimes\dots\otimes F_j$. As in Sec.~\ref{secblock} we split the operators $\FN_jM_{b|x}\FN_j$ into terms $\pr{v_i}$ of rank one. In the basis of the last filter $\ket{v_i}=\ket{b_i}\ket0+r_j\ket{d_i}\ket1$ with vectors $\ket{b_i}$ and $\ket{d_i}$ of the first $j-1$ qubits. For each setting $\sum_i\pr{b_i}=\sum_i\pr{d_i}=\FN_{j-1}^2$. Let $W=\Tr\FN_{j-1}^2$, $g=a^j/(2D+1)$, and $\sqrt\theta=g/2$. A term is rare if $r_j^2\langle d_i|d_i\rangle>\theta\langle b_i|b_i\rangle$ and likely otherwise. The rare terms have at most the total weight $wW$ with $w=(1+1/\theta)r_j^2$.

\run{Rare terms} As in the proof of Lemma~\ref{leblock} a stock with the density $wW\varepsilon^{1-K}$ in spaces of dimension $K$ serves the rare terms of all settings. The total operator of this stock is at most $sW\id$ with $s=w\varepsilon^{1-K}/K$.

\run{Likely terms} Since $\Delta_j=\Delta_{j-1}\otimes\rho+a^{j-1}\id\otimes(\rho-a\id)$, the main part $\pr{b_i}\otimes\pr0$ of a term gives
\begin{equation}
 \sigma_j(\pr{b_i}\otimes\pr0)=\sigma_{j-1}(\pr{b_i})\otimes\rho_{00}+\langle b_i|b_i\rangle\,G
 \label{mainpart}
\end{equation}
with $\rho_{00}=\langle0|\rho|0\rangle\geq2a\id$ on Alice's last qubit and $G=a^{j-1}\id\otimes(\rho_{00}-a\id)\geq a^j\id$. Since the $\pr{b_i}$ add up to $\FN_{j-1}^2$, they belong to a measurement behind the first $j-1$ filters, and the first part has an LHS model by the induction hypothesis. The second part is a reserve. The cross terms of a likely term give an operator between $\pm\sqrt\theta\,\langle b_i|b_i\rangle\id$, its last part one between zero and $\theta\,\langle b_i|b_i\rangle\id$.

\run{Assignment} The stock serves the rare terms. The hidden states that the LHS model of the main parts assigns to rare terms, and what the rare terms of the given setting leave unused of the stock, are divided among the likely terms in proportion to $\langle b_i|b_i\rangle$. The likely terms have at least the weight $(1-w)W$, so that each receives at most $\langle b_i|b_i\rangle(w+s)\id/(1-w)$. What it still lacks is $\langle b_i|b_i\rangle\,G^{1/2}(\id+Z_i)G^{1/2}$ with a small operator $Z_i$. If $r_j^2\leq g^3\varepsilon^{K-1}/10$, then
\begin{equation}
 \|Z_i\|\leq\frac1{a^j}\Bigl[\sqrt\theta+\theta+\frac{s+w}{1-w}\Bigr]\leq\frac1{2D+1} ,
 \label{zbound}
\end{equation}
because the three terms in the bracket are at most $0.5g$, $0.01g$, and $0.3g$. Pure states $\lambda$ of Alice's $j$ qubits with the density $m_i(\lambda)=(D+1)\Tr[(\id+Z_i)\lambda]-\Tr(\id+Z_i)$ supply the missing part as $D\,G^{1/2}\lambda G^{1/2}$, because $\int m_i\lambda\,d\lambda=(\id+Z_i)/D$, and $m_i\geq1-(2D+1)\|Z_i\|\geq0$. The density for all likely terms together is linear in $\sum_i\langle b_i|b_i\rangle(\id+Z_i)$. This sum follows from $\sigma_j(\FN_j^2)$ and from the total operators of the LHS model and of the stock and does not depend on the setting. All settings thus share their hidden states, which completes the induction.

\run{Strength of the filters} The numbers $\log(1/g)$ and $\log(1/\varepsilon)$ are at most of order $j$, and $K<4\cdot2^{jE}$. The condition on $r_j$ therefore holds for all $j$ if Eq.~\eqref{growing} holds with a large enough constant $c_{\rm a}$. If Bob measures only the pairs $j_1<j_2<\dots$ of the block, these filters obey Eq.~\eqref{growing} as well, because $j_i\geq i$ and its right side increases. \qed

\subsection{Parts (b) and (c)}

If $\log(1/r_j)\leq c_{\rm b}\,j\,2^{jE}$ for all but finitely many $j$, then $\sum_{j\leq N}\log(1/r_j)\leq c_{\rm b}N2^{NE}/(1-2^{-E})+O(1)$. For small $c_{\rm b}$ and large $N$ Proposition~\ref{prcodes} thus yields part (b).

The proof of Proposition~\ref{prmore} also holds if pair $j$ passes Bob's filter with the probability $p_j$, with $\sum_{j\leq N}\log(2/p_j)$ in place of $N\log(2/p)$ and $\zeta=D^{-1}\log(D/\prod_jp_j)$. Since the source is not exempt, fixed invertible filters of both parties lead to $2f=1+\Cs=2^E$ (Appendix~\ref{appcost}). Bob undoes the filter of pair $j$ and applies his part of them. This succeeds with $p_j\geq p_*r_j^2$ and a constant $p_*>0$. If, as in part (c), $\log(1/r_j)\leq c_{\rm c}\,2^{jE}$ for all but finitely many $j$, then $\sum_{j\leq N}\log(2/p_j)\leq2c_{\rm c}\,2^{NE}/(1-2^{-E})+O(N)$. For large $N$ this is smaller than $2^{NE}-1$ if $2c_{\rm c}<1-2^{-E}$. \qed

\section{Steering tests}
\label{apptests}

\subsection{Finite tests and larger dimensions}

The tests average over infinitely many settings, but finitely many are enough. For a fixed number of pairs the score that a hidden state can reach in one setting is a Lipschitz function of this state, with a constant that is the same for all settings. The average over a large random sample of settings is therefore close to that over all settings for the filtered pairs and for a fine finite net of hidden states, and hence for all hidden states. A strict violation survives. It also persists for nearby states.

If Bob's filter leaves two $d$-level systems whose overlap with a maximally entangled state is $f>1/d$, Proposition~\ref{prmore} holds with $D=d^N$, with $(df)^N$ in place of $(2f)^N$, and with $\log(d/p)$ in place of $\log(2/p)$.

\subsection{Random codes for weak noise}
\label{appcodes}

\begin{proposition}[Random codes]
\label{prcodes}
Let $\rho$ be an entangled two-qubit state that is not exempt, and let the entropy $h_*=-\Tr\rho_*\log_2\rho_*$ of the mixture $\rho_*$ of Bell states in Appendix~\ref{appcost} be less than one. There are numbers $c>0$ and $N_0$, which depend only on $\rho$, such that Bob can steer Alice with $N\geq N_0$ pairs behind filters $F_1,\dots,F_N$ with the parameters $r_1,\dots,r_N$ and any orientations if
\begin{equation}
 \sum_{j=1}^N\log\frac1{r_j}\leq c\,N\,2^{NE} .
 \label{codebound}
\end{equation}
\end{proposition}

For equal filters this is $\log(1/r)\leq c\,2^{NE}$, and the right side of Eq.~\eqref{accuracy} becomes $O(1)$. The condition $h_*<1$ is also that of hashing \cite{bdsw}, which is known to lead to steering with many pairs \cite{superactivation}.

\run{Codes} We begin with $N$ pairs in the state $\rho_*$ and include the filters at the end. The state $\rho_*^{\otimes N}$ is a mixture of the states $(A\otimes\id)\ket{\Phi_D}$ with the Pauli strings $A$ of $N$ qubits and probabilities $P(A)$. The identity has $P(\id)=f^N$, where $2f=2^E$. Let $V$ be a random stabilizer code of dimension $d=2^k$ with $k=\lfloor NE\rfloor-4$, that is, the common eigenspace of $2^{N-k}$ commuting strings. Alice projects her qubits on $V$ and announces before the setting is chosen whether this succeeds. Bob measures only complex conjugates of vectors in $V$. Then only those strings $A$ contribute that commute with the $2^{N-k}$ strings of the code. They act on $V$ as Pauli operators of $k$ qubits. A given string $A\neq\id$ is one of them with a probability of at most $2^{k-N}\leq f^N/16$.

\run{Few errors} Let $h_*<h_1<1$, and let $\mathcal T$ be the set of the at most $2^{h_1N}$ strings with $P(A)\geq2^{-h_1N}$. By Chernoff's bound all others together have a probability of at most $\varepsilon^2=2^{-a_0N}$ with a constant $a_0>0$. By Markov's inequality some code has the following three properties. The strings $A\neq\id$ that contribute have at most the total probability $f^N/4$, those outside $\mathcal T$ have at most $\varepsilon^2f^N/4$, and at most $f^N2^{h_1N}/4$ of them belong to $\mathcal T$. We use this code. If Bob also finds his qubits in the code, the block then contains the maximally entangled state of $V$ with a probability of at least $\frac45$. Let $A_0=\id,A_1,\dots,A_m$ be the operators on $V$ that belong to strings in $\mathcal T$, each taken once up to its sign. All other errors have at most the probability $\varepsilon^2$, and $m/d\leq8\cdot2^{-(1-h_1)N}$.

\run{The test} A setting is a random orthonormal basis $\{\ket{t_j}\}$ of $V$, as in Sec.~\ref{sectest}. If Bob announces $j$, Alice evaluates the operator
\begin{equation}
 G_t=\pr t-\frac14\id-\frac{R_t}{8\varepsilon^2},\quad R_t=\varepsilon^2\Bigl(\varepsilon^2\id+\sum_iA_i\pr tA_i^\dagger\Bigr)^{-1}
 \label{codetest}
\end{equation}
with $t=t_j$. For every unit vector $\ket\lambda$ of $V$
\begin{equation}
 \langle\lambda|R_t|\lambda\rangle=\min_z\bigl(\|\lambda-A_zt\|^2+\varepsilon^2|z|^2\bigr),\quad A_z=\sum_iz_iA_i ,
 \label{ridge}
\end{equation}
where $z$ runs over the vectors in $\mathbb C^{m+1}$. The operator $R_t$ thus measures how far a state is from the span of the few states $A_i\ket t$ into which the noise turns $\ket t$. For these states themselves it is at most $\varepsilon^2$. The mean of $G_t$ after an announcement is therefore at least $\frac45-\frac14-\frac{2\varepsilon^2}{8\varepsilon^2}=\frac3{10}$.

\run{Hidden states} We use only bases in which $|\langle t_j|A|t_j\rangle|\leq a_3(N/d)^{1/2}$ for all $j$ and all Pauli operators $A\neq\id$ of $V$. For a suitable constant $a_3$ at least half of all bases have this property, by L\'evy's inequality \cite{ledoux}, so that the restriction to them at most doubles a probability. We show that for every unit vector $\ket\lambda$ of $V$ and a random vector $\ket t$ of these bases $\langle\lambda|G_t|\lambda\rangle$ is positive with a probability of at most $\mathrm e^{-a_1Nd}$, where $a_1>0$ is a constant and $N$ is large. If $\langle\lambda|G_t|\lambda\rangle>0$, then $|\langle t|\lambda\rangle|\geq\frac12$, and by Eq.~\eqref{ridge} there is a vector $z$ with $|z|^2\leq6$ and $\|\lambda-A_zt\|^2\leq6\varepsilon^2$. Since $\langle t|A_z|t\rangle$ differs from $z_0$ by at most $a_3|z|(mN/d)^{1/2}$, which is exponentially small, $|z_0|\geq\frac14$ for large $N$. The singular values of $A_z$ thus add up to at least $|\Tr A_z|=d\,|z_0|\geq d/4$, and their squares to $\Tr A_z^\dagger A_z=d\,|z|^2\leq6d$. The $m'=\lfloor d/400\rfloor$ largest ones add up to at most $(6dm')^{1/2}\leq d/8$. The mean of the others and hence each of the $m'$ largest ones is at least $1/8$.

For a fixed $z$ the condition $\|\lambda-A_zt\|\leq4\varepsilon$ therefore confines $m'$ components of $\ket t$, in a suitable basis, to a ball of radius $32\varepsilon$. As their joint density is at most $(d/\pi)^{m'}$, this has at most the probability $(32\varepsilon)^{2m'}d^{m'}/m'!$, which is $\mathrm e^{-a_0m'N\log2+O(d)}$. Since $\|A_z-A_{z'}\|\leq(m+1)^{1/2}|z-z'|$, it is enough to treat a net of $\mathrm e^{O(mN+N)}$ of these vectors $z$, and $m/d$ is exponentially small. This proves the claim.

\run{Result} In an LHS model the mean score of a setting is at most $d\,\mathrm e^{-a_1Nd}$, because it is at most the sum of the positive values of all $\langle\lambda|G_{t_j}|\lambda\rangle\leq1$. Bob undoes the filters $F_j$, applies his part of the filters that lead to $\rho_*$, and finds his qubits in the code. If Alice's operations have succeeded, all this succeeds with a probability of at least $\mathrm e^{-a_2N}\prod_jr_j^2$ with a constant $a_2$. He can steer Alice if $\frac3{10}$ of this number exceeds $d\,\mathrm e^{-a_1Nd}$. Since $d\geq2^{NE}/32$, Eq.~\eqref{codebound} with a small $c$ guarantees this for large $N$. As before, finitely many bases suffice. \qed

\section{Zero-error entanglement cost and Theorem~\ref{thpairs}}
\label{appcost}

\subsection{Local filters and the constant $\Cs$}

Invertible local filters $A\otimes B$ multiply all four numbers $w_i$ by the same factor, because $A^{\mathsf T}\sigma_yA=(\det A)\,\sigma_y$, so that they do not change $\Cs$. The sum $w_1+w_2+w_3+w_4$ is the fidelity of $\rho$ and $(\sigma_y\otimes\sigma_y)\rho^*(\sigma_y\otimes\sigma_y)$. It is at most one, and it equals one exactly if both reduced states of $\rho$ are maximally mixed. No filter therefore leads to a concurrence above $\Cs$. If no null vector of $\rho$ has product form, suitable invertible filters lead to a state $\rho_*$ with maximally mixed reduced states \cite{kent,vdd}. In suitable local bases it is a mixture of the four Bell states, and its concurrence is $\Cs$. The largest weight of a Bell state in it is $f=(1+\Cs)/2$ \cite{wootters}, so that $2f=2^E$ by Theorem~\ref{thebits}. These filters do not depend on $r$.

If $\rho$ has a null vector of product form, the overlap $(1+\Cs)/2$ may only be approached \cite{kent,vdd}, which is enough for the lower bound in Eq.~\eqref{snbounds}.

Entangled sources have $\Cs>0$ and thus $E>0$. If $\Cs=1$, then $w_2=w_3=w_4=0$. If $\rho$ is pure, some product vector is orthogonal to it. Otherwise some $\ket{x_2}\neq0$ is a product vector. Then $\ket{\tilde x_2}$ is a product vector as well, and $\langle x_i|\tilde x_2\rangle=w_2\delta_{i2}=0$ for all $i$. In both cases $\rho$ has a null vector of product form, so that it is exempt. All other sources have $0<E<1$, as stated in Theorem~\ref{thpairs}.

\subsection{Sources of rank three}
\label{apprank}

Every space of two dimensions in $\mathbb C^2\otimes\mathbb C^2$ contains a product vector. A source that is neither exempt nor of full rank therefore has rank three, and its null vector is entangled. A filter of Alice's, which changes neither $\nba$ nor $E$, turns this vector into the singlet. Let $\sigma_{\rm s}$ be the average of $\pr u\otimes\pr u$ over all pure states $\ket u$ of a qubit. This state is separable, and it is one third of the projector on the space orthogonal to the singlet, so that $\rho\geq t\sigma_{\rm s}$ for some $t>0$. Let the superscript $\mathsf T_B$ denote the partial transposition on Bob's side in the basis of his filter. The state $\sigma_{\rm s}^{\mathsf T_B}=(\id+2\pr\Phi)/6$ is separable as well and at least $\id/6$. Hence
\begin{equation}
 \rho^{\otimes N}=R_1+R_2^{\mathsf T_B}+\Bigl(\frac t6\Bigr)^N\id
 \label{rankthreen}
\end{equation}
with the positive operators $R_1=\rho^{\otimes N}-(t\sigma_{\rm s})^{\otimes N}$ and $R_2=(t\sigma_{\rm s}^{\mathsf T_B})^{\otimes N}-(t\id/6)^{\otimes N}$. By Eq.~\eqref{telescope} both are mixtures of pure states of Schmidt rank at most $K$ with the $K$ of Eq.~\eqref{ranks}. In $R_2$ only one pair in each term is entangled. For every operator $X$ of Bob's
\begin{equation}
 \Tr_B[(\id\otimes X)R_2^{\mathsf T_B}]=\Tr_B[(\id\otimes X^{\mathsf T})R_2] ,
 \label{transposed}
\end{equation}
and the operators $(\FN M_{b|x}\FN)^{\mathsf T}=\FN M_{b|x}^{\mathsf T}\FN$ describe a measurement behind the same filters. It is therefore enough to find LHS models for $R_1$ and for $R_2$, each together with one half of the white noise. Lemma~\ref{leblock} provides them. Indeed, let $R$ stand for $R_1$ or $R_2$, and let $\chi=R+\delta\,\id/2^N$ with $\delta=\frac12(t/3)^N$. The reduced operator $\chi_A$ is at most $\id$, so that $\chi-\delta\,\chi_A\otimes\id/2^N$ is the sum of $R$ and a product of positive operators. Up to normalization $\chi$ thus has the form of Eq.~\eqref{noisy}. Since $\log(1/\delta)$ is of order $N$, Bob cannot steer if $\log(1/r)$ exceeds a multiple of $N2^{NE}$.

\subsection{A smaller stock}
\label{appstock}

We now show that Bob cannot steer Alice if $\log(1/r)$ exceeds a multiple of $2^{NE}$, without the factor $N$. This is the lower bound in Eq.~\eqref{accuracy}. The stock of Sec.~\ref{secblock} treats all rare outcomes alike. But outcomes with many qubits in $\ket1$ are much rarer than others, and those with few of them lie close to a small space.

Let $\delta$ and $K$ be those of Sec.~\ref{seclower} or of the preceding section, so that $K<4\cdot2^{NE}$ and $\log(1/\delta)$ is of order $N$. Let $0<\alpha<\frac12$ have a binary entropy below $E$, let $V$ be spanned by the strings with at most $\alpha N$ ones, and let $d'$ be the dimension of $\Pi V$. It is at most the number of these strings, so that $Nd'/2^{NE}\to0$ for $N\to\infty$. We use the symbols of Sec.~\ref{secblock} and denote by $u_j'$ the weight of $Q_j$ outside $V$. Rare outcomes form three classes.

(i) If $x_j\leq\varepsilon$, a cap of the larger size $\frac12$ is enough: $T_j$ is a mixture of all states and of the states with $1-\Tr P\lambda\leq\frac12$, with a density of at most $2^{K-1}$.

(ii) If $x_j>\varepsilon$ and $u_j'\leq\varepsilon^2$, the distance of the unit vector along $\Pi Q_j$ from $\Pi V$ is at most $(u_j'/x_j)^{1/2}\leq\sqrt\varepsilon$, and that of the vectors in its cap is at most $2\sqrt\varepsilon$. The states within this distance of $\Pi V$ have at most the share $2^K(4\varepsilon)^{K-d'}$ of all states in the range of $\Pi$. The stock needs the density $w\,\varepsilon^{1-K}$ only there and $w$ elsewhere.

(iii) The remaining outcomes have $u_j'>\varepsilon^2$ and thus at most the total weight $2^Nr^{2\alpha N}/\varepsilon^2$, because in Eq.~\eqref{average} every string with more than $\alpha N$ ones has at most the weight $r^{2\alpha N}$. For them the density $2^Nr^{2\alpha N}\varepsilon^{-K-1}$ is enough.

The total weight of the stock is therefore at most
\begin{equation}
 w\,(2^K+1+8^K\varepsilon^{1-d'})+2^N\,r^{2\alpha N}\,\varepsilon^{-K-1} .
 \label{smallstock}
\end{equation}
It takes the place of $s$ in Eq.~\eqref{likely}. The logarithms of $1/\varepsilon$, $1/\theta$, and $D/\delta$ are of order $N$. If $\log(1/r)$ exceeds a large multiple of $2^{NE}$, both terms are much smaller than $\delta/(DK)$, Eq.~\eqref{likely} holds, and Bob cannot steer. \qed

\section{Large blocks: proof of Theorem~\ref{thtrade}(a)}
\label{appone}

With a suitable filter and a suitable function of $n_\beta$ on Alice's side the test of Sec.~\ref{secone} works for every entangled source of full rank.

\subsection{Preparation by Alice}
\label{appprep}

All preparations of Alice take place before the settings are chosen, preserve LHS models, and multiply the total number of pairs only by a constant. Let $\rho_{kl}=\langle k|\rho|l\rangle$ as in Eq.~\eqref{ydef}. For an entangled source $\rho_{11}-\rho_{01}\rho_{00}^{-1}\rho_{10}$ has a negative eigenvalue \cite{ph}. We choose a vector $\ket{\alpha_1}$ with
\begin{equation}
 \langle\alpha_1|\rho_{11}|\alpha_1\rangle=\tilde y^2\,\langle\alpha_1|\rho_{01}\rho_{00}^{-1}\rho_{10}|\alpha_1\rangle,\qquad\tilde y<1,
 \label{onevector}
\end{equation}
and put $\ket{\alpha_0}=\rho_{00}^{-1}\rho_{10}\ket{\alpha_1}$. Alice applies the filter $\ket0\!\langle\alpha_1|+\mu\,\ket1\!\langle\alpha_0|$, up to a factor, to each of her qubits and tells Bob which pairs she keeps. Then both parties rotate their qubits by $\operatorname{diag}(1,\mathrm e^{\mathrm i\varphi})$ and $\operatorname{diag}(1,\mathrm e^{-\mathrm i\varphi})$ with a random phase $\varphi$ for each pair that is announced as well. From now on we consider only the pairs that she keeps. Let $p_{kl}$ be the diagonal elements of these pairs for the states $\ket{kl}$, up to a common factor and with Alice's qubit first, let $p_l=p_{0l}+p_{1l}$, and let $c$ be the element between $\langle00|$ and $\ket{11}$. These numbers belong to the source before Bob's filter, which multiplies $p_{01}$ and $p_{11}$ by $r^2$ and $c$ by $r$. All other elements vanish in the mean over $\varphi$, and
\begin{equation}
 \sqrt{p_{01}p_{10}}=\tilde y\,|c|\qquad\text{for all }\mu>0 .
 \label{xform}
\end{equation}
Only this mean matters below, because the mean score of the filtered pairs is linear in their state, whereas the bounds for hidden states hold for every $\varphi$.

Put $\bar n=p_{10}/p_0$ and $g=|c|^2/(p_0p_1)$. By Eq.~\eqref{xform} the ratio $\bar n/g=p_{10}(p_{01}+p_{11})/|c|^2$ is the sum of $\tilde y^2$ and a term proportional to $\mu^2$. We fix $\mu$ so small that $\bar n<g$. For $\rho_v$ with $v>\frac12$ this holds even without a filter of Alice's, because then $\bar n=\nu/2$ and $g=v^2$.

\subsection{Mean value after an announcement}
\label{appvalue}

Let $D_\beta(z)=\exp(za_\beta^\dagger-z^*a_\beta)$ be the displacement operator of the mode $\beta$. Alice evaluates operators $X_\beta=\int\chi(z)\,D_\beta(z)\,d^2z$ with $\int(1+|z|)\,|\chi(z)|\,d^2z<\infty$. For $(1-\kappa)^{n_\beta}$ with $1<\kappa<2$ the function $\chi(z)$ is $\mathrm e^{-|z|^2(1/\kappa-1/2)}/(\pi\kappa)$, and for operators with a finite matrix in the number basis it is a polynomial times $\mathrm e^{-|z|^2/2}$.

Here $\beta=\beta_k^*$ is Alice's mode if Bob announces $k$. After this announcement the mean value of $D_\beta(z)$ is
\begin{equation}
 (1-g|z|^2)\,\mathrm e^{-(\bar n+1/2)|z|^2} ,
 \label{onelimit}
\end{equation}
up to an error of order $\sum_i|\beta_i|^4$ for given $z$, which tends to zero for a random $\beta$ and $N\to\infty$. Indeed, $D_\beta(z)$ displaces qubit $i$ by $z\beta_i$. With the operators that Bob's $\ket0$ and $\ket1$ leave on Alice's side its mean value is exactly
\[
 \mathrm e^{-t/2}\Bigl[\sum_ib_i\Bigl(1-\frac{p_{11}}{p_1}tb_i\Bigr)\prod_{l\neq i}f_l-gt\sum_{i\neq j}b_ib_j\!\prod_{l\neq i,j}\!f_l\Bigr]
\]
for every $r$, where $t=|z|^2$, $b_i=|\beta_i|^2$, and $f_l=1-\bar ntb_l$. Since the mean value of $D_\beta(z)$ has at most the modulus one and $\chi(z)$ is integrable, the limit may be taken under the integral over $z$. For $(1-\kappa)^{n_\beta}$ this gives $\bar G=[1-\kappa g/(1+\kappa\bar n)]/(1+\kappa\bar n)$ and thus Eq.~\eqref{onewerner} for $\rho_v$ without a filter of Alice's. Some $\kappa<2$ leads to $\bar G<0$ if $g>\bar n+\frac12$, which for $\rho_v$ means $v>(\sqrt{17}-1)/4\simeq0.781$.

\run{All sources} For stronger noise Alice evaluates a function $W(n_\beta)$ with finitely many nonzero values. Let $R(x)$ be a real polynomial, and let $W(k)$ be $k!$ times the coefficient of $x^k$ in $R(x)^2$. In a coherent state with the intensity $x$ the mean value of $W(n_\beta)$ is then $\mathrm e^{-x}R(x)^2\geq0$. Equation~\eqref{onelimit} belongs to a combination of coherent states in which the intensity $x$ has the weight $\mathrm e^{-x/\bar n}(1-g/\bar n+gx/\bar n^2)/\bar n$. Since $\bar n<g$, this weight is negative near $x=0$. With $u=(1+\bar n)\,x/\bar n$ the mean value of $W(n_\beta)$ after an announcement therefore tends to
\begin{equation}
 \bar G=\frac1{1+\bar n}\int_0^\infty\mathrm e^{-u}\,\Bigl[1-\frac g{\bar n}+\frac{g\,u}{\bar n\,(1+\bar n)}\Bigr]R(x)^2\,du .
 \label{photonscore}
\end{equation}
With the Laguerre polynomials $L_j$ and $\gamma_j=1-j/(J+1)$ take $R(x)=\sum_{j=0}^J\gamma_jL_j(u)$. By their orthogonality and their recurrence relation the mean of $u$ with the weight $\mathrm e^{-u}R(x)^2$ is $\sum_j(j+1)(\gamma_j-\gamma_{j+1})^2/\sum_j\gamma_j^2=3/(2J+3)$. Hence $\bar G<0$ if $3/(2J+3)<(1+\bar n)(1-\bar n/g)$, that is, for all large $J$. Finally we divide $W$, and with it $\bar G$, by the largest $|W(k)|$.

\subsection{Random modes look classical: proof of Lemma~\ref{lemodes}}
\label{appmodes}

We prove Lemma~\ref{lemodes} for all Hermitian operators $X_\beta$ of the form given in Sec.~\ref{appvalue} that have a nonnegative mean value in every coherent state. This includes $(1-\kappa)^{n_\beta}$.

\run{Occupied modes} Let $0<s_0\leq\frac12$. The mode $a_\beta=\sum_i\beta_i^*a_i$ contains on average $\langle a_\beta^\dagger a_\beta\rangle_\varrho=\beta^\dagger\mathsf M\beta$ excitations with the matrix $\mathsf M_{ij}=\langle a_j^\dagger a_i\rangle_\varrho$, whose trace is at most $N$. Its eigenvectors with eigenvalues of at least $n_0=4/s_0^2$ thus span a space $\mathcal V_1$ of dimension at most $s_0^2N/4$. Let $\mathcal V_2$ be the orthogonal complement and $N_2$ its dimension. Write $\beta=s\,f_1+\sqrt{1-s^2}\,f_2$ with unit vectors $f_1\in\mathcal V_1$ and $f_2\in\mathcal V_2$ ($s=0$ if there is no such $f_1$). The mean of $s^2$ is at most $s_0^2/4$, and $s>s_0$ has an exponentially small probability. For fixed $f_1$ and $s\leq s_0$ the unit vector $f_2\in\mathcal V_2$ is random.

\run{The value changes slowly with $f_2$} For a unit vector $\beta$ the displacement operator of the mode is $D_\beta(z)=\mathrm e^{-|z|^2/2}\,\mathrm e^{za_\beta^\dagger}\,\mathrm e^{-z^*a_\beta}$. If $\beta$ changes by $d\beta\in\mathcal V_2$, it changes by $z\,a_{d\beta}^\dagger D_\beta(z)-z^*D_\beta(z)\,a_{d\beta}$. The modes in $\mathcal V_2$ contain at most $n_0$ excitations on average, that is, $\langle a_{d\beta}^\dagger a_{d\beta}\rangle_\varrho\leq n_0|d\beta|^2$. By the Cauchy--Schwarz inequality $\Tr\varrho\,X_\beta$ changes at most by $L\,|d\beta|$ with $L=2\sqrt{n_0}\int|z\,\chi(z)|\,d^2z$. This number does not depend on $N$ and $\varrho$. By L\'evy's inequality \cite{ledoux} on a sphere of real dimension $2N_2-1$ the value falls below its mean over $f_2$ by more than $\delta/2$ with a probability of at most $\exp[-(N_2-1)\delta^2/(4L^2)]$.

\run{In the mean over $f_2$ the mode is almost classical} The mean does not change if $\varrho$ is averaged over all unitary transformations of the modes in $\mathcal V_2$. Then the number $n$ of excitations in $\mathcal V_2$ is a classical random variable. For given $n$ the mode $f_1$ is in some state $\sigma_n$, and the mode $f_2$ is independent of it and contains $l$ excitations with the probability $\binom{n-l+N_2-2}{N_2-2}/\binom{n+N_2-1}{N_2-1}$. For $N_2\to\infty$ this becomes a thermal state with the mean number $m=n/N_2$, uniformly for bounded $m$, and large $m$ are rare, because the mean of $m$ is at most $N/N_2$. The mode $\beta$ thus arises from a mode in the state $\sigma_n$ by a loss with the transmission $s^2$ and an environment in a thermal state with the mean number $m$. If $(1-s^2)\,m\geq s^2$, the result is a mixture of coherent states for every $\sigma_n$. For equality its $P$ function is the $Q$ function of $\sigma_n$, rescaled by the factor $s$ in the amplitude. If $m$ is smaller, we replace it by $s^2/(1-s^2)$. This changes the state of the environment, and hence that of the mode $\beta$, at most by $2s^2$ in trace norm. The mean over $f_2$ is therefore at least $-2s_0^2\|X_\beta\|$, up to a term that vanishes for $N\to\infty$, uniformly in $\varrho$. For a small $s_0$ and a large $N$ it exceeds $-\delta/2$. \qed

\subsection{Settings and pairs in total}
\label{appcount}

This section uses only the following properties of a test and thus applies also to those of Sec.~\ref{strongnoise}. A setting is a random orthonormal basis of $D\geq N^{n+1}$ vectors $q$. Bob announces each of them with the same probability $P_{\rm a}/D$, where $P_{\rm a}$ is of order $Dr^{2h}$. After the answer $q$ Alice measures an operator $\mathcal G_q$ with $\|\mathcal G_q\|\leq1$ on a number of qubits of order $N$. Its mean value after the answer, averaged over $q$, tends to a number $\bar G<0$ for $N\to\infty$. Finally, with $\delta=|\bar G|/4$ there is a number $A>0$ such that, for large $N$, every state $\varrho$ of these qubits has $\Tr\varrho\,\mathcal G_q\leq-\delta/4$ with a probability of at most $\mathrm e^{-AN^{n+1}}$ for a random $q$. In the test of this Appendix $q$ is a vector $\beta_k$, $D=N$, $n=0$, and $h=1$, and the statements on $\mathcal G_q$ follow from Sec.~\ref{appvalue} and Lemma~\ref{lemodes}.

If Bob announces $q$, Alice's score is minus her result minus $\delta$, and otherwise it is zero. For a random setting the quantum mean of this score is on average close to $3P_{\rm a}|\bar G|/4$. Take $S$ independent random settings with equal weights. For large $N$ and $S$ the mean quantum score is then at least $P_{\rm a}|\bar G|/2$ with a probability of at least one half, by Chebyshev's inequality.

\run{Settings} For a hidden state $\varrho$ let $\mathcal Y(\varrho)$ be the set of the settings in which $\Tr\varrho\,\mathcal G_q<-\delta/2$ for some $q$ of the basis. In all other settings every announcement has a mean score of at most $-\delta/2$. We show that $|\mathcal Y(\varrho)|\leq2N_{\rm f}$ with $N_{\rm f}=\lceil64\log D_A/\delta^2\rceil$, where $D_A$ is the dimension of Alice's space, as in online learning of quantum states \cite{online}.

Keep a prediction $\varrho'=\mathrm e^H/\Tr\mathrm e^H$, beginning with $H=0$, and go through the settings in $\mathcal Y(\varrho)$ in the order of their numbers. In each of them let $\mathcal G$ be one of the operators $\mathcal G_q$ with $\Tr\varrho\,\mathcal G<-\delta/2$. If $\Tr\varrho'\mathcal G>-\delta/4$, the prediction has failed, and $-\frac\delta8\mathcal G$ is added to $H$. Since $\Tr\mathrm e^{H+X}\leq\Tr(\mathrm e^H\mathrm e^X)$ and $\mathrm e^X\leq\id+X+X^2$ for $\|X\|\leq1$, each failure raises $\log\Tr\mathrm e^H$ by at most $\frac3{64}\delta^2$, whereas it raises $\Tr\varrho H\leq\log\Tr\mathrm e^H$ by at least $\frac1{16}\delta^2$. As $\log\Tr\mathrm e^H$ begins at $\log D_A$, there are at most $N_{\rm f}$ failures. The list of the earlier failures, with their outcomes $q$, fixes the prediction for each setting. Fix which settings and which of their outcomes are on the list, but not whether the predictions fail there. For given bases of these settings the other bases are still random and independent, and each of them has an outcome with $\Tr\varrho'\mathcal G_q\leq-\delta/4$ with a probability of at most $D\,\mathrm e^{-AN^{n+1}}$ by the last property. There are at most $(\mathrm eSD/N_{\rm f})^{N_{\rm f}}$ lists and at most $(\mathrm eS/N_{\rm f})^{N_{\rm f}}$ sets of $N_{\rm f}$ further settings. More than $N_{\rm f}$ such settings therefore occur for some list with a probability of at most $(\mathrm e^{2-AN^{n+1}}S^2D^2/N_{\rm f}^2)^{N_{\rm f}}$. If
\begin{equation}
 \mathrm e^{2-AN^{n+1}}S^2D^2\leq\frac{N_{\rm f}^2}4 ,
 \label{listcondition}
\end{equation}
some choice of the settings has no such list and at least the quantum score above. This one choice works for all hidden states at once, because the sum runs over the lists and not over $\varrho$. An LHS model then reaches at most the mean score $2N_{\rm f}/S$, and Bob can steer Alice if $S>4N_{\rm f}/(P_{\rm a}|\bar G|)$. Since $\log D_A$ is of order $N\leq D$, this limit is at most of order $r^{-2h}$. For such $S$ Eq.~\eqref{listcondition} holds if $N^{n+1}$ exceeds a constant multiple of $\log(1/r)$.

\run{Pairs in total} Now let the parties use $N_{\rm b}$ blocks with random settings, and let Alice accept if the sum $s_{\rm t}$ of the scores exceeds $\bar m|\bar G|/4$ with $\bar m=N_{\rm b}P_{\rm a}$. For the filtered pairs the mean of $s_{\rm t}$ is at least $\bar m|\bar G|/2$ and its variance at most $4\bar m$. By Chebyshev's inequality she rejects them with a probability of at most $64/(\bar m\bar G^2)$.

In an LHS model the hidden state of a block may depend on all earlier blocks, but not on the setting. Let $0<\theta\leq\delta/8$. If the setting does not belong to $\mathcal Y(\varrho)$, the mean of $\mathrm e^{\theta s}$ for the score $s$ of a block is at most one, because $|s|\leq2$ and $\mathrm e^z\leq1+z+z^2$ for $|z|\leq1$. Otherwise it is at most $\mathrm e^\theta\leq1+2\theta$, because $s<1$. The mean over all settings is thus at most $\mathrm e^{4\theta N_{\rm f}/S}$, and the mean of $\mathrm e^{\theta s_{\rm t}}$ is at most $\mathrm e^{4\theta N_{\rm b}N_{\rm f}/S}$. For $S\geq32N_{\rm f}/(P_{\rm a}|\bar G|)$ this is at most $\mathrm e^{\theta\bar m|\bar G|/8}$, so that Alice accepts with a probability of at most $\mathrm e^{-\theta\bar m|\bar G|/8}$. Both probabilities are at most $1/6$ for a suitable constant $\bar m$. The $N_{\rm b}=\bar m/P_{\rm a}$ blocks of order $N$ pairs then contain at most of order $r^{-2h}$ pairs in total. To fix this number in advance, the parties prepare $2N_{\rm b}$ blocks and reserve in each of them twice as many pairs for every preparation of Alice's as it needs on average. What passes one preparation is regrouped within the block for the next one. A block in which too few pairs pass is discarded before its setting is chosen. For the filtered pairs and large $N$ this has at most the probability $\frac14$, by Chernoff's bound. The first $N_{\rm b}$ of the other blocks are used. Alice rejects if there are fewer, which then has at most the probability $\mathrm e^{-N_{\rm b}/12}\leq1/6$ and does not help an LHS model. The filtered pairs are thus rejected with a probability of at most $\frac16+\frac16=\frac13$. This proves Theorem~\ref{thtrade}(a). \qed

\section{Small blocks: proof of Theorem~\ref{thtrade}(b)}
\label{appsmall}

The LHS model follows the outline in Sec.~\ref{secslow}. We refine the outcomes to rank one and assign to each a level, the largest number of excitations with a noticeable weight. Caps serve the levels from $1$ to $n$, as in Sec.~\ref{secblock}. Outcomes of higher levels have hidden states reserved for each setting (Sec.~\ref{appmany}), or never occur (Sec.~\ref{appfewblocks}).

Let the source contain white noise of weight $0<\nu<1$. We may assume $N\geq n+1$, because Bob can ignore pairs of a larger block. By Eq.~\eqref{product} we need operators $\Lambda\geq0$, the same for all settings, that supply the operators $\pi_j\cD(Q_j)$ of all outcomes. Let $|\mathbf s|$ be the number of ones in the string $\mathbf s$, $D_i=\binom Ni$ the number of strings with $|\mathbf s|=i$, $V_l$ the span of the strings with $|\mathbf s|\leq l$, $\Pi_l$ its projector, and $d_l=D_0+\dots+D_l$ its dimension. For a vector $q$ let $p_i(q)$ be its weight on the strings with $|\mathbf s|=i$. Since $\sum_j\pi_jQ_j=\FN^2/\Tr\FN^2$,
\begin{equation}
 \sum_j\pi_jp_i(Q_j)\leq D_ir^{2i} .
 \label{levelweights}
\end{equation}
Put $R=(2-\nu)/\nu$ and $\tau=\cD(\pr{0\cdots0})$. The operator $\tau$ describes the outcomes close to $\ket{0\cdots0}$, and everything is compared with it.

\subsection{Tools}

\run{A frame of product states} As in Ref.~\cite{noisysep} there are product states $\Lambda_\gamma$ with a fixed probability distribution $d\gamma$ and functions $\phi_X(\gamma)$, linear in $X$, with
\begin{gather}
 \cD(X)=\int\phi_X(\gamma)\,\Lambda_\gamma\,d\gamma,\nonumber\\
 |\phi_X(\gamma)|\leq\sum_{\mathbf s,\mathbf s'}|X_{\mathbf s\mathbf s'}|\,(4R)^{(|\mathbf s|+|\mathbf s'|)/2},\quad\phi_{\pr{0\cdots0}}=1 .
 \label{frame}
\end{gather}
We call $\phi_X$ the frame function of $X$. For one qubit let $\tau_0=1-\nu/2$ and $\tau_1=\nu/2$. Take with probability one half the basis state $\ket a$ with the probability $\tau_a$, and otherwise the state $\sqrt{\tau_0}\ket0+\sqrt{\tau_1}\,\mathrm e^{\mathrm i\varphi}\ket1$ with a random phase. The function for $\ket0\!\langle1|$ vanishes for the first kind and is $2(1-\nu)\,\mathrm e^{\mathrm i\varphi}/\sqrt{\tau_0\tau_1}$ for the second. The function for $\pr1$ vanishes for the second kind and is $2\langle b|\cD_\nu(\pr1)|b\rangle/\tau_b$ for the basis state $b$. The function for $\pr0$ is $1$. All these numbers obey the bound for $N=1$, and products of them give Eq.~\eqref{frame}. For a unit vector $q$ put $\xi_i(q)=[(4R)^iD_ip_i(q)]^{1/2}$. The components with $|\mathbf s|=i$ contribute at most $\xi_i(q)$ to $\sum_{\mathbf s}|q_{\mathbf s}|(4R)^{|\mathbf s|/2}$.

\run{Noise floor} For every projector $\lambda$ in $V_l$
\begin{equation}
 \cD(\lambda)\geq R^{-l}\,p_l(\lambda)\,\tau,\qquad\cD(\Pi_l)\leq d_lR^l\,\tau .
 \label{floor}
\end{equation}
For the first relation write $\cD$ as a mixture over the sets of qubits that are replaced by noise. If such a set contains the $l$ ones of a string $\mathbf t$ with $|\mathbf t|=l$, the part of $\lambda$ with $\mathbf t$ at these positions leaves all other qubits in $\ket0$. The sum over these sets is $|\lambda_{\mathbf t}|^2$ times $\nu\id/2$ for the qubits in question and $\cD_\nu(\pr0)$ for the others, and $\nu\id/2\geq R^{-1}\cD_\nu(\pr0)$. The second relation follows from $\cD_\nu(\pr1)\leq R\,\cD_\nu(\pr0)$.

\run{Levels} Fix $n\geq1$ and put $B=\sum_{i\leq n}[(4R)^iD_i]^{1/2}$. Starting with $\chi_1=1/20$ define $\theta_l=\chi_l^2/[(4R)^lD_l]$ and $\chi_{l+1}=\theta_l/(70BR^l)$ for $l=1,\dots,n$, and $\chi_i=2^{n+1-i}\chi_{n+1}$ for $i>n+1$. The level of an outcome is the largest $i$ with $\xi_i(Q_j)>\chi_i$, or zero if there is none. For fixed $n$ and $\nu$ all $1/\chi_i$ with $i\leq n+1$, all $1/\theta_l$, and $B$ are at most powers of $N$. An outcome of level $l$ has $p_l>\theta_l$.

\subsection{Many settings}
\label{appmany}

\run{Levels above $n$: reserved states} By Eq.~\eqref{levelweights} the outcomes of level $i$ have at most the weight $D_i^2(4Rr^2)^i/\chi_i^2$. With $\mathcal E=4RN^2r^2\leq1/9$ those with levels above $n$ have at most the weight $w_{n+1}=2\mathcal E^{n+1}/\chi_{n+1}^2$. We reserve the operators $\pi_j\cD(Q_j)$ of these outcomes for each setting separately. Let $Y'=\sum\pi_jQ_j$ be the sum of these outcomes for one setting without the noise. Its diagonal elements add up to at most $w_{n+1}$, and each is at most $r^{2|\mathbf s|}$, so that
\begin{multline}
 |\phi_{Y'}|\leq\Bigl(\sum_{\mathbf s}\sqrt{\langle\mathbf s|Y'|\mathbf s\rangle}\,(4R)^{|\mathbf s|/2}\Bigr)^2\\
 \leq\bigl(B\sqrt{w_{n+1}}+2\mathcal E^{(n+1)/2}\bigr)^2\leq\frac{12B^2}{\chi_{n+1}^2}\,\mathcal E^{n+1} .
 \label{reserved}
\end{multline}

\run{Levels from $1$ to $n$: caps} Let the outcome $Q=\pr q$ have the level $l$, and let $x$ be the power of two with $x/2<p_l(q)\leq x$. Let $P$ be the projector on $\Pi_l\ket q$. In $V_l$ we use caps of weight $\varepsilon^{d_l-1}$ with $\varepsilon=x/(16R^{2l})$, as in Sec.~\ref{secblock}. Their mean state is $(1-\varepsilon)P+\varepsilon\Pi_l/d_l$. All $\lambda$ in the cap have $x/6\leq p_l(\lambda)\leq2x$ by the triangle inequality. With $f=x/(12R^l)$ the operators
\begin{equation}
 \cD(\lambda)-\varepsilon\,\cD(\Pi_l)/d_l-f\,\tau
 \label{hiddenops}
\end{equation}
are thus nonnegative by Eq.~\eqref{floor}, and their mean over the cap is $(1-\varepsilon)\cD(P)-f\tau$. We use them as hidden operators and give them to the outcome with $\alpha=\langle q|\Pi_l|q\rangle/(1-\varepsilon)$ times the density $\varepsilon^{1-d_l}$ in the cap. What is missing is $\alpha f\tau+\cD(X)$ with $X=Q-\langle q|\Pi_l|q\rangle P$. By the choice of the $\chi_i$, $|\phi_X|\leq2B\cdot2\chi_{l+1}+(2\chi_{l+1})^2\leq\alpha f$, so that the frame supplies it with nonnegative densities below one.

By Eq.~\eqref{levelweights} the outcomes with given $l$ and $x$ have at most the weight $2D_lr^{2l}/x$. For all settings together it is enough to provide the operators~\eqref{hiddenops} for all $\lambda$ in $V_l$ with $x/6\leq p_l(\lambda)\leq2x$ with the density $3D_lr^{2l}\varepsilon^{1-d_l}/x$. For a random $\lambda$ in $V_l$ the probability of $p_l(\lambda)\leq2x$ is at most $\binom{d_l-1}{D_l}(2x)^{D_l}$. For each of the at most $1+\log_2(1/\theta_l)$ values of $x$ the total weight of these operators is at most
\begin{equation}
 3D_l\,r^{2l}\binom{d_l-1}{D_l}2^{D_l}\,(16R^{2l})^{d_l-1}\,x^{-d_{l-1}} .
 \label{poolweight}
\end{equation}
Since $1/x\leq1/\theta_l$ is at most a power of $N$ and $d_{l-1}$ is of order $N^{l-1}$, the logarithm of the number that multiplies $r^{2l}$ is at most a constant times $N^l$. All this stock is negligible if $\log(1/r)\geq c_nN^n$ with a suitable constant $c_n$.

\run{Level zero} These outcomes are likely and close to $\ket{0\cdots0}$, with $\phi_{Q_j}\geq3/4$. Let $Y$ be the operator for which $\cD(Y)$ is the sum of all hidden operators provided so far, including the reserved ones of all $S$ settings and a stock of the frame with the density $\sum_{i=1}^nD_i^2(4Rr^2)^i/\chi_i^2$, which is at least the total weight of the levels from $1$ to $n$ in every setting. If $\log(1/r)\geq c_nN^n$ and
\begin{equation}
 S\leq\frac{\chi_{n+1}^2}{120\,B^2(4RN^2)^{n+1}}\;r^{-2n-2},
 \label{manysettings}
\end{equation}
then $|\phi_Y|\leq1/4$, because the reserved operators contribute at most $1/10$ by Eq.~\eqref{reserved} and the rest is negligible. The remaining hidden operators are the states $\Lambda_\gamma$ with the density $\phi_{\FN^2/\Tr\FN^2-Y}(\gamma)>0$. For a given setting let $\pi_0$ be the total weight of the outcomes of level zero, and let $\cD(U)$ be the part of $\cD(Y)$ that the other outcomes leave unused. Then $|\phi_U|\leq1/2$, because the outcomes of the levels from $1$ to $n$ in one setting contribute at most a power of $N$ times $r^2$ to $\phi$. The outcomes of level zero receive shares proportional to $\pi_j$ of it and the states $\Lambda_\gamma$ with the densities $\pi_j[\phi_{Q_j}(\gamma)-\phi_U(\gamma)/\pi_0]$, which are positive because $\pi_0$ is close to one. These add up to the density above for every setting, so that all settings use the same hidden operators. In Eq.~\eqref{manysettings} the factor in front of $r^{-2n-2}$ is an inverse power of $N\leq\log(1/r)$. This proves the statement on settings in Theorem~\ref{thtrade}(b).

\subsection{Few blocks}
\label{appfewblocks}

The same model bounds the total number of pairs. This time no operators are reserved for the outcomes with levels above $n$. They receive the probability zero, and the sum $\cD(Y')$ of their operators is divided among the outcomes of level zero in proportion to $\pi_j$. This changes the densities of level zero by $\pi_j\phi_{Y'}/\pi_0$, which is small by Eq.~\eqref{reserved}. The result is an LHS model for any number of settings. In every setting its trace distance from the quantum operators is the total probability of the outcomes that are ignored. By Eqs.~\eqref{frame} and \eqref{reserved}
\begin{equation}
 \cD(Y')=\int\phi_{Y'}\Lambda_\gamma\,d\gamma\leq\frac{12B^2}{\chi_{n+1}^2}\,\mathcal E^{n+1}\,\tau ,
 \label{ignoredbound}
\end{equation}
because $\int\Lambda_\gamma\,d\gamma=\tau$. For the normalized state of the filtered pairs $\tau$ leaves on Alice's side the operator $(\rho_{00}/Z)^{\otimes N}$, up to the factor $(\Tr F^2)^N\leq1.1$. Its trace is at most one, because $\Tr\rho_{00}\leq Z$. The ignored outcomes of every setting thus have at most the probability
\begin{equation}
 w'=\frac{14B^2}{\chi_{n+1}^2}\,\mathcal E^{n+1} .
 \label{ignoredweight}
\end{equation}
For fixed $n$ and $\nu$ it is $r^{2n+2}$ times at most a power of $N$.

With $N_{\rm b}$ blocks the trace distances add up to at most $N_{\rm b}w'$. This holds also if the settings and the hidden states of a block depend on earlier blocks, because the bound holds for every setting, and if Alice first applies operations of her own and chooses the setting by their results. These operations map the hidden states of the model to other hidden states, and the errors of all results add up to at most $w'$ per block, because Eq.~\eqref{ignoredbound} bounds the ignored operators of all settings by the same operator. A successful test therefore needs at least $1/(3w')$ blocks. Since $N\leq\log(1/r)$, this proves Theorem~\ref{thtrade}(b). \qed

\section{General filters: proof of Theorem~\ref{thgeneral}}
\label{appgeneral}

\subsection{Operations that nearly break entanglement}

Let each of Bob's $d$-level systems pass a local operation with any Kraus operators $L_i$, and let $\rho\geq\nu\rho_A\otimes\id/d$. A record that Bob can read is part of the output. Define
\begin{equation}
 q=1-\frac{\sum_i\|L_i\|^2}{\sum_i\Tr(L_i^\dagger L_i)},
 \label{q}
\end{equation}
where $\|\cdot\|$ denotes the largest singular value. The filter of Eq.~\eqref{filter} has $q=r^2/(1+r^2)$, and $\pr0+r(\id-\pr0)$ has $q\leq(d-1)r^2$.

The Kraus operators for $N$ systems are the products $\LN$ of $N$ operators $L_i$. Outcome $b$ of measurement $x$ is traced back to $\sum_\LN\LN^\dagger M_{b|x}\LN$. We split each term separately into projectors. For each $\LN$ these terms have the average $\LN^\dagger\LN$, up to a factor, which does not depend on $x$. Let $P_\LN$ project on the state that $\LN$ transmits best, and call an outcome rare if $1-\Tr Q_jP_\LN>\theta$. Norms and traces are multiplicative under tensor products, so that the mean of $1-\Tr Q_jP_\LN$ is $1-(1-q)^N\leq Nq$. In the proof of Lemma~\ref{leblock} each $\LN$ now has its own fixed hidden state, given by $\Pi P_\LN\Pi$. What a measurement leaves unused of these states and of the stock is divided among the likely outcomes of all $\LN$ together, because a single $\LN$ may have none. The rest is unchanged. The Lemma thus holds with $D=d^N$ and with $Nq$ in place of $Nr^2$. For two-qubit sources of rank three that are not exempt it applies to both parts of Eq.~\eqref{rankthreen}, because Eq.~\eqref{transposed} only conjugates the $L_i$, which does not change $q$. Some set of $L_i$ has $q=0$ exactly if the operation breaks entanglement \cite{hsr}.

For entangled two-qubit sources that are not exempt Proposition~\ref{prmore} gives the matching upper bound if Bob can restore the source with a probability $p$ that is at least a fixed power of $q$. Erasure with the survival probability $\eta$ has the Kraus operators $\sqrt\eta\,(\ket0\!\langle0|+\ket1\!\langle1|)$, $\sqrt{1-\eta}\,\ket{\mathrm e}\!\langle0|$, and $\sqrt{1-\eta}\,\ket{\mathrm e}\!\langle1|$, so that $q=\eta/2$ and $p=\eta$. For these sources $\nba/\log_2\log(1/\eta)$ thus tends to $1/E$ as $\eta\to0$.

\run{Isotropic states}\label{appisotropic}Let the source be an isotropic state $\rho$ of two $d$-level systems, a mixture of a maximally entangled state and white noise with the overlap $1/d<f<1$. The Schmidt number of $N$ pairs lies between $(df)^N$ and $2(df)^N$ \cite{wangiso}, so that $E=\log_2(df)$ is the zero-error entanglement cost of all entangled isotropic states. Let $F=\pr0+r(\id-\pr0)$. Lemma~\ref{leblock} with $(d-1)r^2$ in place of $r^2$, applied as in Sec.~\ref{seclower}, and the test of Appendix~\ref{apptests} for dimension $d$ then yield Theorem~\ref{thgeneral}(c).

\subsection{Part (b)}

\run{Number of pairs} The source has the form $\rho=(1-\nu)\rho'+\nu\rho_A\otimes\id/d$ with a state $\rho'$ and $\nu>0$, so that $\rho'$ has the reduced state $\rho_A$. Let $\Pi_0$ project on the support of $F_0$. On this support $F_0$ can be inverted. The state $\omega_0'$ of Sec.~\ref{secbeyond} is therefore separable if and only if $(\id\otimes\Pi_0)\rho'(\id\otimes\Pi_0)$ is, which we assume. For a filter $F$ put $q_0=\Tr[(\id-\Pi_0)F^\dagger F]/\Tr F^\dagger F$. Since $F_0(\id-\Pi_0)=0$, this number is at most of order $\|F-F_0\|^2$. With $D=d^N$, $\delta=\nu^N$, and $P=\Pi_0^{\otimes N}$ write $\rho^{\otimes N}=(1-\delta)\tau+\delta\tau_A\otimes\id/D$. Every term of $\tau$ is a product of factors $\rho'$ and $\rho_A\otimes\id/d$. Hence $(\id\otimes P)\tau(\id\otimes P)=\sum_i\alpha_i\otimes\beta_i$ with positive operators $\alpha_i$ of Alice's and projectors $\beta_i$ in the range of $P$. Let $K$ with $2\leq K\leq D$ be at least the Schmidt number of $\tau$, let $D_A$ be the rank of $\tau_A=\rho_A^{\otimes N}$, and put $\varepsilon=K\delta/D$. Then Bob cannot steer Alice if
\begin{equation}
 Nq_0\leq\frac{\varepsilon^{K-1}}{128}\Bigl(\frac\delta{DD_A}\Bigr)^3 .
 \label{generalpairs}
\end{equation}

As in Sec.~\ref{secblock} the outcomes correspond to projectors $Q_j$ with weights $\pi_j$. Their average $X$ is the operator $(F^\dagger F)^{\otimes N}$, normalized to unit trace. Outcome $j$ prepares the operator $\pi_jT_j$ with $T_j=\Tr_B[(\id\otimes Q_j)\rho^{\otimes N}]$ on Alice's side, up to a common factor. The numbers $u_j=1-\Tr PQ_j$ have the mean $1-(1-q_0)^N\leq Nq_0$. Outcomes with $u_j>\theta$ are rare and have at most the weight $w=Nq_0/\theta$. Decompose $\tau$ into pure states of Schmidt rank at most $K$. For each of them caps serve the rare outcomes as in Sec.~\ref{secblock}. With the maps $G$ of Eq.~\eqref{actsas} the whole stock has the total operator $w\varepsilon^{1-K}\tau_A/K$. From the part $(1-\delta)\tau$ of the state the operator $PQ_jP$ of a likely outcome prepares $(1-\delta)\sum_i\Tr(\beta_iQ_j)\,\alpha_i$. Take the $\alpha_i$ with $\Tr(\beta_iX)>0$ as hidden states with the weights $(1-\delta)\Tr(\beta_iX)$ and give them to outcome $j$ with the probability $\pi_j\Tr(\beta_iQ_j)/\Tr(\beta_iX)$. What a measurement leaves unused of these states and of the stock is at most $w(1+\varepsilon^{1-K}/K)\tau_A$ and is divided among the likely outcomes in proportion to $\pi_j$. The operator $Q_j-PQ_jP$ lies between $-\sqrt\theta\,\id$ and $(\sqrt\theta+\theta)\id$, so that its contribution to $T_j$ lies between the same multiples of $\tau_A$. The missing part of $T_j$ is therefore $(\delta/D)\sqrt{\tau_A}\,(\Pi_A+Z_j)\sqrt{\tau_A}$, where $\Pi_A$ projects on the support of $\tau_A$. Uniformly random projectors $\lambda$ on this space with the density $(\delta D_A/D)[1+(D_A+1)\Tr Z_j\lambda-\Tr Z_j]$ supply it if $\lambda$ stands for the hidden state $\sqrt{\tau_A}\,\lambda\sqrt{\tau_A}$. This density is nonnegative if $2D_A\|Z_j\|\leq1$, that is, if
\begin{equation}
 \sqrt\theta+\theta+\frac w{1-w}\Bigl(1+\frac{\varepsilon^{1-K}}K\Bigr)\leq g,\quad g=\frac\delta{2DD_A}\leq\frac18 .
 \label{likelyrank}
\end{equation}
For $\sqrt\theta=g/2$ Eq.~\eqref{generalpairs} gives $w\leq\varepsilon^{K-1}g/4$, and the left side is at most $(0.5+0.04+0.39)\,g$. The densities of all likely outcomes add up to the same function for all measurements, as in Sec.~\ref{secblock}. \qed

By Eq.~\eqref{telescope} $K$ may be taken as $d$ times the Schmidt number of $N-1$ copies of $\rho$, so that $K=2^{NE+o(N)}$ with the zero-error entanglement cost $E$ of $\rho$. The logarithm of the right side of Eq.~\eqref{generalpairs} is of order $-NK$. Hence
\begin{equation}
 \liminf_{r\to0}\frac{\nba}{\log_2\log(1/r)}\geq\frac1E ,
 \label{generallaw}
\end{equation}
which is the first statement in Theorem~\ref{thgeneral}(b).

\run{Pairs in total} Since $\rho$ is a mixture of $\rho'$ and a product, $(\id\otimes\Pi_0)\rho(\id\otimes\Pi_0)$ is separable as well. Let $\ket v$ be a purification of $\rho$. The vectors $F\ket v$ and $F\Pi_0\ket v$ belong to the filtered pair and to a separable state, and they differ by $F(\id-\Pi_0)\ket v$. If $Z=\Tr[(\id\otimes F^\dagger F)\rho]$ is the probability that a pair passes the filter, the squared fidelity of the filtered pair with the separable state is therefore at least $1-q'$ with $q'=\|F(\id-\Pi_0)\|^2/Z$. Since $\|F(\id-\Pi_0)\|\leq r$ and $Z\to\Tr[(\id\otimes F_0^\dagger F_0)\rho]>0$, $q'$ is at most of order $r^2$ and, for small $r$, at most $\frac12$. If $q'=0$, the filtered pair is separable, and no test is successful. Otherwise every successful test uses at least $\log(9/8)/\log[1/(1-q')]\geq\log(9/8)/(2q')$ pairs in total, as in Sec.~\ref{secproduct}, and thus at least $c/r^2$. For larger $r$ a small enough $c$ makes this trivial. \qed

\run{Number of settings} Let $\mu$ be the smallest nonzero eigenvalue of $\Pi_0F^\dagger F\Pi_0$, and let $F$ be close enough to $F_0$ that $F\Pi_0$ has the rank of $\Pi_0$. We show that Bob cannot steer with $S$ settings and any number of pairs if
\begin{equation}
 (S-1)\,\|F(\id-\Pi_0)\|^2\leq\frac{\mu\,\nu}{d(1-\nu)} .
 \label{settingsgeneral}
\end{equation}
As $F\to F_0$, $\mu$ tends to the smallest nonzero eigenvalue of $F_0^\dagger F_0$. Bob thus needs more than $c/r^2$ settings.

Since $(\id\otimes\Pi_0)\rho'(\id\otimes\Pi_0)$ is separable, it is a sum $\sum_j\pr{a_j,b_j}$ with vectors $\ket{b_j}$ in the range of $\Pi_0$. This decomposition extends to $\rho'=\sum_j\pr{\psi_j}+\rho_\perp$ with $\ket{\psi_j}=\ket{a_j,b_j}+\ket{\chi_j}$, where Bob's parts of $\ket{\chi_j}$ and $\rho_\perp\geq0$ are orthogonal to the range of $\Pi_0$. To see this, write $\rho'=VV^\dagger$ and $V_0=(\id\otimes\Pi_0)V$. The vectors $\ket{a_j,b_j}$ are the columns of $V_0U$ with a matrix $U$ that obeys $UU^\dagger\leq\id$ and $V_0UU^\dagger=V_0$, and the $\ket{\psi_j}$ are the columns of $VU$. With the unit vector $\ket{\beta_j}\propto F\ket{b_j}$ write
\begin{equation}
 (\id\otimes F)\ket{\psi_j}=\ket{a_j'}\ket{\beta_j}+\ket{\chi_j'} ,
 \label{split5}
\end{equation}
where Bob's part of $\ket{\chi_j'}$ is orthogonal to $\ket{\beta_j}$. Now give Bob $S$ systems. In the vector $\ket{\Psi_j}=\ket{a_j'}\ket{\beta_j\cdots\beta_j}+\sum_{i=1}^S\ket{\chi_j'}_i$ the state $\chi_j'$ is shared with the $i$th system and all others are in $\ket{\beta_j}$. Its reduced operator for Alice and any single system is that of Eq.~\eqref{split5} plus $(S-1)R_j\otimes\pr{\beta_j}$ with $R_j=\Tr_B\pr{\chi_j'}$. The operator $(\id\otimes F)\rho_\perp(\id\otimes F^\dagger)$ is extended in the same way with some $\ket{\beta_0}$ in the range $\mathcal R$ of $F\Pi_0$ and contributes $(S-1)R_0\otimes\pr{\beta_0}$. All these operators obey $\sum_jR_j+R_0\leq\|F(\id-\Pi_0)\|^2\rho_A$. Let $\Pi'$ project on $\mathcal R$. Then $FF^\dagger\geq\mu\Pi'$, and with $z=(1-\nu)(S-1)d/\nu$ the noise compensates the additional terms,
\begin{multline}
 \rho_A\otimes FF^\dagger-z\sum_jR_j\otimes\pr{\beta_j}=\rho_A\otimes(FF^\dagger-\mu\Pi')\\
 +\Bigl(\mu\rho_A-z\sum_jR_j\Bigr)\otimes\Pi'+z\sum_jR_j\otimes(\Pi'-\pr{\beta_j}) .
 \label{compensate}
\end{multline}
Here the sums include $j=0$. By Eq.~\eqref{settingsgeneral} every factor on the right is positive, and products of positive operators can be extended to any number of systems. Hence there is a state of Alice's system and $S$ systems of Bob's in which each of his systems shares the filtered state with her. As in Sec.~\ref{secshare} this proves the claim. \qed

\subsection{Part (a)}

The filtered states converge to $\omega_0$. This state exists, because $\rho_B$ has full rank. If Bob can steer Alice with $N$ pairs in the state $\omega_0$, finitely many settings are enough (Appendix~\ref{apptests}), and the strict violation persists for all states close to $\omega_0$. Hence $N$ pairs and a fixed number of settings suffice for all small $r$.

For the second statement suppose that Bob cannot steer Alice with $N$ pairs in the state $\omega_0'$. We change the proof of Eq.~\eqref{generalpairs} in one point. There the likely outcomes require the operators $(1-\delta)\pi_j\Tr_B[(\id\otimes PQ_jP)\tau]$, and the separability of $(\id\otimes P)\tau(\id\otimes P)$ provides common hidden states for them. Here LHS models do this. Put $Y=(F_0^\dagger F_0)^{\otimes N}/\Tr(F_0^\dagger F_0)^{\otimes N}$. The operators $PXP$ and $Y$ have the same support, and $PXP\to Y$ as $r\to0$, so that $PXP\leq(1+\epsilon)Y$ with $\epsilon\to0$. For each setting the operators $\pi_jPQ_jP/(1+\epsilon)$ and $Y-PXP/(1+\epsilon)$ are positive and add up to $Y$. They therefore describe a measurement of Bob's behind the filter $F_0^{\otimes N}$. Every term of $\tau$ is a product of factors $\rho'$ and $\rho_A\otimes\id/d$, and the latter do not help Bob. By assumption there are hidden states with the total operator $\Tr_B[(\id\otimes Y)\tau]$ that supply $\pi_j\Tr_B[(\id\otimes PQ_jP)\tau]/(1+\epsilon)$ for all outcomes of all settings. Taken with the weight $(1-\delta)(1+\epsilon)$ and used only for the likely outcomes, they leave at most $c(\epsilon+w)\tau_A$ unused, where $c$ does not depend on $r$. For fixed $N$ this and the stock for the rare outcomes tend to zero as $r\to0$, while the weight $\delta/D$ of the noise does not. The rest of the proof is unchanged. \qed

\section{LOCC before the settings: proof of Theorem~\ref{thheralded}}
\label{appsplit}

\subsection{Part (a)}

Let $\Gamma$ be smaller than $2^{E(\rho_1)+\dots+E(\rho_N)}$ but as close to it as desired, and let $D=2^N$. Filters on single qubits give pair $i$ an overlap with a Bell state that is as close to $2^{E(\rho_i)}/2$ as desired (Appendix~\ref{appcost}). The $N$ pairs can thus reach the overlap $\Gamma/D$ with the maximally entangled state $\ket{\Phi_D}$. A random rotation $U\otimes U^*$, with a unitary operator $U$ on $N$ qubits, turns them into
\begin{equation}
 u\pr{\Phi_D}+(1-u)\frac\id{D^2},\qquad u=\frac{D\Gamma-1}{D^2-1} .
 \label{bigiso}
\end{equation}
Now each party projects its $N$ qubits on the vectors $\ket k$ with $k=0,1$. The first part of the state passes with the probability $2/D$ and leaves a Bell state. The second part passes with the probability $4/D^2$ and leaves white noise. The result is $\rho_v$ with
\begin{equation}
 v=\frac{uD}{uD+2(1-u)} .
 \label{passv}
\end{equation}
It has $v>\frac12$ if and only if $\Gamma>2-3/(D+2)$, which is the condition of part (a). Finitely many projective measurements then allow steering in both directions \cite{wiseman}.

The rotation need not be random. The final overlap with the Bell state exceeds $\frac58$ on average over $U$, weighted with the probability to pass, and hence for some $U$ with which the pairs can pass. A random rotation of the final two qubits, which cannot create steering, then leaves a Werner state with $v>\frac12$. \qed

\subsection{Two facts on Werner pairs}
\label{apponebehind}

\run{One pair behind any filter} For $0\leq v\leq\frac12$ and every filter $F_B\neq0$ the normalized state $(\id\otimes F_B)\,\rho_v\,(\id\otimes F_B^\dagger)$ has an LHS model for all measurements of Bob. For invertible filters this is Proposition \ref{smsettings} (Sec.~\ref{smremarks}) and also Corollary S2 of Ref.~\cite{comp}. Filters of rank one leave a product state.

The Werner state with the overlap $\Gamma/2\geq\frac12$ with $\ket\Phi$ has $\Gamma=(1+3v)/2$ and the cost $E=\log_2\Gamma$.

\begin{proposition}[One pair for many]
\label{prsplit}
Let $\Gamma,\Gamma_1,\dots,\Gamma_N\in[1,2]$, and let $\chi_\Gamma$ be the Werner state with the overlap $\Gamma/2$ with $\ket\Phi$. Local channels and shared randomness turn one pair in the state $\chi_\Gamma$ into $N$ pairs in the state $\chi_{\Gamma_1}\otimes\dots\otimes\chi_{\Gamma_N}$ if and only if $\Gamma_1\Gamma_2\cdots\Gamma_N\leq\Gamma$. This condition is necessary even for LOCC that succeeds only with a nonzero probability.
\end{proposition}

\run{Proof} The parties can treat any number $n_0$ of pairs in this way, and all attempts succeed with nonzero probability. The Schmidt number of the output is then at most that of the input \cite{terhal}. By Eq.~\eqref{snbounds} this requires $(\prod_i\Gamma_i)^{n_0}\leq2\,\Gamma^{n_0}$ for all $n_0$ and hence the condition. For the converse we mix $\chi_\Gamma$ with the separable state $\chi_1$ until $\Gamma=\prod_i\Gamma_i$, and we may assume $\Gamma>1$. For each nonempty set $\mathcal M$ of output pairs we define a state $\tau_{\mathcal M}$. Both parties apply the isometry $\ket k\mapsto\ket k^{\otimes|\mathcal M|}$ to the pair in the state $\chi_\Gamma$, which spreads it over the pairs in $\mathcal M$. All other pairs are prepared in the state $\chi_1$. Finally every pair $i$ is rotated by a random unitary $U_i\otimes U_i^*$. A state that is invariant under all these rotations is fixed by the numbers $c(\mathcal S)=2^{|\mathcal S|}\Tr[\tau\prod_{i\in\mathcal S}\pr{\Phi_i}]$ for the sets $\mathcal S$ of pairs, where $\ket{\Phi_i}$ is the state $\ket\Phi$ of pair $i$. The target has $c(\mathcal S)=\prod_{i\in\mathcal S}\Gamma_i$, and $\tau_{\mathcal M}$ has
\begin{equation}
 c(\mathcal S)=\begin{cases}1&\text{if }\mathcal S\cap\mathcal M=\emptyset,\\\Gamma&\text{if }\mathcal M\subseteq\mathcal S,\\\alpha=(\Gamma+1)/3&\text{otherwise.}\end{cases}
 \label{splitcases}
\end{equation}
To see this, note that every projector on a pair outside $\mathcal M$ contributes $\frac12$. For the pairs in $\mathcal M$ write $\chi_\Gamma=\rho_v=v\pr\Phi+(1-v)\,\id/4$, and let $t=|\mathcal S\cap\mathcal M|>0$. The isometries turn $\ket\Phi$ into $2^{-1/2}\sum_k\ket{kk}^{\otimes|\mathcal M|}$, which passes $t$ of the projectors with the probability $2^{-t}$ if $t<|\mathcal M|$, and $2^{1-t}$ if $t=|\mathcal M|$, where the two terms add coherently. The noise becomes $\frac14\sum_{kl}\pr{kl}^{\otimes|\mathcal M|}$, which gives $2^{-t-1}$.

Now let $\tau_{\mathcal M}$ be chosen with the probability $p_{\mathcal M}$, and let $P(\mathcal S)$ be the probability that $\mathcal M\subseteq\mathcal S$. With the complement $\bar{\mathcal S}$ the mixture has $c(\mathcal S)=\alpha+(\Gamma-\alpha)P(\mathcal S)+(1-\alpha)P(\bar{\mathcal S})$. The numbers $P(\mathcal S)$ for which these values agree with those of the target follow from two linear equations, one for $\mathcal S$ and one for $\bar{\mathcal S}$. They vanish for the empty set and equal one for the set of all pairs. By inclusion and exclusion they belong to
\begin{equation}
 p_{\mathcal M}=\frac{\Gamma-\alpha-(-1)^{|\mathcal M|}(1-\alpha)\,g_{\mathcal M}}{(\Gamma-\alpha)^2-(1-\alpha)^2}\prod_{i\in\mathcal M}(\Gamma_i-1)
 \label{splitweights}
\end{equation}
with $g_{\mathcal M}=\prod_{i\notin\mathcal M}\Gamma_i$. The denominator is positive. The numerator is positive if $|\mathcal M|$ is odd, and for even $|\mathcal M|$ it is at least $\alpha(\Gamma-1)$, because $g_{\mathcal M}\leq\Gamma$. Hence $p_{\mathcal M}\geq0$. \qed

\subsection{Parts (b) to (d)}

\run{Part (b)} We call a completely positive map $\mathcal K$ harmless if for every operator $X\geq0$ there are operators $G_\lambda\geq0$ such that all $X_i\geq0$ with the sum $X$ obey $\mathcal K(X_i)=\int p(i|\lambda)\,G_\lambda\,d\lambda$ with probabilities $p(i|\lambda)$. Sums of harmless maps are harmless, and so is $\mathcal K_2\mathcal K\mathcal K_1$ for completely positive $\mathcal K_1$ and $\mathcal K_2$.

The white noise $\mathcal D_\nu$ of Eq.~\eqref{product} is harmless for $\nu\geq\frac12$ by Sec.~\ref{apponebehind}. Indeed, positive operators $X_i$ with the sum $X$ are $F_B^\dagger M_iF_B$ for $F_B=\sqrt X$ and $M_i=X^{-1/2}X_iX^{-1/2}$ on the support of $X$, and outcome $i$ behind this filter prepares $\mathcal D_\nu(X_i)$, up to a factor and a transposition. Now let the Werner states of part (b) have the total cost $\log_2\Gamma\leq\log_2\frac54$. We may assume that $\nu_i\leq\frac23$, because stronger noise is weaker noise followed by more noise. By Proposition~\ref{prsplit} local channels and shared randomness then prepare these pairs from one Werner pair with $(1+3v)/2=\Gamma$, that is, with $\nu=1-v\geq\frac12$. With the Kraus operators $A_k\otimes B_k$ of this preparation, the noise on Bob's qubits is therefore the map $X\mapsto2^{N-1}\sum_kB_k\,\mathcal D_\nu(A_k^{\mathsf T}XA_k^*)\,B_k^\dagger$ (Choi isomorphism), which is harmless.

In every branch LOCC multiplies the state by some $F_A\otimes F_B$. If Alice steers, her outcomes prepare operators $X_i$ of Bob's qubits before the noise, and their sum does not depend on the setting. If Bob steers, his outcomes correspond to operators $X_i$ with the sum $F_B^\dagger F_B$. In both cases the noise, whose map is its own adjoint, turns the $X_i$ into mixtures of the same operators $G_\lambda$. These, or the operators that they leave on Alice's side, are the hidden states. The filter of the trusted party only changes them, and $\lambda$ includes the branch. An LHS model is also a local model, so that no Bell inequality is violated. \qed

\run{Part (c)} Let Bob be able to steer Alice in a branch in which LOCC acts as $A\otimes B$. If a pair is separable, he can also do so with some pure product state in its place, because LHS models can be mixed. We leave out such pairs, because the parties can prepare this state. An exempt pair alone suffices in both directions (Sec.~\ref{smremarks}). If there is none, invertible filters $a$ and $b$ of the two parties turn the block into a product $\sigma$ of mixtures of Bell states (Appendix~\ref{appcost}), which does not change if the parties are exchanged. In the branch the state is proportional to $(A'\otimes B')\,\sigma\,(A'\otimes B')^\dagger$ with $A'=Aa^{-1}$ and $B'=Bb^{-1}$. Since $A'$ preserves LHS models, Bob can also steer Alice without it. He can also do so behind the filter $G=(B'^\dagger B'+\epsilon\,\id)^{1/2}$ in place of $B'$ if $\epsilon>0$ is small enough: For $\epsilon=0$, $B'$ is $G$ followed by a partial isometry, so that his measurements can prepare the same operators, and a violation persists for nearby states (Appendix~\ref{apptests}). It also persists if Alice applies $G$ to her qubits, because $G$ is invertible. The state $(G\otimes G)\,\sigma\,(G\otimes G)$ is symmetric, so that the filters $Ga$ and $Gb$ open both directions. If Alice steers in the branch, the roles are exchanged. \qed

\run{Part (d)} In branch $k$ let LOCC act as $A_k\otimes B_k$ on the $N$ filtered pairs, where $\sum_kA_k^\dagger A_k\otimes B_k^\dagger B_k\leq\id$, and put $H_k=\FN B_k^\dagger B_k\FN$. Alice's part $A_k$ preserves LHS models and can be left out. By Appendix~\ref{appgeneral}, applied to the block as one system, Bob can steer Alice only if $\|H_k\|<(1-\theta_N)\Tr H_k$ with a number $\theta_N>0$ that depends only on $N$ and the source. Let $P_0$ project on $\ket{0\cdots0}$. Since $\Tr P_0H_k\leq\|H_k\|$, this requires $\theta_N\Tr H_k<\Tr(\id-P_0)H_k=\Tr B_k^\dagger B_k(\FN^2-P_0)$. The probability of the branch is at most $Z^{-N}\|H_k\|\Tr A_k^\dagger A_k\rho_A^{\otimes N}$. Since $\|H_k\|\leq\Tr H_k$ and $\FN^2\geq P_0$, these branches have at most the total probability
\begin{equation}
 \frac{\Tr\rho_A^{\otimes N}\otimes(\FN^2-P_0)}{\theta_NZ^N}=\frac{(1+r^2)^N-1}{\theta_NZ^N} .
 \label{branch}
\end{equation}
This is of order $r^2$, because $Z\geq\langle0|\rho_B|0\rangle>0$. The argument also covers separable operations if every branch is a complete record with one operator $A_k\otimes B_k$. \qed

\endgroup

\onecolumngrid
\clearpage
\raggedbottom
\phantomsection
\label{smstart}
\addcontentsline{toc}{section}{\protect\numberline{}Supplemental Material}
\setcounter{section}{0}
\setcounter{equation}{0}
\setcounter{figure}{0}
\setcounter{table}{0}
\renewcommand{\thesection}{S\arabic{section}}
\renewcommand{\theequation}{S\arabic{equation}}
\renewcommand{\thefigure}{S\arabic{figure}}
\renewcommand{\thetable}{S\arabic{table}}
\renewcommand{\theHsection}{S\arabic{section}}
\renewcommand{\theHequation}{S\arabic{equation}}
\renewcommand{\theHfigure}{S\arabic{figure}}
\renewcommand{\theHtable}{S\arabic{table}}
\renewcommand{\qed}{\hfill$\blacksquare$}
\makeatletter
\@removefromreset{equation}{section}
\let\addtocontents\@gobbletwo
\def\toclevel@section{2}
\def\toclevel@subsection{3}
\makeatother

\begin{center}
{\large\bfseries Supplemental Material for ``\tit''\par}
\vspace{10pt}
Qiu-Cheng Song and Joonwoo Bae
\end{center}
\vspace{6pt}

This Supplemental Material contains the proof of Proposition~\ref{prweak} and the bounds for one and two pairs (Sec.~\ref{appweak}), the proofs of Theorem~\ref{thtrade}(c) and (d) with an extension to strong noise (Sec.~\ref{strongnoise}), further extensions (Secs.~\ref{bellsection} to \ref{smsettings}), the other numbers for the example (Sec.~\ref{smnumbers}), and remarks on exempt sources, erasure, LOCC before the settings, and one Werner pair (Sec.~\ref{smremarks}). The symbols and the numbers of the references are those of the article. The folder \texttt{code} contains Python scripts for the checks and the numbers (see \texttt{README.txt}). No theorem needs a computation.

\section{Weak noise: one and two pairs}
\label{appweak}

This section proves Proposition~\ref{prweak} of the article and the bounds for one and two pairs with $2\%$ noise in Table~\ref{tabthresholds} of the article. We use the map $\cD$ of Eq.~(\ref{product}) of the article. For an LHS model it is enough to supply the operators $\pi_j\cD(Q_j)$ of all outcomes from a set of positive operators that is the same for all settings.

\subsection{One pair below the threshold}

Let $0<\epsilon<1$. If $\nu$ is small enough, then for every source with $\rho\geq\nu\rho_A\otimes\id/2$ and all $r\leq(1-\epsilon)\nu/\sqrt2$ no measurements on one pair let Bob steer Alice. We use the notation of Sec.~\ref{secblock} of the article with $N=1$ and $K=D=2$. It is enough to supply the operators $T_j=(1-\nu)Q_j+\nu\id/2$ with the weights $\pi_j$. Each $T_j$ is the mean of $\lambda$ over the cap $1-\Tr Q_j\lambda\leq\nu$, which has the weight $\nu$. Let $x_\lambda=\langle1|\lambda|1\rangle$ be the weight of $\lambda$ on $\ket1$. By Eq.~(\ref{near}) of the article $\sum_j\pi_jx_{Q_j}=r^2/(1+r^2)$. For one pair the likely outcomes can share hidden states close to $\ket0$.

Let $\theta=\epsilon/200$, and choose $c_\epsilon$ such that $(1-c_\epsilon^{-1/2})^{-2}\leq1+\epsilon$. We call outcome $j$ rare if $x_{Q_j}\geq\theta\nu$ and likely otherwise. The hidden states have the density $n=n_{\rm t}+n_{\rm b}$ with
\begin{equation}
 n_{\rm t}(\lambda)=\begin{cases}(1+\epsilon)\,r^2/(\nu x_\lambda)&\text{for }x_\lambda\geq c_\epsilon\nu,\\1/(2\theta)&\text{for }x_\lambda<c_\epsilon\nu,\end{cases}
 \label{tail}
\end{equation}
while $n_{\rm b}$ is constant for $x_\lambda\leq x_{\rm b}$ and zero otherwise.

Rare outcomes receive the density $f_j=\pi_j/\nu$ on their caps. If the cap of $Q_j$ contains $\lambda$, the triangle inequality for the angles between the states gives $\sqrt{x_\lambda}\leq\sqrt{x_{Q_j}}+\sqrt\nu$. For $x_\lambda\geq c_\epsilon\nu$ the total weight of these outcomes is thus at most $r^2/(\sqrt{x_\lambda}-\sqrt\nu)^2\leq(1+\epsilon)r^2/x_\lambda$. For $x_\lambda<c_\epsilon\nu$ it is at most $r^2/(\theta\nu)\leq\nu/(2\theta)$. Hence $\sum_{\rm rare}f_j\leq n_{\rm t}$ everywhere.

The density $n_{\rm t}$ has a total weight of at most order $\nu\log(1/\nu)$, and $\int n_{\rm t}\,x_\lambda\,d\lambda\leq(1+\epsilon)r^2/\nu+O(\nu^2)\leq(1-\epsilon)\nu/2+O(\nu^2)$. The operator $T=\sum_j\pi_jT_j$ is diagonal with $\langle1|T|1\rangle\geq\nu/2$. For small $\nu$ we can therefore choose the weight $w_{\rm b}$ of $n_{\rm b}$ and the limit $x_{\rm b}$ such that $\int n\,\lambda\,d\lambda=T$. Then $w_{\rm b}\to1$ as $\nu\to0$, and $\epsilon\nu/2\leq x_{\rm b}\leq3\nu$.

Likely outcomes share the rest $n_{\rm l}=n-\sum_{\rm rare}f_j\geq n_{\rm b}$. With $\pi_{\rm l}=\sum_{\rm likely}\pi_j$ put $f_j=\pi_j(n_{\rm l}/\pi_{\rm l}+k_j)$. Here $k_j$ vanishes for $x_\lambda>x_{\rm b}$. For $x_\lambda\leq x_{\rm b}$ it is the linear function of $\lambda$ with
\begin{equation}
 \int k_j\,\lambda\,d\lambda=\Delta_j,\qquad\Delta_j=T_j-\frac1{\pi_{\rm l}}\sum_{i\ \rm likely}\pi_iT_i .
 \label{correction}
\end{equation}
The off-diagonal elements of the traceless operator $\Delta_j$ are at most $2\sqrt{\theta\nu}$, and the diagonal ones at most $\theta\nu$. Elementary integrals over the region $x_\lambda\leq x_{\rm b}$ then give $|k_j|\leq n_{\rm b}\,[1+o(1)]\,(8\sqrt{\theta\nu/x_{\rm b}}+6\theta\nu/x_{\rm b})<n_{\rm b}$, because $\theta\nu/x_{\rm b}\leq1/100$. Hence $f_j\geq0$. By construction $\int f_j\,\lambda\,d\lambda=\pi_jT_j$, and $\sum_{\rm likely}\pi_jk_j=0$ because $\sum_{\rm likely}\pi_j\Delta_j=0$. The responses $p(j|x,\lambda)=f_j/n$ thus form an LHS model. \qed

\subsection{One pair above the threshold}
\label{appweaktest}

Let the source be $\rho_v$. Up to a constant factor and a complex conjugation, outcome $b$ of setting $x$ prepares the operator $\cD(\FN M_{b|x}\FN)$ on Alice's side. We define the test for $N=1$ and for $N=2$ pairs, for which Sec.~\ref{twopairs} uses it. Let $\Pi_1$ project on the span $V_1$ of the strings with at most one $1$, and let $Q$ be a uniformly random pure state in $V_1$ with the weight $x_Q$ on the strings with a single one. Bob measures the projector that the filter turns into $w_QQ$, where $w_Q=r^2/[x_Q+r^2(1-x_Q)]$. For this outcome Alice evaluates, with $0<\varepsilon\leq\frac1{10}$,
\begin{equation}
 g_Q\,[Q-(1-\varepsilon)\,\Pi_1],\qquad g_Q=\frac{(N+2)\,x_Q-N\varepsilon}{N+2-(N+1)\,\varepsilon}\ \ \text{for}\ x_Q\geq4\varepsilon,\qquad g_Q=0\ \ \text{otherwise}.
 \label{onetest}
\end{equation}

\run{Hidden states} A hidden state with the weight $t$ on the strings with a single one contributes at most $t\varepsilon^{N+1}/(N+1)$. It is enough to show this for pure states $\lambda$ in $V_1$, because Alice's operator acts only on $V_1$, so that a part outside $V_1$ lowers the contribution by the same factor as $t$. The number $u=1-\Tr Q\lambda$ has the density $Nu^{N-1}$, only $u\leq\varepsilon$ matters, and for given $u$ the mean of $x_Q$ is $(1-u)\,t+u\,(1-t/N)$. If $g_Q$ were given by the fraction in Eq.~\eqref{onetest} for all $x_Q$, the mean of $g_Q(\varepsilon-u)_+$ would be exactly $t\varepsilon^{N+1}/(N+1)$. It is enough that the part with $x_Q<4\varepsilon$, which the test leaves out, is not negative in this mean. (i) For $t\geq3\varepsilon$ all $Q$ with $u\leq\varepsilon$ have $x_Q\geq\varepsilon/2$, because the angles between the states give $\sqrt{x_Q}\geq\sqrt{t(1-\varepsilon)}-\sqrt{\varepsilon(1-t)}$. (ii) For $t\leq\varepsilon$ they have $x_Q\leq4\varepsilon$ and do not contribute. (iii) For $\varepsilon<t<3\varepsilon$ divide them into circles on which only the phase between $\lambda$ and the rest of $Q$ varies. On a circle $x_Q$ is a linear function of the cosine of this phase with a mean value of at most $t+u\leq4\varepsilon$, so that the part with $x_Q<4\varepsilon$ is an arc that contains at least half of the circle. On it the mean of the cosine is at least $-2/\pi$, and that of $x_Q$ at least $(1-4/\pi^2)(1-u)\,t>\varepsilon/2$.

\run{Result} Now let $N=1$. Then $x_Q$ is uniformly distributed on $[0,1]$, $\Tr Q\,\cD(Q)=1-\nu/2$, and $w_Q\geq r^2/[x_Q(1+r^2/4\varepsilon)]$ for $x_Q\geq4\varepsilon$. The hidden states add up to $\cD(F^2)$, and $\langle1|\cD(F^2)|1\rangle=\nu/2+r^2(1-\nu/2)$. One pair thus suffices if
\begin{equation}
 r^2\,\Bigl(\varepsilon-\frac\nu2\Bigr)\,\frac{1-4\varepsilon+\frac\varepsilon3\log4\varepsilon}{(1-\frac{2\varepsilon}3)(1+\frac{r^2}{4\varepsilon})}>\frac{\varepsilon^2}2\Bigl[\frac\nu2+r^2\Bigl(1-\frac\nu2\Bigr)\Bigr]
 \label{onecondition}
\end{equation}
for some $\varepsilon$ with $\frac\nu2<\varepsilon\leq\frac1{10}$. The ratio of the two sides increases with $r$ as long as $r^4\leq2\varepsilon\nu/(1-\nu/2)$. For every $\epsilon>0$ and sufficiently small $\nu$ it exceeds one for $\varepsilon=\nu$ and $(1+\epsilon)\nu/\sqrt2\leq r\leq\nu^{1/2}$, and for larger $r$ three settings suffice [Eq.~\eqref{three}]. Finitely many settings suffice in Eq.~\eqref{onetest} as well (Appendix~\ref{apptests} of the article), because $g_Q$ jumps only as a function of the setting and not of the hidden state. This proves the statement on one pair in Proposition~\ref{prweak} of the article.

For $\nu=0.02$ take $\varepsilon=0.019$. At $r=0.015$ the two sides are $1.856\times10^{-6}$ and $1.846\times10^{-6}$. The ratio increases up to $r=0.16$, and three settings suffice from $r=0.0722$ on. This is the entry $r_{\rm yes}$ for one pair in Table~\ref{tabthresholds} of the article. \qed

\subsection{One pair with $2\%$ noise}
\label{apponepair}

For $\nu=0.02$ one pair is not enough for Bob if $r\leq1.2\times10^{-2}$. This is the entry $r_{\rm no}$ for one pair in Table~\ref{tabthresholds} of the article. For the proof let the source be $\rho_v$, and put $q=r^2/(1+r^2)$. Outcome $j$ needs the operator $\pi_j\cD(Q_j)$ with $\cD(Q)=vQ+\nu\,\id/2$. Let $t_j=\langle1|Q_j|1\rangle$, so that $\sum_j\pi_jt_j=q$. For a complex number $\xi$ let $\ket\xi=\xi\ket0+\ket1$, which is not normalized. The model uses three kinds of hidden states. The first are the vectors $\ket\xi$ with $|\xi|\leq\xi_0$ and the density
\begin{equation}
 q\,n(\xi)\,d^2\xi,\qquad n(\xi)=\frac1\pi\Bigl[\frac{k_0}{(1+|\xi|^2)^2}+k_1\Bigr] .
 \label{planestock}
\end{equation}
The second are the vectors $\mu^{-1/2}\ket0+\mu^{1/2}\mathrm e^{\mathrm i\varphi}\ket1$ with random phases $\varphi$ and the total weight $w_0$, the third $\ket0$ and $\ket1$.

\run{Outcomes with $t_j\geq\theta$} Put $u=[(1-t_j)/t_j]^{1/2}$, and choose the phase of $\ket1$ such that $\langle0|\cD(Q_j)|1\rangle\geq0$. With $A=1-\nu/2$ and $B=\nu/2$ the elements $\langle1|\cdot|1\rangle$, $\langle0|\cdot|1\rangle$, and $\langle0|\cdot|0\rangle$ of $\cD(Q_j)/t_j$ are
\begin{equation}
 U=A+Bu^2,\qquad V=vu,\qquad W=B+Au^2 .
 \label{diskneeds}
\end{equation}
The outcome receives the vectors $\ket\xi$ with a density of at most $\pi_jt_j\,n(\xi)$. Since $\sum_j\pi_jt_j=q$, all these outcomes together never need more than there is. It is enough to find a density $f\leq n$ on the disk $|\xi|\leq\xi_0$ for which the integrals of $1$ and $\xi$ are $U$ and $V$ and the integral of $|\xi|^2$ is at most $W$. The state $\ket0$ then supplies the rest of $\langle0|\cD(Q_j)|0\rangle$. Consider a disk with the center $a=lp$ and the radius $b$ with $b^2=(l-1)(1+lp^2)$, where $l>1$ and $p\geq0$. With $\gamma=(l-1)/[l(1+p^2)]$ the integrals of $n$, $\xi n$, and $|\xi|^2n$ over it are
\begin{equation}
\begin{gathered}
 m_0=k_0\gamma+k_1b^2,\qquad m_1=p\,(k_0\gamma+k_1l\,b^2),\\
 m_2=k_0(\log l-\gamma)+k_1b^2\Bigl(a^2+\frac{b^2}2\Bigr) .
\end{gathered}
 \label{diskmoments}
\end{equation}
If
\begin{equation}
 \begin{gathered}
 a+b\leq\xi_0,\qquad m_0\geq U,\\
 m_1U\geq Vm_0,\qquad m_2U\leq Wm_0,
 \end{gathered}
 \label{diskcondition}
\end{equation}
a density $f$ of this kind exists. It is a mixture of $n$ on the disk and of $n$ on the mirror image of the disk with the center $-a$, multiplied by $U/m_0\leq1$. The mixture changes only the integral of $\xi$, to any value between $\pm m_1U/m_0$.

Finitely many disks are enough. For $u=(1-x)c+xd$ with $0\leq x\leq1$ the triple $(U,V,W)$ is the mean of the triples
\begin{equation}
 \Bigl(A+Bcd,\;\frac{v(c+d)}2,\;B+Acd\Bigr)
 \label{diskcorners}
\end{equation}
for $(c,c)$, $(c,d)$, and $(d,d)$ in place of $(c,d)$, with the weights $(1-x)^2$, $2x(1-x)$, and $x^2$. The same mean of three densities is a density for $u$. If each of the three triples has a disk that obeys Eq.~\eqref{diskcondition}, this covers the interval $c\leq u\leq d$.

\run{Outcomes with $t_j<\theta$} Write $t$ for $t_j$, and let $\delta\leq\delta_0=q/\theta$ be the total weight of the other outcomes. They take $\pi_j\cD(Q_j)$, up to multiples of $\pr0$, from the first kind of hidden states, whose total operator has the diagonal elements
\begin{equation}
\begin{aligned}
 s_0&=q\Bigl[k_0\Bigl(\log(1+\xi_0^2)-\frac{\xi_0^2}{1+\xi_0^2}\Bigr)+\frac{k_1\xi_0^4}2\Bigr],\\
 s_1&=q\Bigl[\frac{k_0\xi_0^2}{1+\xi_0^2}+k_1\xi_0^2\Bigr].
\end{aligned}
 \label{stocksums}
\end{equation}
The outcomes with $t_j<\theta$ share the rest of it in proportion to $\pi_j$. What outcome $j$ then still needs is $\pi_jR_j$ with
\begin{equation}
\begin{gathered}
 \langle0|R_j|0\rangle\geq R_0=A-vt-\frac{s_0}{1-\delta},\\
 \langle1|R_j|1\rangle\geq R_1=vt+\frac{B-s_1+\delta v\theta}{1-\delta},\\
 |\langle0|R_j|1\rangle|\leq z=v\sqrt t+\frac{v\sqrt{\delta q}}{1-\delta} .
\end{gathered}
 \label{restbounds}
\end{equation}
The hidden states of the second kind supply the off-diagonal element. Put $x_j(\varphi)=\operatorname{Re}(\langle0|R_j|1\rangle\,\mathrm e^{\mathrm i\varphi})$. The density $2\pi_j(|x_j|+x_j)$ is nonnegative and supplies this element, because $|x_j|$ has the period $\pi$ and does not contribute to it. Its total weight is $\frac4\pi\pi_j|\langle0|R_j|1\rangle|$. The off-diagonal elements of all $\pi_jR_j$ add up to zero, because the sum of all operators is diagonal. These densities thus add up to $2\sum_j\pi_j|x_j|$. This is at most $2v\sqrt q$, because $\sum_j\pi_j|\langle0|R_j|1\rangle|$ is at most the sum of $v\pi_j\sqrt{t_j}$ over all outcomes. For $w_0\geq2v\sqrt q$ what remains of the hidden states of the second kind also has the period $\pi$, so that it contributes only to the diagonal elements. We divide it among the outcomes such that outcome $j$ receives hidden states of the second kind with the total weight $\pi_ju_j$, where $u_j\leq\min\{\mu\langle0|R_j|0\rangle,\langle1|R_j|1\rangle/\mu\}$. The states $\ket0$ and $\ket1$ then supply the rest of the diagonal elements. This is possible if $\frac4\pi z\leq\mu R_0$, $\frac4\pi\mu z\leq R_1$, and $w_0\leq(1-\delta)\min\{\mu R_0,R_1/\mu\}$ for all $t$ and $\delta$. The worst values of $t$ and $\delta$ are $\theta$ and $\delta_0$ in the first inequality, and $\theta$ and $q/(4\theta)$ in the second one, provided that $\mu\geq\frac\pi2\sqrt\theta$. Altogether it is enough that
\begin{equation}
\begin{gathered}
 \max\Bigl\{\frac4\pi v\sqrt\theta,\,w_0\Bigr\}\leq\mu\,[(1-\delta_0)(A-v\theta)-s_0],\qquad2v\sqrt q\leq w_0,\\
 \frac4\pi\mu v\Bigl[\sqrt\theta+\frac q{4\sqrt\theta}\Bigr]\leq B-s_1+v\theta,\qquad\mu w_0\leq B-s_1 .
\end{gathered}
 \label{ringconditions}
\end{equation}
The weights of $\ket0$ and $\ket1$ follow from the sum of all operators and do not depend on the measurement.

\run{Numbers} For $\nu=0.02$ take $\theta=10^{-3}$, $k_0=52$, $k_1=0.01$, $\xi_0=22.5$, $\mu=0.064$, and $w_0=0.024$. The first part of the proof does not depend on $r$. The script \texttt{one\_pair.py} covers the range $0\leq u\leq(1/\theta-1)^{1/2}$ by 44 intervals and gives rational numbers $p$ and $l$ for their 89 triples. It checks Eq.~\eqref{diskcondition} in exact arithmetic, with a rational upper bound for the logarithm. For $r=1.2\times10^{-2}$ we have $s_0=0.224$ and $s_1=8.20\times10^{-3}$, and Eq.~\eqref{ringconditions} reads $0.0395\leq0.0399$, $0.0235\leq0.024$, $0.00262\leq0.00278$, and $0.00154\leq0.00180$. If $r$ decreases, all conditions become weaker. One pair therefore fails for all $r\leq1.2\times10^{-2}$, whatever Bob measures. \qed

\subsection{Two pairs below the threshold}

Let $N=2$ and $\rho\geq\nu\rho_A\otimes\id/2$. We show that there is a constant $c_0>0$ such that Bob cannot steer Alice if $\nu$ is small and $r\leq c_0\,\nu^{3/2}/\sqrt{\log(1/\nu)}$. The letter $c$ denotes constants, not always the same, that do not depend on $\nu$ and $r$. For one pair the hidden states for an outcome come from a cap. For two pairs the noise depends on the direction, and the cap becomes an ellipsoid. The test of Sec.~\ref{twoabove} shows that the factor $1/\sqrt{\log(1/\nu)}$ is needed.

\run{The noise of two pairs} For a pure state $Q$ of two qubits let $\ket{\tilde Q}=(\sigma_y\otimes\sigma_y)\ket{Q^*}$, so that $C_Q=|\langle Q|\tilde Q\rangle|$ is its concurrence \cite{wootters}. The reduced operators of $Q$ obey $Q_A\otimes\id+\id\otimes Q_B=\id+Q-\tilde Q$, as the Schmidt basis shows. Hence
\begin{equation}
 \cD(Q)=(1-\nu)\Bigl(1-\frac\nu2\Bigr)Q+(1-\nu)\frac\nu2\,(\id-\tilde Q)+\frac{\nu^2}4\,\id .
 \label{flipmap}
\end{equation}

\run{Ellipsoids} Let $p_1\geq p_2=p_3\geq p_4$ be the eigenvalues of $\cD(Q)$ with the eigenvectors $\ket{e_i}$, and consider the states $\sum_i\sqrt{x_i}\,\mathrm e^{\mathrm i\varphi_i}\ket{e_i}$ with independent random phases, with $(x_2,x_3,x_4)$ uniformly distributed in the region $\sum_{i\geq2}x_i/p_i\leq4$, and with $x_1=1-x_2-x_3-x_4$. The mean of $x_i$ is $p_i$, so that the mean state is $\cD(Q)$. Relative to the uniform distribution of all states the density is $1/(64\,p_2p_3p_4)$. Both $\ket Q$ and $\ket{\tilde Q}$ lie in the plane of the two product vectors in the Schmidt decomposition of $Q$. By Eq.~\eqref{flipmap} two eigenvectors are orthogonal to this plane, and the trace and the determinant on the plane give the other two eigenvalues,
\begin{equation}
 p_2=p_3=\frac\nu2\Bigl(1-\frac\nu2\Bigr),\qquad
 p_1p_4=\frac{\nu^2}4\Bigl(1-\frac\nu2\Bigr)^2+\frac{C_Q^2}4\,(1-\nu)^2[1-(1-\nu)^2] .
 \label{twonoise}
\end{equation}
The density is therefore at most $c/[\nu^3(\nu+C_Q^2)]$.

Let $x_\lambda$ and $z_\lambda$ be the weights of $\lambda$ on the strings with one and with two ones. If the ellipsoid of $Q$ contains $\lambda$, then $\langle\lambda|\cD(Q)^{-1}|\lambda\rangle\leq4+1/p_1\leq6$ and hence $\lambda\leq6\,\cD(Q)$. This relation and the small distance between $\lambda$ and $Q$ give
\begin{equation}
 x_\lambda\leq6\,(x_Q+2\nu),\quad z_\lambda\leq6\,(z_Q+\nu x_Q+\nu^2),\quad
 x_Q\leq c\,(x_\lambda+\nu),\quad \nu+C_\lambda^2\leq c\,(\nu+C_Q^2).
 \label{twogeometry}
\end{equation}
For the last one note that $|C_\lambda|\leq C_Q+2\sqrt{x_4}+x_2+x_3$ and $x_4\leq4p_4\leq c(\nu^2+\nu C_Q^2)$.

\run{The stock} We call an outcome rare if $x_Q>\theta\nu$ or $z_Q>\theta\nu^2$ with a small constant $\theta$. Since $\sum_j\pi_jx_{Q_j}\leq2r^2$ and $\sum_j\pi_jz_{Q_j}\leq r^4$, the rare outcomes have at most the weight $c(r^2/\nu+r^4/\nu^2)$. By Eq.~\eqref{twogeometry} those whose ellipsoids contain a given $\lambda$ have at most the weight $cr^2/x_\lambda$ if $x_\lambda\geq c\nu$, and $cr^4/z_\lambda$ if $z_\lambda\geq c(\nu x_\lambda+\nu^2)$. A stock with the density
\begin{equation}
 n(\lambda)=\frac c{\nu^3(\nu+C_\lambda^2)}\,\min\Bigl\{\frac{r^2}\nu+\frac{r^4}{\nu^2},\ \frac{r^2}{x_\lambda},\ \frac{r^4}{z_\lambda}\Bigr\}
 \label{twostock}
\end{equation}
thus serves the rare outcomes of every measurement, where the second and the third term count only for $x_\lambda\geq c\nu$ and $z_\lambda\geq c(\nu x_\lambda+\nu^2)$, respectively. It does not change if the phases of the two qubits are turned, so that its operator is diagonal. We compare it with $\tau=\cD(\pr{00})$, whose diagonal elements are close to $1$, $\nu/2$, $\nu/2$, and $\nu^2/4$. The largest ratio is at most $c\int n(\lambda)(1+x_\lambda/\nu+z_\lambda/\nu^2)\,d\lambda$. The measure $d\lambda$ is flat in the weights of the strings, and $C_\lambda=2|\langle00|\lambda\rangle\langle11|\lambda\rangle-\langle01|\lambda\rangle\langle10|\lambda\rangle|$. Three regions matter. (i) For $x_\lambda\leq c\nu$ and $z_\lambda\leq c\nu^2$ the integrand is at most $cr^2/\nu^5$ and the measure at most $c\nu^4$. (ii) For $z_\lambda\geq c(\nu x_\lambda+\nu^2)$ the integrand is at most $cr^4\nu^{-5}/(\nu+C_\lambda^2)$. Since $C_\lambda$ has the density $3C\sqrt{1-C^2}$, the integral of $1/(\nu+C_\lambda^2)$ is at most $c\log(1/\nu)$. (iii) For $x_\lambda\geq c\nu$ and $z_\lambda\leq c(\nu x_\lambda+\nu^2)$ the integrand is at most $cr^2\nu^{-4}/(\nu+C_\lambda^2)$. Let $x_1$ and $x_2$ now be the weights on the two strings with a single one. Where $x_1x_2\geq c\nu$, $C_\lambda^2\geq x_1x_2$ holds, because $z_\lambda$ is small. As the range of $z_\lambda$ has the length $c\nu(x_1+x_2)$, this part contributes at most $cr^2\nu^{-3}\log(1/\nu)$. The set $x_1x_2\leq c\nu$ contributes at most $cr^2\nu^{-3}$. Hence the stock is at most $s\tau$ with
\begin{equation}
 s=c\Bigl(\frac{r^2}{\nu^3}+\frac{r^4}{\nu^5}\Bigr)\log\frac1\nu ,
 \label{twobound}
\end{equation}
which is as small as we like for $r\leq c_0\nu^{3/2}/\sqrt{\log(1/\nu)}$ with a small $c_0$.

\run{Likely outcomes} They are close to $\ket{00}$. Let $w$ be a bound on the weight of the rare outcomes, let $\mathcal B$ be what the total operator $\cD(\FN^2)/\Tr\FN^2$ leaves after the stock is subtracted, and let $\mathcal U$ be the unused part of the stock divided by the weight of the likely outcomes. The likely outcomes share $\mathcal B$, which is diagonal, in the form of the vectors $\mathcal B^{1/2}\ket i$ with the weight $1-\epsilon$ and of the vectors $\mathcal B^{1/2}\sum_k\mathrm e^{\mathrm i\varphi_k}\ket k$ with independent random phases and the weight $\epsilon$. Let $\pi_{\rm l}\geq1-w$ be the total weight of the likely outcomes. The operators $\mathcal R_j=\mathcal B^{-1/2}[\cD(Q_j)-\mathcal U]\mathcal B^{-1/2}$ with the weights $\pi_j$ add up to $\id$. Outcome $j$ receives the vectors with phases with the density $\pi_j[\epsilon/\pi_{\rm l}+\sum_{i\neq k}\langle i|\mathcal R_j|k\rangle\,\mathrm e^{\mathrm i(\varphi_k-\varphi_i)}]$, which supplies the off-diagonal elements, and the vectors $\mathcal B^{1/2}\ket i$ with the weights $\pi_j[\langle i|\mathcal R_j|i\rangle-\epsilon/\pi_{\rm l}]$. These numbers add up to $\epsilon$ and to $1-\epsilon$ for each $i$, and they are nonnegative if
\begin{equation}
 \sum_{i\neq k}\frac{|\langle i|\cD(Q_j)-\mathcal U|k\rangle|}{(\mathcal B_{ii}\mathcal B_{kk})^{1/2}}\leq\epsilon\leq(1-w)\min_i\frac{\langle i|\cD(Q_j)-\mathcal U|i\rangle}{\mathcal B_{ii}} .
 \label{twolikely}
\end{equation}
In units of $\tau$, the noise turns an amplitude of $Q_j$ on a string with $i$ ones into a cross term of at most $c\,\nu^{-i/2}$ times this amplitude. The off-diagonal elements of $\cD(Q_j)$ are therefore at most $c\sqrt\theta$, and those of $\mathcal U$ obey the same bound, because the sum over all outcomes is diagonal. The right side of Eq.~\eqref{twolikely} is at least $1-c(\theta+s)$. An $\epsilon$ exists if $\theta$ and $c_0$ are small. \qed

\run{Numbers} For Table~\ref{tabthresholds} of the article we use the same model with explicit bounds and call an outcome rare if $x_Q>\theta_1$ or $z_Q>\theta_2$. Put $A=1-\nu/2$, $B=\nu/2$, and let $\alpha_0$ with $\tan2\alpha_0=\nu/(2\sqrt{1-\nu})$ be the largest angle between $\ket{e_1}$ and $Q$. If the ellipsoid of $Q$ contains $\lambda$, the angle between $\lambda$ and $Q$ is at most $\alpha=\arccos(1-\nu)+\alpha_0$, because $\sum_{i\geq2}x_i\leq4AB=1-(1-\nu)^2$. (i) Let $\ket\phi$ be the normalized part of $\lambda$ on $\ket{01}$ and $\ket{10}$. Then $|\langle\phi|Q\rangle|^2\geq b(x_\lambda)$ with $b(x)=\sin^2[(\arcsin\sqrt x-\alpha)_+]$, and $\sum_j\pi_j|\langle\phi|Q_j\rangle|^2\leq r^2$. In the same way $x_Q\leq X$ with $X=\min\{\sin^2\min(\arcsin\sqrt{x_\lambda}+\alpha,\frac\pi2),1-b(a_\lambda)\}$, where $a_\lambda=1-x_\lambda-z_\lambda$. (ii) By the Cauchy--Schwarz inequality $\sqrt{z_\lambda}\leq\sqrt{z_Q}+\alpha_0+2\langle11|\cD(Q)|11\rangle^{1/2}$, and $\langle11|\cD(Q)|11\rangle=B^2+(1-\nu)(Bx_Q+z_Q)$. For every $0<\gamma<1$ this gives $(1-\nu)Bx_Q+K_\gamma z_Q\geq T_\gamma$ with $K_\gamma=1-\nu+(1-\gamma)/(4\gamma)$ and $T_\gamma=\frac14(1-\gamma)(\sqrt{z_\lambda}-\alpha_0)_+^2-B^2$. (iii) $C_Q\geq c_\lambda$, where $c_\lambda$ solves $C_\lambda=c_\lambda+\max_{0\leq u\leq4}[2\sqrt{u\,p_4}+AB(4-u)]$ with $p_4$ at the concurrence $c_\lambda$, or is zero if there is no solution. The stock therefore needs at most the density
\begin{equation}
 n(\lambda)=\frac1{64A^2B^2\,p_4(c_\lambda)}\,\min\Bigl\{\frac{2r^2}{\theta_1}+\frac{r^4}{\theta_2},\ \frac{r^2}{b(x_\lambda)},\ \frac{2(1-\nu)Br^2+K_\gamma r^4}{T_\gamma},\ \frac{K_\gamma r^4}{T_\gamma-(1-\nu)BX}\Bigr\} ,
 \label{twofinite}
\end{equation}
where the last two terms count only if their denominators are positive. With bounds of the form $1/p_4(c_\lambda)\leq k_1/(k_2+C_\lambda^2)$ the mean over the relative phase of the strings is elementary. We bound the remaining threefold integral by an upper sum with $400\times400\times48$ cells. On each cell every factor takes its largest value, and all rounding is in the safe direction. Let $s_i$ be the resulting bounds for the diagonal elements of the stock, relative to those of the total operator.

With the first term in Eq.~\eqref{twofinite} as $w$, bounds for both sides of Eq.~\eqref{twolikely} follow from $\theta_1$, $\theta_2$, $w$, and the $s_i$. For a likely $Q$ the products $|\langle i|Q\rangle\langle Q|k\rangle|$ of two strings add up to at most $\sqrt{2\theta_1}$ (none and one), $\sqrt{2\theta_1\theta_2}$ (one and two), $\sqrt{\theta_2}$ (none and two), and $\theta_1/2$ (one and one), where the brackets give the numbers of ones. The off-diagonal elements of $\mathcal U$ are tiny, because those of all rare outcomes together are at most of order $r\sqrt w$. For $\nu=0.02$, $\theta_1=4.5\times10^{-5}$, $\theta_2=10^{-9}$, and $r=2.8\times10^{-4}$ the upper sums give $s_i\leq0.029$, $0.178$, and $0.882$ for no, one, and two ones. The left side of Eq.~\eqref{twolikely} is then at most $0.84$ and the right side at least $0.96$. If $r$ decreases, the condition becomes weaker.

\subsection{Two pairs above the threshold}
\label{twoabove}

Let the source be $\rho_v$. The noise does not treat all directions around an outcome alike. Let $\ket{e_Q}$ be the unit vector along $\ket{\tilde Q}-\langle Q|\tilde Q\rangle\ket Q$, which exists for $C_Q<1$. By Eq.~\eqref{flipmap}
\begin{equation}
 \langle Q|\cD(Q)|Q\rangle=1-\nu-\nu(1-\nu)\frac{C_Q^2}2+\frac{\nu^2}4,\qquad
 \langle e_Q|\cD(Q)|e_Q\rangle=\nu(1-\nu)\frac{C_Q^2}2+\frac{\nu^2}4 .
 \label{flipnoise}
\end{equation}
The noisy state of a weakly entangled outcome thus stays close to $Q$ along $\ket{e_Q}$, and so must its hidden states.

Let $Q$ be uniformly distributed on the unit vectors of $V_1$, which is spanned by $\ket{00}$, $\ket{01}$, and $\ket{10}$, and let $x_Q$ be its weight on $\ket{01}$ and $\ket{10}$. Bob measures whether his qubits are in the state proportional to $\FN^{-1}\ket Q$. The filter turns this projector into $w_QQ$ with $w_Q=r^2/[x_Q+r^2(1-x_Q)]$. For a yes Alice evaluates, up to a complex conjugation,
\begin{equation}
 g_Q\,\bigl[Q-(1-3\nu)\,\id-\mu_Q\pr{e_Q}\bigr],\qquad\mu_Q=\frac1{C_Q^2+\nu/2},
 \label{flipoperator}
\end{equation}
with $g_Q=1/[\nu^2(C_Q^2+\nu)]$ for $x_Q\geq\frac14$ and $g_Q=0$ otherwise. By Eq.~\eqref{flipnoise} the expectation of the bracket in $\cD(Q)$ is at least $\nu$. With the weights $x_1$ and $x_2$ of $Q$ on $\ket{01}$ and $\ket{10}$ we have $C_Q^2=4x_1x_2$, and these weights are uniformly distributed on a triangle with the density two. Restricting them to $\frac14\leq x_1\leq\frac12$ and $x_2\leq\frac12$ shows that the mean of $g_Q$ is at least $\log2\,\log[1/(2\nu)]/(2\nu^2)$. Outcomes with all concurrences between $\sqrt\nu$ and one contribute to the logarithm. With $w_Q\geq r^2$ the quantum value is therefore at least $r^2\log2\,\log[1/(2\nu)]/(2\nu)$.

A hidden pure state $\psi$ contributes $g_Q[3\nu-(1+\mu_Q)|\langle e_Q|\psi\rangle|^2-\|\Pi_Q\psi\|^2]_+$ for the setting $Q$, where $\Pi_Q$ projects onto the two directions orthogonal to $Q$ and $\ket{e_Q}$. This vanishes unless $x_Q\geq\frac14$, $|\langle Q|\psi\rangle|^2>1-3\nu$, and $|\langle e_Q|\psi\rangle|^2<3\nu(C_Q^2+\nu/2)$. Let $\ket u$ be the unit vector along the part of $\psi$ in $V_1$. We show below that these $Q$ have the measure $c\,\nu^2(C_u^2+\nu)$ at most and that for them $C_Q^2+\nu$ and $C_u^2+\nu$ differ at most by a constant factor, where the constants $c$ do not depend on $\nu$, $r$, and $\psi$. Since $g_Q\leq c/[\nu^2(C_u^2+\nu)]$ for these $Q$, a hidden state then contributes at most $c\,\nu$, and only if its weight on $\ket{01}$ and $\ket{10}$ exceeds $\frac18$. The hidden states add up to $\cD(\FN^2)$, whose weight on these two strings is at most $\nu+2r^2$. Every LHS model thus gives at most $c\,\nu(\nu+2r^2)$. Hence Bob can steer Alice with two pairs if $r^2\log(1/\nu)\geq c\,\nu^3$ with a suitable constant $c$, that is, above a constant times $\nu^{3/2}/\sqrt{\log(1/\nu)}$. Together with the preceding section this proves the statement on two pairs in Proposition~\ref{prweak} of the article.

\run{Proof of the claim} Put $\beta(\phi,\chi)=\phi^{\mathsf T}(\sigma_y\otimes\sigma_y)\,\chi$ for vectors $\phi$ and $\chi$. Then $\langle\tilde Q|\psi\rangle=\beta(Q,\psi)$, $C_Q=|\beta(Q,Q)|$, and $|\beta(\phi,\chi)|\leq\|\phi\|\,\|\chi\|$. Write $\ket Q\propto\ket u+\ket\delta$ with $\ket\delta\in V_1$ orthogonal to $\ket u$, and $\ket\psi=a\ket u+b\ket{11}$ with $a>0$. Then $|\delta|^2\leq6\nu$ and $|b|^2\leq3\nu$, so that $|C_Q-C_u|\leq3|\delta|\leq3\sqrt{6\nu}$. Hence $C_Q^2+\nu\leq109\,(C_u^2+\nu)$ and $C_u^2+\nu\leq109\,(C_Q^2+\nu)$, which is the second statement. If $C_u^2\geq\frac12$, the bound on $|\delta|$ alone gives the first. Otherwise
\begin{equation}
 \sqrt{1+|\delta|^2}\sqrt{1-C_Q^2}\,\langle e_Q|\psi\rangle=b\,\beta(u,\ket{11})-\beta(a\ket u-b\ket{11},\delta)+R(\delta),
 \label{flipslab}
\end{equation}
where $|R|\leq3|\delta|^2$ and the derivatives of $R$ are of order $|\delta|$. On $V_1\ominus u$ the linear form in Eq.~\eqref{flipslab} is $\delta\mapsto\langle a\tilde u+b^*\ket{00}|\delta\rangle$. The part of $\ket{\tilde u}$ in $V_1$ has the norm $\sqrt{x_u}$ and the overlap $C_u$ with $\ket u$. Since $C_u\leq x_u$, $C_u^2\leq\frac12$, and $x_u\geq x_Q-\sqrt{3\nu}\geq\frac18$, the norm of the form is at least $a(x_u-C_u^2)^{1/2}-|b|\geq\frac14$ for small $\nu$. In coordinates along the form and orthogonal to it, the condition $|\langle e_Q|\psi\rangle|^2<3\nu(C_Q^2+\nu/2)$ thus confines the first coordinate of $\delta$ to a disk of radius $c\,[\nu(C_u^2+\nu)]^{1/2}$ for each value of the second, which lies in a disk of radius $(6\nu)^{1/2}$. In these coordinates the uniform distribution of $Q$ has the density $2(1+|\delta|^2)^{-3}/\pi^2$, which proves the claim. \qed

\subsection{Two pairs with $2\%$ noise}
\label{twopairs}

For $\nu=0.02$ two pairs are enough for Bob if $r\geq3.6\times10^{-3}$. This is the entry $r_{\rm yes}$ for two pairs in Table~\ref{tabthresholds} of the article. We use the test of Eq.~\eqref{onetest} for the source $\rho_v$ with $N=2$ and $\nu\leq\varepsilon\leq\frac1{10}$. The weight $x_Q$ has the density $2x$, and for given $x_Q=x$ the mean of $C_Q^2$ is $2x^2/3$. The weight of $\cD(Q)$ outside $V_1$ is $\nu^2/4+\nu(1-\nu)x/2$. By Eq.~\eqref{flipnoise} the mean of $\langle Q|\cD(Q)|Q\rangle-(1-\varepsilon)\Tr\Pi_1\cD(Q)$ is then $a(x)=\varepsilon-\nu+\frac14\nu^2-\frac13\nu(1-\nu)x^2+(1-\varepsilon)[\frac14\nu^2+\frac12\nu(1-\nu)x]$. It is positive, because $\varepsilon\geq\nu$ and $\frac13x<\frac12(1-\varepsilon)$. Since $w_Q\geq r^2/[x(1+r^2/4\varepsilon)]$ for $x\geq4\varepsilon$, Bob can steer Alice if
\begin{equation}
 \frac{r^2}{1+\frac{r^2}{4\varepsilon}}\int_{4\varepsilon}^1\frac{2x-\varepsilon}{1-\frac{3\varepsilon}4}\,a(x)\,dx
 >\frac{2\varepsilon^3}3\Bigl[\frac\nu2+r^2\Bigl(1-\frac\nu2\Bigr)\Bigr]\Bigl[1-\frac\nu2+r^2\,\frac\nu2\Bigr] .
 \label{twopairtest}
\end{equation}
For $\varepsilon=0.025$ the integral is $0.008216$. At $r=3.6\times10^{-3}$ the two sides are $1.065\times10^{-7}$ and $1.033\times10^{-7}$, and their ratio increases with $r$ up to $r=0.015$, beyond which one pair is enough. \qed

\section{Smaller blocks: proof of Theorem~\ref{thtrade}(c) and (d)}
\label{strongnoise}

The notation is that of Appendixes~\ref{appone} and \ref{appsmall} of the article.

\subsection{Results}
\label{resultssec}

\begin{statement}{Proposition S1 (Heights of the steps)}
Let $\rho$ be an entangled two-qubit state of full rank, let $y$ be its number in Eq.~(\ref{ydef}) of the article, and put $\ell=\log(1/r)$. The constants $c_n$ do not depend on $r$, which is sufficiently small. We consider successful tests of steering by Bob.\\
(a) Let $n\geq0$ be an integer, and let $h_1,\dots,h_{n+1}$ be positive integers with
\begin{equation}
 \prod_{j=1}^{n+1}(1+y^{h_j})<2 ,
 \label{heights}
\end{equation}
and let $h$ be their sum. Then there is such a test with at most $c_n\ell^{1/(n+1)}$ pairs per block, $c_nr^{-2h}$ settings, and $c_nr^{-2h}$ pairs in total.\\
(b) Let $1\leq n<n'$ be integers, let $z_0\in(0,1)$ solve $z_0^{n'}+n'z_0=n'-1$, and let $y>z_0^n$. Then every such test with at most $[\ell/(c_n\log\ell)]^{1/n}$ pairs per block needs more than $r^{-2n'-2}/\ell^{c_n}$ settings and more than this number of pairs in total.
\end{statement}

With $h_j=1$ part (a) is Theorem~\ref{thtrade}(c) of the article. The proof of part (b) contains that of Theorem~\ref{thtrade}(d). If $(1+y)^{n+1}$ is only a little above two, it is enough to put a single $h_j$ equal to two, because $y^2<y$. The height of step $n$, defined up to powers of $\ell$, is then $r^{-2n-4}$, the least one that Theorem~\ref{thtrade}(d) allows.

For strong noise the steps are much higher. For example, step one has the height $r^{-10}$ for $0.6926<y<0.6997$, by part (a) with $(h_1,h_2)=(2,3)$ and by part (b) with $n'=4$. If $y\to1$ after $r\to0$, which for $\rho_v$ is the limit $v\to\frac13$ of separable pairs, the exponent of $1/r$ at step $n\geq1$, that is, for blocks of about $\ell^{1/(n+1)}$ pairs, is of order $1/(1-y)$. By part (b) it grows at least like $2xn/(1-y)$ with the solution $x\simeq1.278$ of $x=1+\mathrm e^{-x}$, because $n'(1-z_0)\to x$ for $n'\to\infty$. By part (a) with equal $h_j$ it grows at most like $2(n+1)\log[1/(2^{1/(n+1)}-1)]/(1-y)$.

\subsection{Two more preparations by Alice}
\label{appbetter}

\run{Better pairs} If Alice first combines $m_0$ pairs, she can bring the number $\tilde y$ in Eq.~(\ref{xform}) of the article as close to $y$ as desired. By an invertible filter of hers, which does not change $y$, we may assume that $\rho_{00}=\id$, up to a factor. Put $T=\rho_{11}-\rho_{10}\rho_{01}$ and $\Delta=\rho_{01}\rho_{10}-\rho_{10}\rho_{01}$. By Eq.~(\ref{ydef}) of the article there is a unit vector $\ket\vartheta$ with $\langle\vartheta|T|\vartheta\rangle=y^2\Delta_\vartheta$ and $\Delta_\vartheta=\langle\vartheta|\Delta|\vartheta\rangle>0$. Let $\ket{\vartheta^\perp}$ be a unit vector orthogonal to it, and put $s_0=\langle\vartheta|\rho_{01}|\vartheta\rangle$, $s_1=\langle\vartheta|\rho_{01}|\vartheta^\perp\rangle$, and $s_2=\langle\vartheta^\perp|\rho_{01}|\vartheta\rangle$, so that $\Delta_\vartheta=|s_1|^2-|s_2|^2$. Of the states of his $m_0$ qubits Bob uses $\ket{\bar0}=\ket{0\cdots0}$ and the equal superposition $\ket W$ of the states with one qubit in $\ket1$. For $\ket{\bar0}$ and $\ket{\bar1}=\ket W-\sqrt{m_0}\,s_0\ket{\bar0}$ the operators on Alice's side are $\rho_{\bar0\bar0}=\id$, $\rho_{\bar0\bar1}=\Sigma$, and $\rho_{\bar1\bar1}=\Sigma^\dagger\Sigma+\bar T$, where $\Sigma$ is the sum of $\rho_{01}-s_0$ over all $m_0$ qubits divided by $\sqrt{m_0}$, and $\bar T$ is the mean of $T$. On the symmetric states in which $l$ of Alice's qubits are in $\ket{\vartheta^\perp}$ and the others in $\ket\vartheta$ these operators tend, for fixed $l$ and $m_0\to\infty$, to
\begin{equation}
 \Sigma\to s_1\hat a+s_2\hat a^\dagger,\qquad\bar T\to y^2\Delta_\vartheta ,
 \label{betterpairs}
\end{equation}
with the annihilation operator $\hat a$ of a mode with $l$ excitations. Since $|s_2|<|s_1|$, a squeezed vacuum state $\ket f$ obeys $(s_1\hat a+s_2\hat a^\dagger)\ket f=0$. The commutator of $s_1\hat a+s_2\hat a^\dagger$ and its adjoint is $\Delta_\vartheta$. Hence $\langle f|\rho_{\bar1\bar1}|f\rangle\to y^2\Delta_\vartheta$, whereas $\langle f|\rho_{\bar0\bar1}\rho_{\bar0\bar0}^{-1}\rho_{\bar1\bar0}|f\rangle\to\Delta_\vartheta$. With $\ket f$, cut off at a large fixed number of excitations, in place of $\ket{\alpha_1}$ Eq.~(\ref{onevector}) of the article thus holds for large $m_0$ with a number $\tilde y$ close to $y$, and the $m_0$ pairs act like one pair with this number.

For a measurement vector $\psi_0\ket0+\psi_1\ket1$ of this new pair Bob uses the vector $(\psi_0-r\sqrt{m_0}\,s_0\psi_1)\ket{\bar0}+\psi_1\ket W$ of his $m_0$ qubits. His filters turn it into $\psi_0\ket{\bar0}+r\psi_1\ket{\bar1}$, as if the new pair had passed the filter $F$. The replacement is a matrix with a norm of $1+O(r)$. Bob divides by this norm and adds an outcome without an announcement. For blocks of order $\log(1/r)$ pairs at most, every announcement keeps its probability up to a factor that tends to one. Since the inequality~\eqref{heights} is strict, we can fix $m_0$ and the cut-off such that it also holds for $\tilde y$. Below, a pair is such a combination, prepared as in Appendix~\ref{appprep} of the article, and $y$ stands for $\tilde y$.

\run{Rows of pairs} In group $j$ of the test below a row of $h_j$ pairs takes the place of a pair. Alice projects the qubits of every row on the span of $\ket{0\cdots0}$ and $\ket{1\cdots1}$ and keeps the rows that pass, and Bob uses only the same two states. Such a row acts like one pair whose elements $p_{kl}$ and $c$ are the powers of order $h_j$ of those of a single pair. Hence $y_j=y^{h_j}$ takes the place of $y$, and Bob's filter multiplies $\ket{1\cdots1}$ by $r^{h_j}$. Below we read every row as one pair of qubits.

\subsection{Modes and test}
\label{appseveral}

\run{Modes} A mode of group $j$ consists of $m$ rows, where $m$ is a large constant. Let $\ket{D_l}$ be the equal superposition of all states of the $m$ qubits in which $l$ of them are in $\ket1$. Alice projects the qubits of a mode on the span of $\ket{D_0},\dots,\ket{D_m}$, keeps the modes that pass, and reads $\ket{D_l}$ as the state of a bosonic mode with $l$ excitations. Bob will use only $\ket{D_0}$ and $\ket{D_1}$. Let $B_{00}$, $B_{01}$, $B_{10}$, and $B_{11}$ be the operators on Alice's mode that these states of Bob's leave, in units of $p_{00}^m$. Counting the pairs in which the states of the two sides match gives for $m\to\infty$
\begin{equation}
 B_{00}=\gamma^{\hat n},\qquad B_{01}=B_{10}^\dagger=\frac c{p_{00}}\,\gamma^{\hat n}\hat a,\qquad
 B_{11}=\frac{p_{01}}{p_{00}}\,\gamma^{\hat n}+\frac{|c|^2}{p_{00}^2}\,\hat a^\dagger\gamma^{\hat n}\hat a
 \label{modeblocks}
\end{equation}
with $\hat n=\hat a^\dagger\hat a$ and $\gamma=p_{10}/p_{00}$. For finite $m$ the elements $\langle l|B_{01}|l+1\rangle$ have a further factor $\sqrt{1-l/m}$, and $\langle l|B_{11}|l\rangle$ has the factor $1-l/m$ and the further term $(l/m)(p_{11}/p_{00})\,\gamma^{l-1}$. All elements are thus at most $\gamma^l$ times a polynomial in $l$ that does not depend on $m$, and the operators converge to these in trace norm, together with their products with powers of $\hat n$. With a diagonal filter on her qubits Alice can choose $\gamma$, and she takes $\gamma=y_j/(1+y_j)$. If Bob finds $\ket{D_0}$, her mode is then in a thermal state with the mean number $y_j$. If he finds $\ket{D_1}$, an excitation has been added to this state, or it has been lost and the state is the thermal one. By Eq.~(\ref{xform}) of the article the traces of these two parts of $B_{11}$ have the ratio $1:y_j$, so that the excitation is present with the probability $1/(1+y_j)$. For finite $m$ put
\begin{equation}
 \bar n_j=\frac{\Tr B_{00}\hat n}{\Tr B_{00}},\qquad t_j=\frac{\Tr B_{11}}{\Tr B_{00}},\qquad
 \bar p_j=\frac{|\Tr B_{01}\hat a^\dagger|^2}{t_j\,(1+\bar n_j)\,(\Tr B_{00})^2} ,
 \label{modenumbers}
\end{equation}
which tend to $\bar n_j=y_j$ and $\bar p_j=1/(1+y_j)$ for $m\to\infty$. We fix $m$ so large that
\begin{equation}
 \bar p>1-\frac1{\sigma_{\rm t}^2},\qquad\bar p=\prod_{j=1}^{n+1}\bar p_j,\qquad\sigma_{\rm t}^2=\prod_{j=1}^{n+1}(1+\bar n_j) .
 \label{holecondition}
\end{equation}
This is possible, because $1/\bar p$ and $\sigma_{\rm t}^2$ tend to the left side of Eq.~\eqref{heights}, which is smaller than two.

\run{The test} A block has $n+1$ groups of modes. Group $j$ has $N_j$ modes, where $N_1=N$ and the ratios $N_{j+1}/N_j$ are constants that we choose large below. Let $\ket{1_i}$ be the state of a group in which Bob's mode $i$ is in $\ket{D_1}$ and all others are in $\ket{D_0}$. For a tensor $q$ with the components $q_{i_1\cdots i_{n+1}}$ let $\ket q=\sum q_{i_1\cdots i_{n+1}}\ket{1_{i_1}}\cdots\ket{1_{i_{n+1}}}$. A setting is an orthonormal basis of the space of these tensors, whose dimension is $D=N_1\cdots N_{n+1}$, and Bob announces which of its states he finds, if any. Since $\FN\ket q=r^h\ket q$ and $\Tr B_{01}=0$, all announcements have the same probability, which is of order $r^{2h}$ if the number of pairs in a block is at most of order $\log(1/r)$.

If Bob announces $q$, Alice proceeds in three steps. (i) She checks whether each group $j$ has between $(\bar n_j-\epsilon)N_j$ and $(\bar n_j+\epsilon)N_j$ excitations, with a small constant $\epsilon>0$. If not, she uses the value zero. (ii) She projects every mode on coherent states, that is, she measures the operators $\pi^{-1}\pr z\,d^2z$. This gives vectors $z_j\in\mathbb C^{N_j}$. (iii) She inserts their complex conjugates into the tensor and forms
\begin{equation}
 \alpha=\langle q|Z\rangle,\qquad Z=z_1^*\otimes\cdots\otimes z_{n+1}^* ,
 \label{tensorvalue}
\end{equation}
and she evaluates $g(\alpha)$ with a function $g$ that we choose below. Let $\mathcal G_q$ be the operator of the whole measurement. We normalize $g$ such that $|g|\leq1$ and hence $\|\mathcal G_q\|\leq1$.

\run{Quantum value} The check in step (i) only counts excitations, so that the cross terms between the components of $q$ do not affect it. It is passed with a probability that tends to one uniformly in $q$, and we may omit it here. Let $f(z)=\langle z|B_{10}|z\rangle/\langle z|B_{00}|z\rangle$ and $\mathsf d(z)=\langle z|B_{11}|z\rangle/\langle z|B_{00}|z\rangle-|f(z)|^2$, which is not negative, because Bob's operators form a positive block matrix. For given results the $Q$ function of the operator that Bob's state $\ket q$ leaves on Alice's modes is the product of the numbers $\langle z|B_{00}|z\rangle$ of all modes times $\langle q|\mathsf H|q\rangle$ with $\mathsf H=\bigotimes_j(\pr{f_j}+\mathsf D_j)$. Here $\ket{f_j}$ is the vector of the numbers $f(z)$ of the modes in group $j$, and $\mathsf D_j$ is the diagonal matrix of the numbers $\mathsf d(z)$. Since $B_{10}$ adds one excitation, $f(z)$ is $z^*$ times a function of $|z|^2$, which is why $Z$ contains the conjugate results. Now let $q$ be random, and let $u$ be the unit vector along $Z$. For given results and a given number $x=|\langle q|u\rangle|^2$ the part of $q$ orthogonal to $u$ is uniformly distributed on a sphere. The mean of $\langle q|\mathsf H|q\rangle$ is therefore
\begin{equation}
 x\,\langle u|\mathsf H|u\rangle+\frac{1-x}{D-1}\bigl(\Tr\mathsf H-\langle u|\mathsf H|u\rangle\bigr) .
 \label{haarmean}
\end{equation}
If Bob finds $\ket{D_0}$ in all modes, the results of different modes are independent, and by the law of large numbers averages over the modes of a group tend to their mean values. With $\int z\,\langle z|B_{10}|z\rangle\,d^2z/\pi=\Tr B_{10}\hat a$ and $\int\langle z|B_{kl}|z\rangle\,d^2z/\pi=\Tr B_{kl}$ this gives $|Z|^2/D\to\sigma_{\rm t}^2$ and $\Tr\mathsf H/D\to\prod_jt_j$. Since $u$ is a product vector and $\mathsf D_j$ contributes only in the order $1/N$, $\langle u|\mathsf H|u\rangle/D\to\bar p\prod_jt_j$. The second moments of all these numbers are bounded, so that the mean values converge as well. Finally $\alpha=|Z|\langle q|u\rangle$ is asymptotically a complex Gaussian number with the variance $\sigma_{\rm t}^2$, and $x=|\alpha|^2/|Z|^2$. Relative to the probability of the announcement the distribution of $\alpha$, averaged over $q$, thus tends to
\begin{equation}
 P(\alpha)=\frac{\mathrm e^{-|\alpha|^2/\sigma_{\rm t}^2}}{\pi\sigma_{\rm t}^2}\Bigl[1-\bar p+\bar p\,\frac{|\alpha|^2}{\sigma_{\rm t}^2}\Bigr] .
 \label{avalue}
\end{equation}
For $m\to\infty$, $\bar p$ is the probability that no group loses its excitation. This part of the distribution has a hole at $\alpha=0$.

\run{The function $g$} By Eq.~\eqref{holecondition} we can choose $\sigma^2<1$ with $\bar p>\sigma'^2/\sigma_{\rm t}^2$ for $\sigma'^2=\sigma_{\rm t}^2-\sigma^2$. Let $G_s(\alpha)=\mathrm e^{-|\alpha|^2/s}/(\pi s)$. Then $P$ is the convolution of $G_{\sigma^2}$ with
\begin{equation}
 \tilde P(\alpha)=\Bigl[1-\frac{\bar p\,\sigma_{\rm t}^2}{\sigma'^2}+\frac{\bar p\,\sigma_{\rm t}^2|\alpha|^2}{\sigma'^4}\Bigr]G_{\sigma'^2}(\alpha) ,
 \label{deconvolved}
\end{equation}
which is negative at $\alpha=0$. Let $\phi$ be a smooth radial function with compact support, let $\hat\phi$ be its Fourier transform, and let $g$ be the function whose Fourier transform is $\mathrm e^{\sigma^2|\zeta|^2/4}$ times that of $|\hat\phi|^2$, up to a positive factor. Then $g$ is bounded and Lipschitz, and $g*G_{\sigma^2}$ is proportional to $|\hat\phi|^2\geq0$. Hence $g*G_s\geq0$ for all $s\geq\sigma^2$. The mean value of $g$ in the distribution~\eqref{avalue} is $\int|\hat\phi|^2\tilde P$, up to the factor, and it is negative if $\phi$ is so wide that $|\hat\phi|^2$ is concentrated near $\alpha=0$. For a random $q$ and $N\to\infty$ the mean value of $\mathcal G_q$ after an announcement therefore tends to a number $\bar G<0$.

\subsection{What hidden states can know}
\label{apptensors}

\begin{statement}{Lemma S1 (Random tensors)}
Let $\mathcal G_q$ be the operator of steps (i) to (iii) for a bounded Lipschitz function $g$ with $g*G_s\geq0$ for all $s\geq\sigma^2$, where $\sigma^2<1$, and let $\delta>0$. If $\epsilon$ is small enough and the ratios $N_{j+1}/N_j$ are large enough, there are numbers $A>0$ and $N_0$ such that the following holds for all $N\geq N_0$ and every state $\varrho$ of Alice's modes. A uniformly random unit tensor $q$ has $\Tr\varrho\,\mathcal G_q\leq-\delta$ with a probability of at most $\mathrm e^{-AN^{n+1}}$.
\end{statement}

\run{Proof} Step (i) only multiplies $\Tr\varrho\,\mathcal G_q$ by the probability of passing. We may thus assume that $\varrho$ passes with certainty, so that group $j$ has between $(\bar n_j-\epsilon)N_j$ and $(\bar n_j+\epsilon)N_j$ excitations, also after any results of the others.

\run{One group} For one group we leave out the index $j$. Let it have $N$ modes and at most $(\bar n+\epsilon)N$ excitations, and let $Y\geq0$ be a matrix on $\mathbb C^N$ with eigenvalues $\mu_k$. In its eigenbasis the result $z$ obeys
\begin{equation}
 \bigl\langle\mathrm e^{\theta\langle z|Y|z\rangle}\bigr\rangle=\Bigl\langle\prod_k(1-\theta\mu_k)^{-\hat n_k-1}\Bigr\rangle\leq\frac{(1-\theta\|Y\|)^{-(\bar n+\epsilon)N}}{\prod_k(1-\theta\mu_k)}
 \label{heterodyne}
\end{equation}
for $0\leq\theta\|Y\|<1$, with the number operators $\hat n_k$ of these modes, because $\int\mathrm e^{\theta|z|^2}\pr z\,d^2z/\pi=(1-\theta)^{-\hat n-1}$ for one mode. Take $\theta\|Y\|=\theta_0\leq\frac12$. Since $-\log(1-x)\leq x(1+\theta_0)$ for $0\leq x\leq\theta_0$, Markov's inequality gives
\begin{equation}
 \langle z|Y|z\rangle\leq(1+\theta_0)\bigl[\Tr Y+(\bar n+2\epsilon)N\|Y\|\bigr]
 \label{goodresult}
\end{equation}
except with a probability of at most $\mathrm e^{-\theta_0\epsilon N}$. In the same way $\langle\mathrm e^{-\theta|z|^2}\rangle=\langle(1+\theta)^{-\hat n-N}\rangle$ shows that $|z|^2\geq(1+\bar n-2\epsilon)N$ except with an exponentially small probability.

\run{Several groups} Since $\langle z^*|Y|z^*\rangle=\langle z|\bar Y|z\rangle$ and $\bar Y$ has the eigenvalues of $Y$, Eq.~\eqref{goodresult} holds also for the conjugate results. For a set $\mathcal A$ of groups put $Z_{\mathcal A}=\bigotimes_{j\in\mathcal A}z_j^*$ and
\begin{equation}
 B_{\mathcal A}(R)=\sum_{\mathcal B\subseteq\mathcal A}\,\prod_{j\in\mathcal A\setminus\mathcal B}(\bar n_j+2\epsilon)N_j\,\min\Bigl(R,\prod_{j\in\mathcal B}N_j\Bigr) .
 \label{knownpart}
\end{equation}
Let $Y\geq0$ act on the modes of $\mathcal A$ with $\|Y\|\leq1$ and $\Tr Y\leq R$. An induction over the groups shows that
\begin{equation}
 \langle Z_{\mathcal A}|Y|Z_{\mathcal A}\rangle\leq(1+\theta_0)^{2|\mathcal A|}B_{\mathcal A}(R)
 \label{severalbound}
\end{equation}
except with a probability of at most $\mathrm e^{-cN}$, where $c>0$ does not depend on $Y$. For one group this is Eq.~\eqref{goodresult}. Otherwise let $j_0$ be the smallest group in $\mathcal A$ and $\mathcal A'$ the rest. For given results of the groups in $\mathcal A'$ Eq.~\eqref{goodresult} applies to the operator $Y_0=\langle Z_{\mathcal A'}|Y|Z_{\mathcal A'}\rangle$ of group $j_0$. Its trace is $\langle Z_{\mathcal A'}|Y'|Z_{\mathcal A'}\rangle$ with the partial trace $Y'$ of $Y$ over group $j_0$, which has a norm of at most $\bar R=\min(N_{j_0},R)$ and the trace $\Tr Y\leq R$. Let $\mathcal W$ be a set of at most $(12/\theta_0)^{2N_{j_0}}$ unit vectors of $\mathbb C^{N_{j_0}}$ such that every unit vector lies within the distance $\theta_0/4$ of one of them. Then $\|Y_0\|\leq(1-\theta_0/2)^{-1}\max\langle Z_{\mathcal A'}|\langle u|Y|u\rangle|Z_{\mathcal A'}\rangle$, where $u$ runs over $\mathcal W$ and $\langle u|Y|u\rangle$ is a positive operator on $\mathcal A'$ with norm at most one and trace at most $R$. The induction hypothesis for $Y'/\bar R$ and these operators bounds $\Tr Y_0$ by $(1+\theta_0)^{2|\mathcal A'|}\bar RB_{\mathcal A'}(R/\bar R)$ and $\|Y_0\|$ by $(1+\theta_0)^{2|\mathcal A'|+1}B_{\mathcal A'}(R)$. It fails with a probability of at most $1+|\mathcal W|$ times one that is exponentially small in the size $N_{j_1}$ of the next group $j_1$, which is negligible if $N_{j_1}/N_{j_0}$ is large. Since $\bar R\min(R/\bar R,b)=\min(R,N_{j_0}b)$ for $b\geq1$, we have $\bar RB_{\mathcal A'}(R/\bar R)+(\bar n_{j_0}+2\epsilon)N_{j_0}B_{\mathcal A'}(R)=B_{\mathcal A}(R)$, as required.

\run{Known and unknown directions} Fix $\varrho$, let $\mathsf M=\langle\pr Z\rangle$ be the mean of $\pr Z$ over Alice's results, and let $\Pi_1$ project on the eigenvectors of $\mathsf M$ with eigenvalues above a large constant $\mu_0$. Put $\Pi_2=\id-\Pi_1$. The trace of $\mathsf M$ is the mean of $|Z|^2$, which is at most $\sigma_\epsilon^2D$ with $\sigma_\epsilon^2=\prod_j(1+\bar n_j+\epsilon)$, because group $j$ has at most $(\bar n_j+\epsilon)N_j$ excitations after any results of the others. The rank $R$ of $\Pi_1$ is therefore at most $\sigma_\epsilon^2D/\mu_0$. Apply Eq.~\eqref{severalbound} to $Y=\Pi_1$ and all groups. The term in $B(R)$ in which $\mathcal B$ contains all groups is at most $\sigma_\epsilon^2D/\mu_0$. The other terms add up to at most $[\prod_j(1+\bar n_j+2\epsilon)-1]D$. Together with the lower bound on $|z_j|^2$ we conclude that $|\Pi_2Z|^2\geq(1-\epsilon')D$ except with an exponentially small probability, where $\epsilon'$ is as small as we like if $\epsilon$ and $\theta_0$ are small and $\mu_0$ is large.

\run{Random tensors} Write $q=q_1+q_2$ with $q_i=\Pi_iq$, and fix $q_1$. Then $q_2$ is uniformly distributed on a sphere of radius $l_2=(1-|q_1|^2)^{1/2}$ in the range of $\Pi_2$, whose dimension $D_2=D-R$ exceeds $D/2$. The number $\Tr\varrho\,\mathcal G_q=\langle g(\langle q|Z\rangle)\rangle$ changes at most by $L\langle|\langle q_2-q_2'|Z\rangle|\rangle\leq L\sqrt{\mu_0}\,|q_2-q_2'|$ if $q_2$ changes to $q_2'$, where $L$ is the Lipschitz constant of $g$, because $\langle|\langle u|Z\rangle|^2\rangle=\langle u|\mathsf M|u\rangle\leq\mu_0|u|^2$ for $u$ in the range of $\Pi_2$. By L\'evy's inequality \cite{ledoux} it falls below its mean over $q_2$ by more than $\delta/2$ with a probability of at most $\exp[-(D_2-1)\delta^2/(4L^2\mu_0)]\leq\mathrm e^{-AN^{n+1}}$. In this mean $\langle q_2|Z\rangle=l_2|\Pi_2Z|\,\xi$, where $\xi$ is the first component of a uniformly random unit vector of $\mathbb C^{D_2}$. Its density $(D_2-1)(1-|\xi|^2)^{D_2-2}/\pi$ differs from that of a complex Gaussian number with variance $1/D_2$ by a total variation of order $1/D_2$. The mean over $q_2$ is therefore the mean of $(g*G_s)(\langle q_1|Z\rangle)$ with $s=l_2^2|\Pi_2Z|^2/D_2$, up to a term of order $1/D_2$. For a large $\mu_0$ the mean $R/D$ of $|q_1|^2$ is small, and $|q_1|^2$ exceeds a small constant only with a probability that is exponentially small in $D$. For all other $q_1$ and a small $\epsilon'$ we have $s\geq\sigma^2$ and thus $g*G_s\geq0$, except for results $Z$ whose probability is exponentially small in $N$. These results only change the mean over $q_2$, which is therefore larger than $-\delta/2$ for large $N$. The probability in Lemma S1 is thus at most $\mathrm e^{-AN^{n+1}}$ with a smaller $A$. \qed

\run{Proof of part (a)} This test has the properties that Appendix~\ref{appcount} of the article requires, with $D=N_1\cdots N_{n+1}$ and the numbers $n$ and $h$ of Proposition S1. By Sec.~\ref{appseveral} the mean value after an announcement tends to a number $\bar G<0$ that does not depend on $\epsilon$ and the ratios $N_{j+1}/N_j$. We choose these such that Lemma S1 holds with $\delta=|\bar G|/16$, which is the statement on hidden states. Blocks with $N^{n+1}$ of order $\log(1/r)$, settings of order $r^{-2h}$, and pairs in total of the same order therefore suffice. Since $P_{\rm a}$ is of order $N^{n+1}r^{2h}$, both numbers can even be smaller by a factor of order $N^n$, so that some power of $\ell$ in Theorem~\ref{thtrade}(b) is unavoidable. \qed

\subsection{States with fewer collective excitations: proof of Theorem~\ref{thtrade}(d) and of part (b)}
\label{generaljets}

Let $1\leq n<n'$ be integers, and let $0<y_1<y<1$. We write the noisy states with up to $n'$ excitations as mixtures of states with at most $n$ collective excitations, so that the stock need only fill spaces of dimension $(N+1)^n$. This works if there are sums $p_0,\dots,p_{n'}$ of squares of real polynomials of degree at most $n$ with
\begin{equation}
 y_1^{2m}=\sum_{j=0}^m\binom mj\,p_j(m-j),\qquad m=0,\dots,n' .
 \label{levelsum}
\end{equation}
We show below that every successful test with blocks of at most $[\ell/(c_n\log\ell)]^{1/n}$ pairs then needs more than $r^{-2n'-2}/\ell^{c_n}$ settings and more than this number of pairs in total. First we solve Eq.~\eqref{levelsum}.

\run{Theorem~\ref{thtrade}(d)} For $n'=n+1$ take $y_1=2^{1/(n+1)}-1$. Then $y>y_1$ is the condition $(1+y)^{n+1}>2$. The numbers $A(0)=1$ and $A(m)=-(-y_1)^m$ for $m=1,\dots,n+1$ have a vanishing difference of order $n+1$, because $\sum_{m\geq1}\binom{n+1}my_1^m=(1+y_1)^{n+1}-1=1$. They are therefore the values of a polynomial $A(m)$ of degree at most $n$, and $p_0=A^2$ solves Eq.~\eqref{levelsum} with $p_j=0$ for $j\geq1$.

\run{Part (b)} First let $n=1$ and $y_1=z_0$. Put $a=1-z_0$, so that $1-an'=-z_0^{n'}$, and take $p_0(x)=(1-ax)^2$, $p_j(x)=a_j(n'-j-x)^2$ for $1\leq j<n'$, and $p_{n'}=0$. For $m=n'$ Eq.~\eqref{levelsum} holds, because $p_j(n'-j)=0$ for $j\geq1$. For $m<n'$ it says that $(n'-m)^2\sum_j\binom mja_j=z_0^{2m}-(1-am)^2$ with $a_0=0$. Now $(n'-m)\sum_j\binom mja_j=\sum_j\binom mjc_j$ with $c_j=(n'-j)a_j-ja_{j-1}$. Since $\binom{n'}jc_j=n'\bigl[\binom{n'-1}ja_j-\binom{n'-1}{j-1}a_{j-1}\bigr]$, the $a_j$ follow from the $c_j$ by summation. In the same way the $c_j$ follow from the coefficients of $\binom mj$ on the right side, which are $0$, $0$, $(z_0^2-1)^2-2a^2$, and $(z_0^2-1)^j$ for $j\geq3$. With $(1-an')^2=z_0^{2n'}$ this gives
\begin{equation}
\begin{gathered}
 a_j=\binom{n'-1}j^{-1}\sum_{k=2}^j\frac{b_k}{n'-k},\\
 n'b_k=\sum_{i=0}^k\binom{n'}i(z_0^2-1)^i-z_0^{2n'}=(-1)^k(k+1)\binom{n'}{k+1}\int_{z_0^2}^1(t-z_0^2)^k\,t^{n'-k-1}\,dt ,
\end{gathered}
 \label{ajmean}
\end{equation}
for $2\leq k<n'$, where the last step is Taylor's formula. For $n'=2$ the sum is empty and $a_1=0$. For $n'\geq3$ the signs of the $b_k$ alternate, beginning with $b_2>0$, and $|b_{k+1}|/(n'-k-1)\leq(1-z_0^2)\,|b_k|/(k+1)$ for $k\leq n'-2$, because $t-z_0^2\leq(1-z_0^2)\,t$. From $n'a=1+(1-a)^{n'}\leq1+\mathrm e^{-n'a}$ we get $n'a<1.4$ and $n'(1-z_0^2)<2n'a<3$. In the first sum the terms $k$ and $k+1$ with an even $k$ thus have a positive sum, a last term with an even $k$ is positive, and all $a_j\geq0$.

For $n>1$ let $m$ count the elements of a set. By Eq.~\eqref{levelsum} $z_0^{2m}$ is the sum of $p_{|I|}(m-|I|)$ over all subsets $I$. In the $n$th power of this sum the terms in which the union of the $n$ subsets is a given set of $j$ elements add up to $P_j(m-j)$ with a sum $P_j$ of squares of polynomials of degree at most $n$. These $P_j$ solve Eq.~\eqref{levelsum} for $y_1=z_0^n$, and $P_0(0)=1$.

\run{A larger number $y$} Put $\delta=y^2-y_1^2$. The sums of squares $\tilde p_i=\sum_{j\leq i}\binom ij\delta^{i-j}p_j$ solve Eq.~\eqref{levelsum} with $y$ in place of $y_1$, and $\tilde p_i(0)\geq\delta^i$, because $p_0(0)=1$. We write $\tilde p_j=\sum_sR_{j,s}^2$ with $R_{j,s}(m)=\sum_{i\leq n}\binom mi(-1)^ic_i^{(j,s)}$.

\run{Hidden phases} An invertible operation of Alice's can be undone in every LHS model and does not change $y$. We may therefore assume that $\rho_{00}=\id/2$, in suitable units. Put $\Delta=2(\rho_{01}\rho_{10}-\rho_{10}\rho_{01})$ and $T=\rho_{11}-2\rho_{10}\rho_{01}>0$. By Eq.~(\ref{ydef}) of the article there is a unit vector $\ket\vartheta$ with $T\ket\vartheta=y^2\Delta\ket\vartheta$ and $\langle\vartheta|\Delta|\vartheta\rangle>0$. Let $\ket0$ and $\ket1$ now be the eigenvectors of the traceless operator $\Delta$ on Alice's qubit with the eigenvalues $\Delta_0>0$ and $-\Delta_0$. Since the off-diagonal elements of $\Delta$ vanish, $\rho_{01}$ has two equal diagonal elements in this basis, and $\Delta_0=2(|x_0|^2-|x_0'|^2)$ with $x_0=\langle0|\rho_{01}|1\rangle$ and $x_0'=\langle1|\rho_{01}|0\rangle$. Hence $z=x_0'/x_0$ has $|z|<1$, and up to a factor $\langle\vartheta|=\langle0|+\mu\,\langle1|$ with $|\mu|<1$. Let $\ket\varphi=(\ket0+\mathrm e^{\mathrm i\varphi}\ket1)/\sqrt2$, let $\varphi$ have the density $(1-|z|^2)/(2\pi|1-z\,\mathrm e^{-2\mathrm i\varphi}|^2)$, and let $\langle\cdot\rangle$ be the mean over $\varphi$. Put
\begin{equation}
 g(\varphi)=\frac{2\,\langle\vartheta|\rho_{01}|\varphi\rangle}{\langle\vartheta|\varphi\rangle},\qquad\ket\Delta=\frac{\Delta\ket\vartheta}{\langle\vartheta|\Delta|\vartheta\rangle^{1/2}},\qquad
 \eta(\varphi)^*=\frac{g(\varphi)\,\langle\varphi|\vartheta\rangle-2\,\langle\varphi|\rho_{01}|\vartheta\rangle}{\langle\vartheta|\Delta|\vartheta\rangle^{1/2}} .
\end{equation}
Then
\begin{equation}
\begin{gathered}
 \langle\pr\varphi\rangle=\rho_{00},\qquad\langle g\,\pr\varphi\rangle=\rho_{01},\qquad
 \langle|g|^2\,\pr\varphi\rangle=\rho_{11}+(1-y^2)\,\pr\Delta-V,\\
 \langle\eta\,\bra\varphi\rangle=0,\qquad\langle\eta\,g\,\bra\varphi\rangle=\bra\Delta,\qquad\langle|\eta|^2\rangle=1
\end{gathered}
 \label{phasemap}
\end{equation}
with the positive operator
\begin{equation}
 V=\frac{\det T}{y^2\,\langle\vartheta|\Delta|\vartheta\rangle}\,\pr{\vartheta^\perp},\qquad\langle\vartheta^\perp|\vartheta\rangle=0,\qquad\langle\vartheta^\perp|\vartheta^\perp\rangle=1 .
 \label{phasenoise}
\end{equation}
To prove this let $u=\mathrm e^{\mathrm i\varphi}$. The mean of $u^j$ is $z^{j/2}$ for even $j\geq0$ and zero for odd $j$. The mean of a power series in $u$ is thus the average of its values at $u=\pm\sqrt z$. This gives the first relation. The difference $g'$ of $g/2$ and the diagonal element of $\rho_{01}$ is $x_0(u+\mu z)/(1+\mu u)$, which is $x_0u$ at these two points. Hence $\langle g'\rangle=0$ and $\langle g'u\rangle=x_0z=x_0'$. From $(1+\mu u)\,u^{-1}g'=x_0(1+\mu z\,u^{-1})$ we get $\langle g'u^{-1}\rangle=x_0$. This is the second relation. Since $g\,\langle\vartheta|\varphi\rangle=2\langle\vartheta|\rho_{01}|\varphi\rangle$, it implies $\bra\vartheta\langle|g|^2\pr\varphi\rangle=2\bra\vartheta\rho_{01}\rho_{10}$. The relations for $\eta$ follow by multiplying out. Now define $V$ by the third relation. Then $V\ket\vartheta=0$, because $(\rho_{11}-2\rho_{01}\rho_{10})\ket\vartheta=(T-\Delta)\ket\vartheta=-(1-y^2)\Delta\ket\vartheta$. All states $\ket\varphi$ have equal weights on $\ket0$ and $\ket1$, so that $\Tr\Delta\,\langle|g|^2\pr\varphi\rangle=0$. With $2\Tr\Delta\,\rho_{10}\rho_{01}=-\Delta_0^2$ and $\langle\Delta|\Delta|\Delta\rangle=\Delta_0^2$ this gives $\Tr\Delta V=\Tr\Delta T-y^2\Delta_0^2$. Since $\langle\vartheta^\perp|\Delta|\vartheta^\perp\rangle=-\langle\vartheta|\Delta|\vartheta\rangle$ and $T-y^2\Delta$ is a multiple of $\pr{\vartheta^\perp}$, the right side is $-(\det T)/y^2$, which proves Eq.~\eqref{phasenoise}.

\run{Notation} In this section $\cD$ stands for $\mathcal N^{\otimes N}$, where $\mathcal N$ is the linear map with $\mathcal N(\ket k\!\langle l|)=\rho_{kl}$. Up to a complex conjugation of Bob's vectors we have to supply the operators $\pi_j\cD(Q_j)$. The tools of Appendix~\ref{appsmall} of the article are available with a larger constant $R$. The frame consists, with probability one half each, of a random basis state and of a state $\ket\varphi$. It yields all operators with bounded functions, because for $|z|<1$ the means of $\mathrm e^{\pm\mathrm i\varphi}\pr\varphi$ span the off-diagonal ones. Equation~(\ref{floor}) of the article holds because $\rho$ has full rank, so that $\mathcal N(X)-\langle1|X|1\rangle\,\rho_{00}/R$ is completely positive for a large $R$. For several qubits $\ket\varphi$ is a product of such states with independent phases $\varphi_i$.

\run{Collective excitations} Let $q$ be a vector of $N$ qubits whose components $q_{\mathbf s}$ vanish for strings with more than $n'$ ones. A string stands for the set of its ones. For disjoint sets $I$, $L$ put $J=I\cup L$ and
\begin{equation}
 q_J(\varphi)=\sum_{\mathbf s\supseteq J}q_{\mathbf s}\prod_{i\in\mathbf s\setminus J}g(\varphi_i)^*,\qquad
 \ket{\Psi^{(s)}_{IL}}=\sum_G(-1)^{|G|}c^{(|I|,s)}_{|G|}\,q_{J\cup G}\prod_{i\in G}\eta(\varphi_i)\,\ket\Delta_G\ket\varphi_{\setminus G} ,
 \label{collective}
\end{equation}
where $G$ runs over the sets of at most $n$ qubits outside $J$, and $\ket\varphi_{\setminus G}$ belongs to the qubits outside $J\cup G$. Then
\begin{equation}
 \cD(\pr q)=\sum_{I\cap L=\emptyset}\pr\Delta_I\otimes V_L\otimes\sum_s\bigl\langle\pr{\Psi^{(s)}_{IL}}\bigr\rangle .
 \label{jets}
\end{equation}
To see this, write $\rho_{kl}$ on every qubit by the first three relations in Eq.~\eqref{phasemap} and expand the product. The terms in which $-(1-y^2)\pr\Delta$ is taken on a set $I$ and $V$ on a set $L$ add up to $(y^2-1)^{|I|}\Xi_{IL}$ with $\Xi_{IL}=\pr\Delta_I\otimes V_L\otimes\langle|q_J|^2\pr\varphi\rangle$. In $\pr{\Psi^{(s)}_{IL}}$ the term with the sets $G$ and $G'$ gives $(-1)^{|G|+|G'|}c^{(|I|,s)}_{|G|}c^{(|I|,s)}_{|G'|}\Xi_{I\cup G\cup G',L}$ by the last three relations. Let $P^{(j)}_u$ be the sum of the products $(-1)^{|G|+|G'|}c^{(j,s)}_{|G|}c^{(j,s)}_{|G'|}$ over $s$ and over all pairs of sets whose union is a given set of $u$ elements. Equation~\eqref{jets} then holds if $\sum_j\binom mjP^{(j)}_{m-j}=(y^2-1)^m$ for $m\leq n'$, because $\Xi_{IL}=0$ if $|I|+|L|>n'$. Since $\sum_u\binom muP^{(j)}_u=\tilde p_j(m)$, multiplying this condition by $\binom{m'}m$ and summing over $m$ turns it into Eq.~\eqref{levelsum} for $m'$ in place of $m$ and $y$ in place of $y_1$, which we have shown.

If $q$ has at most $l$ ones, the terms with $|I|+|L|=l$ have $\Psi^{(s)}_{IL}=c^{(|I|,s)}_0\,q_J\ket\varphi$, and $\sum_s(c^{(j,s)}_0)^2=\tilde p_j(0)\geq\delta^j$. The operator $\delta\pr\Delta+V$ is positive definite, because $\langle\vartheta|\Delta\rangle>0$ and $\delta>0$. Hence some $f_0>0$ obeys
\begin{equation}
 \sum_{I\cup L=J}\tilde p_{|I|}(0)\,\pr\Delta_I\otimes V_L\geq(\delta\pr\Delta+V)^{\otimes J}\geq f_0\,\rho_{00}^{\otimes J}\quad\text{for all }|J|\leq n' .
 \label{jetfloor}
\end{equation}
Every $\Psi^{(s)}_{IL}$ is a combination of the vectors $\ket\Delta_G\ket\varphi_{\setminus G}$ with $|G|\leq n$. It therefore lies in the space $\mathcal L_{IL}(\varphi)$ with the orthonormal basis of the vectors in which at most $n$ factors of $\ket\varphi$ are replaced by the orthogonal states $(\ket0-\mathrm e^{\mathrm i\varphi_i}\ket1)/\sqrt2$. Its dimension $d_{\mathcal L}$ is at most $(N+1)^n$.

\run{Caps} We use the levels of Appendix~\ref{appsmall} of the article with $n'$ in place of $n$ and with $\chi_{l+1}=f_0\theta_l/(40B)$ instead of $\theta_l/(70BR^l)$. Let the outcome $Q=\pr q$ have the level $l\in\{1,\dots,n'\}$, and put $q_l=\Pi_lq$. Then $\cD(Q)=\cD(\pr{q_l})+\cD(X)$, where $|\phi_X|\leq4B\chi_{l+1}+4\chi_{l+1}^2\leq f_0\theta_l/8$ as there. Apply Eq.~\eqref{jets} to $q_l$. In the terms with $|I|+|L|=l$ the number $q_J$ is a component of $q_l$. By Eq.~\eqref{jetfloor} they add up to at least $f_0\,p_l(q)\,\tau$. We split off half of this. For the terms with $|I|+|L|<l$ and $\Psi^{(s)}_{IL}\neq0$ let $\hat\Psi$ be the normalized $\Psi^{(s)}_{IL}$. The states in the cap of weight $\varepsilon^{d_{\mathcal L}-1}$ around $\hat\Psi$ in $\mathcal L_{IL}(\varphi)$ have the mean $(1-\varepsilon)\pr{\hat\Psi}+\varepsilon\Pi_{\mathcal L}/d_{\mathcal L}$, so that
\begin{equation}
 \pr{\Psi^{(s)}_{IL}}=\frac{\langle\Psi^{(s)}_{IL}|\Psi^{(s)}_{IL}\rangle}{1-\varepsilon}\Bigl[\bigl\langle\lambda\bigr\rangle_{\rm cap}-\frac\varepsilon{d_{\mathcal L}}\Pi_{\mathcal L}\Bigr] .
\end{equation}
The outcome receives (i) the operators $\pr\Delta_I\otimes V_L\otimes\lambda$ with $\lambda$ in these caps, (ii) for every $J$ with $|J|=l$ the product of $\rho_{00}^{\otimes(N-l)}$ and the difference of the left side of Eq.~\eqref{jetfloor} and $\frac12f_0\rho_{00}^{\otimes J}$, with the weight $|q_J|^2$, and (iii) the states $\Lambda_\gamma$ of the frame with the density $\frac12f_0p_l(q)-\phi_Y$. Here $\cD(Y)=P'-\cD(X)$, where $P'$ is the sum of the subtracted terms with $\Pi_{\mathcal L}$, which the caps supply in excess. To bound these terms, expand $\langle\Psi^{(s)}_{IL}|\Psi^{(s)}_{IL}\rangle\,\Pi_{\mathcal L}$ into products of operators on single qubits. There are at most a power of $N$ products, all bounded, and in each of them all but at most $2n'+n$ qubits have the factor $\pr\varphi$ with the mean $\rho_{00}=\mathcal N(\pr0)$. Since $\mathcal N$ is invertible, the mean of a product is $\cD$ of a bounded operator with the factor $\pr0$ for all these qubits, for which the sum in Eq.~(\ref{frame}) of the article is bounded. The map $\mathcal N$ is invertible because $\Tr\Delta X$ vanishes for $X=\rho_{00}$, $\rho_{01}$, and $\rho_{10}$, which are linearly independent, but not for $X=\rho_{11}$, where it is at most $-(1-y^2)\Delta_0^2$. Hence the subtracted terms contribute at most $N^{\beta_0}\varepsilon$ to $|\phi_Y|$. Here and below $\beta_0,\dots,\beta_3$ are constants that depend only on $n$, $n'$, and the source. With $\varepsilon=f_0N^{-\beta_0}\min_l\theta_l/8$, the same inverse power of $N$ for all outcomes, the density in (iii) is at least $f_0p_l(q)/4$.

\run{Stock} In every setting the outcomes of the levels $1,\dots,n'$ have a total weight of at most $w=N^{\beta_2}r^2$. One stock is enough for these outcomes of all settings. It contains, for every pair of sets with $|I|+|L|<n'$, the operators (i) with random phases and uniform $\lambda$ in $\mathcal L_{IL}(\varphi)$ with the density $wN^{\beta_1}\varepsilon^{1-d_{\mathcal L}}$. It also contains the operators (ii) and the frame, each with the weight $w$. There are at most $(2N+1)^{n'-1}$ such pairs of sets, and the total operator of this stock has a frame function of at most $r^2N^{\beta_3}\varepsilon^{-(N+1)^n}=r^2\exp[O(N^n\log N)]$. The stock is negligible if $N^n\log(N+1)\leq c\log(1/r)$ with a small constant $c$. The levels above $n'$, the level zero, and the bound for few blocks are treated as in Appendix~\ref{appsmall} of the article, with $n'$ in place of $n$ and with this stock in place of the one of Eq.~(\ref{poolweight}) of the article. For the bound on the total number of pairs Alice's invertible operation is undone, which restores the actual $\rho_{00}$. Equations~(\ref{ignoredbound}) and (\ref{ignoredweight}) of the article then hold with other constants. This proves Theorem~\ref{thtrade}(d) and part (b). \qed

\section{Tests with two outcomes and Bell nonlocality}
\label{bellsection}

\subsection{Two-outcome steering tests}

Theorem~\ref{thpairs} of the article does not require measurements with many outcomes. Let Bob's filter $R$ succeed with the probability $p$ and leave two $d$-level systems with the overlap $f>1/d$ with a maximally entangled state, as in Proposition~\ref{prmore} of the article, and put $R_N=R^{\otimes N}$ and $D=d^N$. For a random unit vector $\ket t$ in $\mathbb C^D$ put $\ket{\tilde t}=R_N^\dagger\ket{t^*}$ and $\varpi_t=\langle\tilde t|\tilde t\rangle\leq1$, which is positive for almost all $\ket t$. Bob measures whether his block is in the state $\ket{\tilde t}/\sqrt{\varpi_t}$. For the operator $\sigma_{+|t}$ that the answer yes prepares on Alice's side define
\begin{equation}
 \mathcal S_0=D\int\varpi_t\Tr\sigma_{+|t}\,dt,\qquad
 \mathcal S_1=D\int\varpi_t\Tr(\pr t\,\sigma_{+|t})\,dt .
 \label{binaryscores}
\end{equation}
The factors $\varpi_t$ cancel the normalization of the projector, and $D\int\pr{t^*}\,dt=\id$ and $D\int\pr t\otimes\pr{t^*}\,dt=(\id+D\pr{\Phi_D})/(D+1)$ give the values in Eq.~(\ref{scores}) of the article. Each $t$ is a separate setting, so that an LHS model may choose its answer for every $t$ separately. For $\zeta\geq0$, a hidden state $\psi$, and $z_t=|\langle\psi|t\rangle|^2$,
\begin{equation}
 \mathcal S_1-\zeta \mathcal S_0\leq D\int\varpi_t(z_t-\zeta)_+\,dt\leq D\int(z_t-\zeta)_+\,dt=(1-\zeta)_+^D .
 \label{binarypenalty}
\end{equation}
This is the bound in Eq.~(\ref{penalty}) of the article, so that Proposition~\ref{prmore} of the article and, for the space of all states, Eq.~\eqref{lowsharper} also hold for projective measurements with two outcomes. A related test appears in Ref.~\cite{lossbin}.

\subsection{Bell nonlocality}
\label{bellsec}

In a Bell test Alice's answers are arbitrary as well. We allow for filters on both sides. Let $R_A$ and $R_B$ be operations of Alice and Bob that undo these filters and leave the overlap $f$ with $\ket{\Phi_d}=d^{-1/2}\sum_i\ket{ii}$. Let $P$ be the probability that both succeed, $P_A$ the probability that Alice's succeeds, and $P_B$ the probability that Bob's succeeds. Then $p=P/P_A$ is the probability that Bob succeeds when Alice does, and $p'=P/P_B$ is the reverse.

We combine the random signs of Ref.~\cite{brsw} with the two noise exponents of Ref.~\cite{zwc}. Alice and Bob receive strings $u,x\in\{-1,1\}^D$ with $D=d^N$ and answer yes or no. Let $p_{\rm c}$ be the probability of two yes answers if $u$ is uniform and $x_i=u_iz_i$ with independent signs $z_i$ of mean $\theta=\sqrt{\theta_A\theta_B}$, where $0<\theta_A,\theta_B\leq1$. Let $p_{\rm i}$ be the same for independent uniform strings, and let $p_A$ and $p_B$ be the probabilities of a yes for uniform strings. Every local model obeys
\begin{equation}
 p_{\rm c}\leq p_{\rm i}^{\alpha+\beta-1}\,p_A^{1-\beta}\,p_B^{1-\alpha}
 \label{bell}
\end{equation}
with $\alpha=1/(1+\theta_A)$ and $\beta=1/(1+\theta_B)$. For deterministic answers $p_{\rm i}=p_Ap_B$, and Eq.~\eqref{bell} becomes the Bonami-Beckner inequality $p_{\rm c}\leq p_A^\alpha p_B^\beta$ \cite{bonami,beckner}. The right side of Eq.~\eqref{bell} is concave, because its exponents are nonnegative and sum to one. This covers mixtures, and a tangent plane yields a linear Bell inequality.

In the quantum strategy put $\ket{s_u}=D^{-1/2}\sum_iu_i\ket i$. The yes answers correspond to the operators $(R_A^{\otimes N})^\dagger\pr{s_u}R_A^{\otimes N}$ for Alice and $(R_B^{\otimes N})^\dagger\pr{s_x}R_B^{\otimes N}$ for Bob. One finds
\begin{equation}
 p_{\rm i}=\frac{P^N}{D^2},\qquad p_A=\frac{P_A^N}D,\qquad p_B=\frac{P_B^N}D,\qquad
 p_{\rm c}\geq\frac{P^N}{D^2}\,[1-\theta^2+\theta^2(df)^N].
 \label{bellquantum}
\end{equation}
The last relation uses that the average of $\pr{s_x}$ for given $u$ is $\theta^2\pr{s_u}+(1-\theta^2)\id/D$, and that the average of $\pr{s_u}\otimes\pr{s_u}$ is at least $\pr{\Phi_D}/D$. Take $\theta_A=1/[N\log(d/p')]$, $\theta_B=1/[N\log(d/p)]$, and the tangent plane at these values of $p_{\rm i}$, $p_A$, and $p_B$, where it agrees with the right side of Eq.~\eqref{bell}. For $N\geq2$ the ratio of the quantum value $p_{\rm c}$ to this right side is at least
\begin{equation}
 \frac{(df)^N}{\mathrm e^2N^2\log(d/p)\log(d/p')} .
 \label{bellratio}
\end{equation}
Measurements with two outcomes are mixtures of projective ones, so that projective measurements suffice.

Let $\nbell$ be the smallest number of pairs that violate a Bell inequality. Suppose that only Bob's qubits are filtered and that the source is an entangled two-qubit state that is not exempt. Alice and Bob can use filters that lead to $f=(1+\Cs)/2$. Alice's filter does not depend on $r$, so that $p'$ stays above a positive constant, while $p$ is at least of order $r^2$. The Bell inequality is violated if the number in Eq.~\eqref{bellratio} exceeds one, which happens as soon as $N\log(1+\Cs)$ exceeds $\log\log(1/r)$ by a term of order $\log N$. Hence $\nbell$ obeys the upper bound in Eq.~(\ref{law}) of the article, even for two outcomes. The lower bound holds because every LHS model is a local model, so that $\nbell\geq\nba$. This proves
\begin{equation}
 \lim_{r\to0}\frac{\nbell}{\log_2\log(1/r)}=\frac1E .
 \label{belllaw}
\end{equation}
The same holds behind erasure with the survival probability $\eta$ in place of $r$. For the same reason as the lower bound, Theorems~\ref{thsettings} and \ref{thtotal} and parts (b) and (d) of Theorem~\ref{thtrade} of the article also hold for Bell tests.

\section{A qubit of Bob and a larger system of Alice}
\label{qubitsection}

Bob may hold a qubit while Alice's system has more levels. Such a pair can be entangled without being distillable \cite{phor}, and its overlap with maximally entangled states is then of no use. We replace the overlap by a number $\Upsilon$ that exceeds one for all entangled pairs of this kind.

\subsection{Products of positive maps}

Let $\|Y\|$ be the largest singular value of $Y$, and let $\|Y\|_2=(\Tr Y^\dagger Y)^{1/2}$.

\begin{statement}{Lemma S2 (Products of positive maps)}
Let $\mathcal M_1,\dots,\mathcal M_k$ be positive linear maps from the operators on a qubit to the operators on finite-dimensional spaces, with $\mathcal M_i(\id)=\id$. Then $\|(\mathcal M_1\otimes\cdots\otimes\mathcal M_k)(Y)\|\leq\|Y\|_2$ for all operators $Y$ on $k$ qubits.
\end{statement}

\run{Proof} For $k=0$ there is nothing to show. Assume the bound for $\mathcal M'=\mathcal M_2\otimes\cdots\otimes\mathcal M_k$, and let $x$ and $y$ be unit vectors. With an orthonormal basis $\ket{b_0},\ket{b_1}$ of the first qubit write $e_{ij}=\ket{b_i}\!\langle b_j|$, $Y=\sum_{ij}e_{ij}\otimes Y_{ij}$, and $Z_{ij}=\mathcal M'(Y_{ij})$. In every basis $\sum_{ij}\|Z_{ij}\|^2\leq\sum_{ij}\|Y_{ij}\|_2^2=\|Y\|_2^2$. It is therefore enough to find, for the given $x$ and $y$, one basis with
\begin{equation}
 \Bigl|\sum_{ij}\langle x|\mathcal M_1(e_{ij})\otimes Z_{ij}|y\rangle\Bigr|^2\leq\sum_{ij}\|Z_{ij}\|^2 .
 \label{goodbasis}
\end{equation}
Let $\mathbf m$ be the Bloch vector of $\ket{b_0}$, and put $P_0=\mathcal M_1(e_{00})$, $P_1=\mathcal M_1(e_{11})=\id-P_0$, and $B=\mathcal M_1(e_{01})$. The map $\mathcal M_1$ is positive on the projectors onto $(\ket{b_0}+\mathrm e^{\mathrm i\phi}\ket{b_1})/\sqrt2$. Hence $|\langle u|B|u\rangle|\leq1/2$ for all unit vectors $u$, and by Ando's theorem \cite{ando} there are Hermitian operators $R$ with
\begin{equation}
 \begin{pmatrix}\frac12\id+R&B\\B^\dagger&\frac12\id-R\end{pmatrix}\geq0 .
 \label{andoblock}
\end{equation}
They form a compact convex set $\mathcal R(\mathbf m)$, and $\mathcal R(-\mathbf m)=-\mathcal R(\mathbf m)$. The numbers $\langle x|R\otimes\id|x\rangle$ with $R\in\mathcal R(\mathbf m)$ thus fill a closed interval $J(\mathbf m)$. The number $\langle x|(P_0-P_1)\otimes\id|x\rangle$ is linear in $\mathbf m$ and vanishes on a great circle. Some $\mathbf m$ on this circle has $0\in J(\mathbf m)$. Otherwise the circle would consist of the points at which $J$ is positive and the points at which it is negative. Both sets are open, because Eq.~\eqref{andoblock} is a closed condition on bounded operators, and $\mathbf m\to-\mathbf m$ exchanges them. This contradicts the connectedness of the circle. For this $\mathbf m$ and a suitable $R$ the operators $P_0$, $P_1$, and $\frac12\id\pm R$ all have the expectation value $1/2$ in $x$. Let $\alpha$ and $\beta$ be the expectation values of $P_0$ and $\frac12\id+R$ in $y$. By positivity the terms with $ij=00$, $11$, $10$, and $01$ in Eq.~\eqref{goodbasis} are at most $\|Z_{ij}\|$ times $\sqrt{\alpha/2}$, $\sqrt{(1-\alpha)/2}$, $\sqrt{\beta/2}$, and $\sqrt{(1-\beta)/2}$. The squares of these four numbers add up to one, and the Cauchy--Schwarz inequality gives Eq.~\eqref{goodbasis}. \qed

\subsection{The number \texorpdfstring{$\Upsilon$}{Upsilon}}

Let $\chi$ be a state of Alice's system and a qubit of Bob, with reduced state $\chi_A$. We call sums of products of positive operators separable. Let $\Upsilon(\chi)$ be the least number for which $\Upsilon\chi_A\otimes\id-\chi$ is separable. By the duality of convex cones
\begin{equation}
 \Upsilon(\chi)=\max_W\frac{\Tr(W\chi)}{\Tr[W(\chi_A\otimes\id)]},
 \label{gammadual}
\end{equation}
where $W\neq0$ runs through the Hermitian operators that are nonnegative on product vectors, and Alice's space is restricted to the support of $\chi_A$. This number is larger than one if and only if $\chi$ is entangled, because $\chi_A\otimes\id-\chi$ arises from $\chi$ if every operator $X$ on Bob's qubit is replaced by $\Tr(X)\id-X=\sigma_yX^{\mathsf T}\sigma_y$. This operation maps separable operators to separable ones and is its own inverse. For two qubits the choice of the projector on a maximally entangled state for $W$ shows that $\Upsilon\geq2f$. Invertible filters of Alice do not change $\Upsilon$.

Write $W=W_0\otimes\id+\sum_iW_i\otimes\sigma_i$. Then $W_0\geq0$. A small admixture of $\id$ makes $W_0$ invertible. It changes the ratio in Eq.~\eqref{gammadual} arbitrarily little and thus does not affect strict inequalities for $\Upsilon$. Alice is trusted, so that we may apply the filter $\sqrt{W_0}$ on her side. For the filtered state, again called $\chi$, the operator $W_0^{-1/2}WW_0^{-1/2}$ takes the place of $W$. After this step $W_0=\id$, and the ratio is $\Tr(G\chi)$ with $G=W/2=\frac12(\id+\sum_iW_i\otimes\sigma_i)$. Since $W$ is nonnegative on product vectors, $\|\sum_im_iW_i\|\leq1$ for all unit vectors $\mathbf m$. The linear map $\mathcal M$ with $\mathcal M(\id)=\id$ and $\mathcal M(\sigma_i)=W_i$ is therefore positive. Each of the four terms of $G$ has at most the norm $1/2$, so that $\|G\|\leq2$ and hence $\Upsilon\leq2$.

\subsection{A test for enough pairs}
\label{gammatest}

\begin{statement}{Proposition S2 (Enough pairs)}
Suppose that a filter of Bob's, applied to one pair, leaves an entangled state $\chi$ of Alice's system and a qubit. Suppose also that for some $p>0$ and every invertible filter of Alice's it succeeds with a probability of at least $p$ for the pairs that pass her filter. Then Bob can steer Alice with $N$ pairs if
\begin{equation}
 \Upsilon^N>1+N\log(2\Upsilon/p),\qquad\Upsilon=\Upsilon(\chi).
 \label{gammamore}
\end{equation}
If Bob undoes $F$, then $\chi=\rho$, and $p=r^2$ is possible.
\end{statement}

\run{Proof} The inequality is strict. It therefore also holds with a number slightly below $\Upsilon(\chi)$ that Eq.~\eqref{gammadual} yields for some $W$ with an invertible $W_0$. From now on $\Upsilon$ is this number, $\mathcal M$ is the map that belongs to this $W$, and $p$ is the probability of Bob's success for the pairs that have passed the filter $\sqrt{W_0}$ of Alice's. Put $D=2^N$ and $\mathcal W=\mathcal M^{\otimes N}$. Bob applies his filter to $N$ systems, measures the $N$ qubits in a random orthonormal basis $\{\ket{t_j}\}$, and announces $j$ or a failure. If he announces $j$, Alice evaluates $\mathcal W(\pr{t_j})$ on her $N$ systems. Let $\mathcal S_0$ be the probability of an announcement and $\mathcal S_1$ the mean of $\sum_j\Tr[\mathcal W(\pr{t_j})\sigma_j]$, where $\sigma_j$ is the operator that result $j$ prepares on Alice's side. The average of $\sum_j\pr{t_j}\otimes\pr{t_j}$ is $(\id+V^{\otimes N})/(D+1)$ with the swap $V$ of two qubits. For one qubit $V=\frac12(\id+\sum_i\sigma_i\otimes\sigma_i)$, and $\mathcal M$ on the first factor turns it into $G$. Hence
\begin{equation}
 \mathcal S_0=p^N,\qquad \mathcal S_1=p^N\,\frac{1+\Upsilon^N}{D+1},
 \label{gammascores}
\end{equation}
which is Eq.~(\ref{scores}) of the article with $\Upsilon$ in place of $2f$.

In an LHS model let $\varrho$ be a hidden state of Alice's $N$ systems. Define the operator $\Omega$ on $N$ qubits by $\Tr(Y\Omega)=\Tr[\mathcal W(Y)\varrho]$ for all $Y$. It is Hermitian, has unit trace, and obeys $\|\Omega\|_2\leq1$ by Lemma~S2. It need not be positive. An announcement of $j$ contributes $x_j=\langle t_j|\Omega|t_j\rangle$ to $\mathcal S_1$. For a random unit vector $t$ and $x=\langle t|\Omega|t\rangle$ we have
\begin{equation}
 \langle x^k\rangle=\frac{\sum_\varsigma\Tr(\varsigma\,\Omega^{\otimes k})}{D(D+1)\cdots(D+k-1)}\leq\frac{k!}{D^k},\quad k=1,2,\dots
 \label{moments2}
\end{equation}
The sum runs over the $k!$ permutations $\varsigma$ of the factors, and each term is a product of traces $\Tr\Omega^l$, whose moduli are at most one. Therefore $\langle\mathrm e^{sx}\rangle\leq(1-s/D)^{-1}$ for $0\leq s<D$. Since $a_+\leq\mathrm e^{sa-1}/s$ for all real $a$, the choice $s=(1-\varepsilon)D$ with $0<\varepsilon<1$ yields for every $\zeta\geq0$
\begin{equation}
 \mathcal S_1-\zeta \mathcal S_0\leq D\,\langle(x-\zeta)_+\rangle\leq\frac{\mathrm e^{-1-(1-\varepsilon)D\zeta}}{\varepsilon(1-\varepsilon)} .
 \label{gammapenalty}
\end{equation}
Let $\xi>1$ solve $\xi-\log\xi=1+N\log(2/p)$. Then $\xi>2$. We take $\varepsilon=1/\xi$ and $(1-\varepsilon)D\zeta=\log(\xi D/p^N)-1$, which is positive. Inserting Eq.~\eqref{gammascores} shows that an LHS model requires
\begin{equation}
 \frac{D(1+\Upsilon^N)}{D+1}\leq\frac{\log(\xi D/p^N)}{1-\varepsilon}=\xi .
 \label{gammarequires}
\end{equation}
The left side is at least $\Upsilon^N$, because $\Upsilon^N\leq D$. Since $x-\log x$ increases for $x\geq1$, an LHS model thus requires $\Upsilon^N-N\log\Upsilon\leq1+N\log(2/p)$. Equation~\eqref{gammamore} excludes it. By continuity finitely many bases suffice.

If Bob undoes $F$ behind an invertible filter $A$ of Alice's, then $p=r^2\Tr[(A^\dagger A\otimes\id)\rho]/\Tr[(A^\dagger A\otimes F^2)\rho]\geq r^2$. Equation~\eqref{gammamore} with $p=r^2$ and $\Upsilon=\Upsilon(\rho)$ therefore suffices for every entangled source if Bob holds a qubit. \qed

\subsection{Filtered qubits and distillable sources}
\label{gammasection}

\begin{statement}{Proposition S3 (Bob holds a qubit)}
Let Bob hold a qubit and Alice a system of any finite dimension. For every entangled source $\rho$ either Bob can steer Alice with one pair behind every invertible filter, or
\begin{equation}
 \frac1{E\log2}\leq\liminf_{r\to0}\frac{\nba}{\log\log(1/r)}\leq\limsup_{r\to0}\frac{\nba}{\log\log(1/r)}\leq\frac1{\log\Upsilon_*} .
 \label{gammalaw}
\end{equation}
Here $E\leq1$ is the zero-error entanglement cost of $\rho$, and $\Upsilon_*$ is the least upper bound of $\Upsilon$ for the states that invertible filters of Bob's make from $\rho$. In the second case Bob also needs at least $c/r^2$ settings, however many pairs he measures jointly, where $c>0$ depends only on $\rho$. The second case occurs if $\rho$ contains white noise on Bob's side or has a positive partial transpose.
\end{statement}

For two qubits invertible filters lead in the second case to the state $\rho_*$ with $\Upsilon\geq2f=1+\Cs=2^E$, so that both bounds agree and give Theorem~\ref{thpairs} of the article.

\run{Proof} The upper bound is Proposition~S2: Bob undoes $F$ and applies a further filter that does not depend on $r$, which changes $p=r^2$ only by a constant factor. With white noise the lower bound is Eq.~(\ref{generallaw}) of the article. We prove it without this assumption by extending the argument for sources of rank three in Appendix~\ref{apprank} of the article.

\run{Product vectors in the kernel} Restrict Alice's space to the support of $\rho_A$, and let $d$ be its dimension. Suppose that $\rho$ has a null vector $\ket v\ket{b_0}$. Let $\ket{b_1}$ be orthogonal to $\ket{b_0}$, and write $\rho_{kl}=\langle b_k|\rho|b_l\rangle$. Then $\rho_{00}\ket v=\rho_{10}\ket v=0$, and $\beta=\langle v|\rho_{11}|v\rangle$ is positive because $\rho_A$ is invertible. If $\rho_{01}\ket v\neq0$, this vector is orthogonal to $\ket v$, and Alice projects on the span of both. The two qubits that are left have the null vector $\ket v\ket{b_0}$. In the basis $\ket{b_k}$ their partial transpose has the expectation value zero in this vector without annihilating it, so that it is not positive. They are thus entangled, and Bob can steer with one pair behind every invertible filter (Theorem~\ref{thpairs}). If $\rho_{01}\ket v=0$, then
\begin{equation}
 \rho=\frac{\rho_{11}\pr v\rho_{11}}\beta\otimes\pr{b_1}+\rho_1
 \label{splitnull}
\end{equation}
with a positive operator $\rho_1$ that annihilates $\ket v\ket b$ for all $\ket b$. Alice's filter $\id-\rho_{11}\pr v/\beta$, divided by its norm, removes the first term and leaves $\rho_1$ up to a factor. Since the first term is a product, $\rho$ and $\rho_1$ lead to the same $\nba$ behind every filter and have the same cost $E$: Copies of $\rho$ are mixtures of copies of $\rho_1$ and of separable systems, and the filter turns them into copies of $\rho_1$. We continue with $\rho_1$, for which Alice's space is smaller. In the end one pair suffices behind every invertible filter, or the kernel contains no product vector. The former is impossible if $\rho$ contains white noise and thus has full rank, or if $\rho$ has a positive partial transpose, which no filter of Alice's changes.

\run{Conjugate product vectors} Now let the kernel contain no product vector. Let $\ket0$, $\ket1$ be the basis of the filter, let $\ket{b(z)}=z\ket0+\ket1$ for complex $z$, and let $\mathcal K(z)$ consist of all $\ket v$ for which $\ket v\ket{b(z)}$ lies in the range of $\rho$. We show that the vectors $\ket v\ket{b(z^*)}$ with $\ket v\in\mathcal K(z)$ span the whole space. With a basis of the kernel, $\mathcal K(z)$ is the null space of a matrix $P(z)=zA_0+A_1$. Its rows are linearly independent for every $z$, and so are those of $A_0$, because otherwise the kernel would contain a product vector. Suppose that two row vectors obey $(z^*a_0+a_1)\ket v=0$ for all $z$ and all $\ket v\in\mathcal K(z)$. Since the rank of $P(z)$ is constant, $\mathcal K(z)$ locally has a basis that is holomorphic in $z$, and the derivative with respect to $z^*$ gives $a_0\ket v=0$ and hence $a_1\ket v=0$. Therefore $a_0=u(z)P(z)$ with a unique row vector $u(z)$, which is an entire function. It vanishes for $|z|\to\infty$, because the rows of $A_0$ are independent. By Liouville's theorem $u=0$. Hence $a_0=0$, and likewise $a_1=0$.

\run{Hidden states} Finitely many of these product vectors thus form a separable state $\sigma_{\rm s}$ in the range of $\rho$ whose partial transpose $\sigma_{\rm s}^{\mathsf T_B}$ on Bob's side is positive definite. With small $t,t'>0$ we have $\rho\geq t\sigma_{\rm s}$ and $\sigma_{\rm s}^{\mathsf T_B}\geq t'\id$, and
\begin{equation}
 \rho^{\otimes N}=R_1+R_2^{\mathsf T_B}+(tt')^N\,\id
 \label{qubitsplit}
\end{equation}
with the positive operators $R_1=\rho^{\otimes N}-(t\sigma_{\rm s})^{\otimes N}$ and $R_2=(t\sigma_{\rm s}^{\mathsf T_B})^{\otimes N}-(tt')^N\id$. This is Eq.~(\ref{rankthreen}) of the article with $t'$ in place of $\frac16$. By Eq.~(\ref{telescope}) of the article $R_1$ and $R_2$ are mixtures of pure states of Schmidt rank at most $K$, where $K$ is twice the Schmidt number of $N-1$ copies of $\rho$, so that $K=2^{NE+o(N)}$. The rest of the proof is the same as there. Bob thus cannot steer Alice if $\log(1/r)\geq cNK$, with a constant $c$ that depends on $\rho$. This is the lower bound in Eq.~\eqref{gammalaw}.

\run{Number of settings} Theorem~\ref{thsettings} of the article and its proof hold for every dimension of Alice's system. In terms of the source Eq.~(\ref{settings}) of the article reads $(S-1)\,r^2\langle1|\rho|1\rangle\leq\langle0|\rho|0\rangle$. If the kernel contains no product vector, $\langle0|\rho|0\rangle$ is invertible, and this holds if $(S-1)r^2$ is below a positive number. One such number serves all orientations of the filter, because they form a compact set. The product terms that were split off above can be extended to any number of qubits. \qed

\run{Distillable sources} Let both systems have any finite dimension, and let $F=\pr0+r(\id-\pr0)$. A state is distillable if and only if there are a number $n_0$ and projectors of rank two on $n_0$ systems of Alice and on $n_0$ systems of Bob that leave, with nonzero probability, an entangled state of two qubits \cite{bound}. Further filters raise its overlap with a maximally entangled state to $f>1/2$ \cite{hhh}. Bob first undoes $F$ on all $n_0$ systems. If Alice's filters succeed, Bob's filters succeed with a probability of at least $p_0r^{2n_0}$, where $p_0>0$ does not depend on $r$. Proposition~\ref{prmore} of the article, applied to blocks of $n_0$ pairs, shows that the limit superior of $\nba/\log\log(1/r)$ for $r\to0$ is at most $n_0/\log(2f)$. Together with Eq.~(\ref{generallaw}) of the article the order $\log\log(1/r)$ is exact for every distillable source with white noise.

\section{Number of settings}
\label{smsettings}

\subsection{Three settings on single pairs}
\label{apptwothree}

For the source $\rho_v$ let Bob measure $\sigma_x$, $\sigma_y$, or $\sigma_z$ on single pairs. By Eq.~(\ref{product}) of the article the projector $Q$ of a result prepares the operator $\cD_\nu(FQF)$ on Alice's side, up to a common factor and a complex conjugation, which do not matter here. In these units the operators for the results of a setting add up to $\cD_\nu(F^2)$, whose trace is $1+r^2$. Suppose that there is an LHS model with operators $G_{xyz}$ for the joint results $x,y,z=\pm1$, and put $c_{xyz}=\langle0|G_{xyz}|1\rangle$. Since $F\sigma_xF=r\sigma_x$ and $F\sigma_yF=r\sigma_y$, the first two settings require $\sum(x+\mathrm iy)\,c_{xyz}=2(1-\nu)r$ and hence $\sum|c_{xyz}|\geq\sqrt2\,(1-\nu)r$. On the other hand, $|c_{xyz}|^2\leq\langle0|G_{xyz}|0\rangle\langle1|G_{xyz}|1\rangle$. The third setting fixes the sums of these diagonal elements for each $z$, and the Cauchy--Schwarz inequality gives $\sum|c_{xyz}|\leq\frac12(1+r^2)\sqrt{\nu(2-\nu)}$. Bob can therefore steer Alice if
\begin{equation}
 2\sqrt2\,(1-\nu)\,r>(1+r^2)\sqrt{\nu(2-\nu)} .
 \label{three}
\end{equation}
For $\nu=0.02$ this holds for $r\geq0.0722$, while Eq.~\eqref{settingsbetter} excludes steering with any three settings for $r\leq0.0717$.

\subsection{A better extension}
\label{appwerner}

With $S$ settings and any number of pairs Bob cannot steer Alice if the source contains white noise of weight $\nu$ and
\begin{equation}
 (S-1)\,r^2\leq\frac\nu{2-3\nu},\qquad0<\nu<\frac23 ,
 \label{settingsbetter}
\end{equation}
which is a weaker condition than Eq.~(\ref{whitesettings}) of the article. It is enough to consider $\rho_v$ with $v=1-\nu$. Indeed, write $\rho=(1-\nu)\rho'+\nu\rho_A\otimes\id/2$ with a state $\rho'$. The completely positive map on Alice's qubit that turns $\ket\Phi$ into $\rho'$ turns $\rho_v$ into $\rho$ and preserves LHS models. The right side is then $(1-v)/(3v-1)$. Let $S\geq2$.

The state $\rho_v$ has the diagonal elements $p_{00}=p_{11}=(1+v)/4$ and $p_{01}=p_{10}=(1-v)/4$ for the states $\ket{kl}$, with Alice's qubit first, the element $c=v/2$ between $\ket{00}$ and $\ket{11}$, and no others. The filter multiplies $p_{01}$ and $p_{11}$ by $r^2$ and $c$ by $r$. Let $\ket{D_k}$ be the normalized symmetric state of $S$ qubits with $k$ of them in $\ket1$. Tracing out all but one of the qubits turns $\ket{D_k}\!\langle D_k|$ into $(1-k/S)\pr0+(k/S)\pr1$ and $\ket{D_k}\!\langle D_{k+1}|$ into $\sqrt{(S-k)(k+1)}\,\ket0\!\langle1|/S$. Let $a_k$ be $p_{00}+r^2p_{01}$ times the binomial probability of $k$ successes in $S$ trials with the success probability $\vartheta=r^2p_{01}/(p_{00}+r^2p_{01})$, and put
\begin{gather}
 \ket{\Psi_k}=\sqrt{a_k}\,\ket0\ket{D_k}+\sqrt{b_{k+1}}\,\ket1\ket{D_{k+1}},\qquad
 b_{k+1}=\gamma\,a_k(S-k)(k+1)/S,\nonumber\\
 \Omega=\sum_{k=0}^S\pr{\Psi_k}+\pr1\otimes\bigl(u_0\pr{D_0}+u_S\pr{D_S}\bigr),
 \label{extwerner}
\end{gather}
where the second vector is absent for $k=S$, because $b_{S+1}=0$. The number $\gamma$ is fixed by the coherence $rc$ of the reduced operators, and $u_S=r^2p_{11}-\sum_jjb_j/S$ and $u_0=p_{10}+r^2p_{11}-u_S-\sum_jb_j$ by the weights of $\ket{11}$ and $\ket{10}$. The weights of $\ket{00}$ and $\ket{01}$ are right because the mean of $k$ is $S\vartheta$. Thus $\Omega$ has the reduced operator $Z\omega$ on Alice's qubit and each of Bob's, and it is positive if
\begin{equation}
 \sum_jj\,b_j\leq Sr^2p_{11},\qquad\sum_j(S-j)\,b_j\leq Sp_{10} .
 \label{extconditions}
\end{equation}
The moments of the binomial distribution give, with $\Theta=(S-1)\vartheta$ and $T=(S-1)r^2$,
\begin{equation}
 \sum_j(S-j)\,b_j=\frac{STc^2\,[1+(S-2)\vartheta]}{(p_{00}+Sr^2p_{01})(1+\Theta)},\qquad
 \sum_jj\,b_j=\frac{Sr^2c^2}{p_{00}(1+\Theta)^2}\Bigl[1+3\Theta+\frac{S-2}{S-1}\Theta^2\Bigr] .
\end{equation}
Since $(S-2)\vartheta\leq\Theta$, the second condition in Eq.~\eqref{extconditions} holds if $p_{10}(p_{00}+Tp_{01})\geq Tc^2$, that is, if $T(c^2-p_{01}p_{10})\leq p_{00}p_{10}$. This is Eq.~\eqref{settingsbetter}. The first condition holds if $p_{00}p_{11}(1+\Theta)^2\geq c^2(1+3\Theta+\Theta^2)$, that is, if
\begin{equation}
 (1-v)(1+3v)(1+\Theta^2)\geq(10v^2-4v-2)\,\Theta .
\end{equation}
For $v\leq0.809$ this follows from $1+\Theta^2\geq2\Theta$, and for larger $v$ from $\Theta\leq Tp_{01}/p_{00}\leq(1-v)^2/[(1+v)(3v-1)]$. As in the article, $N$ copies of $\Omega/Z$ yield an LHS model for $N$ pairs and $S$ settings. \qed

\run{Weak noise} There is a constant $c_1$ such that for all $N$ and all $r^2\leq\nu$ Bob can steer Alice with $N$ pairs from the source $\rho_v$ and $S$ settings if
\[
 S\geq(1+c_1\epsilon)\Bigl(1+\frac\nu{2r^2}\Bigr),\qquad\epsilon=(\nu+N\nu^2)\Bigl(\frac\nu{r^2}\Bigr)^{1/N}\leq\frac1{c_1} .
\]
By Eq.~\eqref{settingsbetter} he needs more than $1+\nu/(2r^2)$ settings on blocks of any size. For $\nu\to0$ the least number is thus $1+\nu/(2r^2)$, up to rounding and a relative error of order $\epsilon$. This error is of order $\nu+\nu^2\log(1/r)$ for $N=\lceil\log(1/r)\rceil$, and for a fixed $N$ it is small if $r$ is large compared with $\nu^{(N+1)/2}$. For a fixed ratio $r^2/\nu\leq1$ the least number is exactly $\lfloor\nu/(2r^2)\rfloor+2$ for small $\nu$, even on single pairs.

\run{The test} We add superpositions with $\ket{0\cdots0}$ to the test of Sec.~\ref{secreach} of the article. For $u\in\mathbb C^N$ let $\ket{1_u}=\sum_iu_i\ket{1_i}$, and let $\Pi$ project on the span of these vectors. In each setting Bob announces $N$ results $j$. They belong to the vectors $u_j$ of an orthonormal basis and to complex numbers $z_j$. Bob finds $j$ if his qubits are in the state proportional to $rz_j^*\ket{0\cdots0}+\ket{1_{u_j^*}}+\ket{\chi_j}$. The vectors $\ket{\chi_j}$ in the span of the strings with two ones have the scalar products $\langle\chi_i|\chi_j\rangle=r^2(\delta_{ij}\sum_k|z_k|^2-z_iz_j^*)$, which make these $N$ states orthogonal. Such vectors exist, because this matrix is positive and its rank is less than $N$. For the result $j$ Alice evaluates
\[
 W_j=\Pi-\frac{\Delta_j}{q_j},\quad\Delta_j=(\mu+|z_j|^2)\bigl(\Pi-\pr{1_{u_j}}\bigr)+\pr{d_j},\quad\ket{d_j}=\ket{0\cdots0}-z_j^*\ket{1_{u_j}},
\]
with $\mu,q_j>0$, and otherwise the score is zero. For $\ket\phi=z\ket{0\cdots0}+\ket{1_u}$ with $|u|=1$ this means
\[
 \langle\phi|\Delta_j|\phi\rangle=|z^*u-z_j^*u_j|^2+\mu\,\bigl(1-|\langle u_j|u\rangle|^2\bigr)=|\mathbf z-\mathbf z_j|^2 ,
\]
where $\mathbf z=(z^*u,\sqrt{\mu/2}\,uu^\dagger)$ is a point of a Euclidean space and $\mathbf z_j$ the point that belongs to $z_j$ and $u_j$. Let $|\mathbf z_i-\mathbf z_j|^2\geq q_i+q_j$ for any two results of different settings. For every point $\mathbf z$ and every nonempty set $\mathcal J$ of results of different settings
\begin{equation}
 \sum_{j\in\mathcal J}\frac{|\mathbf z-\mathbf z_j|^2}{q_j}\geq\frac{\sum_{i<j}|\mathbf z_i-\mathbf z_j|^2/(q_iq_j)}{\sum_j1/q_j}\geq|\mathcal J|-1 ,
 \label{eightlhs}
\end{equation}
where the sums on the right run over $\mathcal J$. The operators $W_j$ of these results thus add up to at most $\Pi$. In an LHS model the sum of Alice's mean values is therefore at most the probability with which she finds $\Pi$. In units in which the operators of a setting add up to $\cD(\FN^2)$, with the map $\cD$ of Eq.~(\ref{product}) of the article, this is $N[\frac\nu2+r^2(1-\frac\nu2)](1-\frac\nu2+r^2\frac\nu2)^{N-1}$.

\run{Number of settings} Take $\mu=1$, $q_j=q$, random bases, and independent $z_j$ that are uniformly distributed in the disk $|z_j|^2\leq1/N$. Then $\mathbf z_j$ is closer than $\sqrt{2q}$ to the point of a given earlier result only if $u_j$ lies in a cap with the share $(2q)^{N-1}$ of all unit vectors and $z_j$ in a disk of radius $\sqrt{2q}$, that is, with a probability of at most $N(2q)^N$. If $SN^3(2q)^N=1$, we can thus choose $S$ settings one after the other such that all distances are large enough.

\run{Noise} In the units above the result $j$ prepares the operator $r^2\,\cD(\pr{\phi_j})$, up to a factor of at least $1/(1+r^2)$, with $\ket{\phi_j}=z_j\ket{0\cdots0}+\ket{1_{u_j}}+r\ket{\chi_j^*}$. The map $\cD$ replaces every qubit with the probability $\nu$ by $\ket0$ or $\ket1$ at random. The mean value of $\Pi$ is thus at least $r^2(1-\frac\nu2)^N/(1+r^2)$. Since $\mu=1$, the operator $\Delta_j$ is at most twice the projector on the vectors in the span of $\ket{0\cdots0}$ and the $\ket{1_i}$ that are orthogonal to $z_j\ket{0\cdots0}+\ket{1_{u_j}}$. If no qubit is replaced by $\ket1$, which has the probability $(1-\frac\nu2)^N$, every qubit has been replaced by $\ket0$ with a probability of at most $\nu$. The components of $u_j$ for these qubits are then lost, their weight goes to $\ket{0\cdots0}$, and the mean value of the projector is at most $2\nu$. If one qubit is replaced by $\ket1$, the state stays in the span only if the excitation was absent or its qubit is replaced as well. In units of $(1-\frac\nu2)^N$ this contributes at most $N\nu|z_j|^2+\nu+N\nu^2\leq2\nu+N\nu^2$. The part with $\ket{\chi_j^*}$ contributes less. The mean value of $\Delta_j$ is therefore at most of order $r^2(1-\frac\nu2)^N(\nu+N\nu^2)$. It is enough to consider $S\leq4\nu/r^2$, for which $1/q$ is at most of order $(\nu/r^2)^{1/N}$. The scores thus add up to at least $NSr^2(1-\frac\nu2)^N[1-O(\epsilon)]$, which exceeds the bound for LHS models under the condition above. \qed

\run{Two pairs with $2\%$ noise} For $\nu=0.02$ and $r=0.01$ a numerical search with this test led to $126$ settings on blocks of two pairs. In each of them the two results have the same number $q_j$ and the vectors $z_j^*u_j=(t_1,t_2)$ and $(-t_2^*,t_1^*)$. Bob's states contain $l\,z_j$ in place of $z_j$ with a number $l$ slightly below one, which reduces the mean value of $\Delta_j$. The file \texttt{two\_pairs\_settings.csv} lists rational values of $t_1$, $t_2$, $q_j$, and $l$, and we take $\mu=1.8$. In exact arithmetic (script \texttt{few\_settings.py}) the filtered pairs reach more than $0.02006$ and LHS models less than $0.02000$. In the same way $29$, $14$, and $6$ settings are enough for $r=0.02$, $0.03$, and $0.05$, where the least numbers for blocks of any size are $27$, $13$, and $6$.

\subsection{Independent pairs and trusted noise}
\label{trustedsec}

Theorem~\ref{thsettings} of the article assumes that the pairs are independent. It is not enough that Eq.~(\ref{settings}) of the article holds for every single pair. For example, let two pairs be in the Bell state $\ket\Phi$ until the same random Pauli error acts on both of Bob's qubits, before the filters. It is $\id$ with the probability $(1+3v)/4$ and $\sigma_x$, $\sigma_y$, or $\sigma_z$ with the probability $(1-v)/4$ each, where $0<v<1$. A single filtered pair is then in the same state as one from the source $\rho_v$ and fulfills Eq.~(\ref{settings}) of the article with $S=2$ if $r^2\leq(1-v)/(1+v)$. But the errors and the filters commute with $\sigma_z\otimes\sigma_z$ on Bob's two qubits, so that its results always agree with those of $\sigma_z\otimes\sigma_z$ on Alice's side. If Bob measures $\sigma_x$ on the second qubit instead, the correlation with $\id\otimes\sigma_x$ on Alice's side is $2vr/(1+r^2)$. Since these two observables of Alice's anticommute, the squares of the two correlations add up to at most one in every LHS model. Here the sum exceeds one, so that Bob can steer Alice with two settings on these two pairs.

\run{Trusted noise} The condition is sufficient for every source, also for one with correlated pairs, if it holds for the operation on Bob's side. Let each of Bob's qubits pass a trusted operation, independently of the others, which includes the filter and leaves no record except that the qubit has passed. His device receives nothing else from the source. Let $\mathcal K$ be its completely positive map, and let $S\,\langle1|\mathcal K(X)|1\rangle\leq\Tr\mathcal K(X)$ for all $X\geq0$. A qubit that passes is then in $\ket1$ with a probability of at most $1/S$ for every input. If one qubit of a Bell pair passes the operation, the pair fulfills Eq.~(\ref{settings}) of the article, and Sec.~\ref{secshare} of the article provides a state of Alice's qubit and $S$ qubits of Bob's in which each of these qubits shares the state of the filtered pair with her. Multiplied by the probability $\Tr\mathcal K(\id/2)$ with which the qubit passes, this state belongs, by the isomorphism of Choi and Jamio\l kowski, to a completely positive map from one qubit to $S$ qubits that has $\mathcal K$ as its reduced map for each of them. It succeeds with the same probability as $\mathcal K$ for every input. Let this map act in place of $\mathcal K$ on all qubits of a block, and let Bob measure setting $x$ on the $x$th qubits of all outputs. The results of all settings then exist at the same time, so that $S$ settings do not suffice for any source. \qed

For example, let $\ket0$ and $\ket1$ be exchanged before the filter with the probability $p_{\rm f}\leq\frac12$, so that $\mathcal K(X)=F[(1-p_{\rm f})X+p_{\rm f}\,\sigma_xX\sigma_x]F$. The probability of $\ket1$ behind this operation is largest for $X=\pr1$, namely $r^2(1-p_{\rm f})/[p_{\rm f}+r^2(1-p_{\rm f})]$. For $r=0.1$ and $p_{\rm f}=0.04$ this is $\frac6{31}$, so that five settings never suffice.

\run{More settings} Without a limit on the number of settings this operation does not block Bob. Take the same $r$ and $p_{\rm f}$, as in Sec.~\ref{secexperiment} of the article. The test of Sec.~\ref{appwerner} works here with single pairs, for which $u_j=1$, $\Pi=\pr1$, and $\Delta_j=\pr{d_j}$, if $|z_i-z_j|^2\geq q_i+q_j$ for any two settings. For the source $\rho_v$ let the results of $\sigma_z$ on a pair before the filter be equal with the probability $a=\frac12[1+v(1-2p_{\rm f})]$ and opposite with the probability $b=1-a$. LHS models thus reach at most $(b+r^2a)/(1+r^2)$, and the filtered pairs reach
\begin{equation}
 \sum_j\frac{r^2}{(1+r^2)(1+r^2|z_j|^2)}\Bigl\{a+b\,|z_j|^2-\frac1{q_j}\Bigl[b+2a|z_j|^2+b|z_j|^4-2v(\operatorname{Re}z_j)^2-2v(1-2p_{\rm f})(\operatorname{Im}z_j)^2\Bigr]\Bigr\} .
 \label{singlevalue}
\end{equation}

For Bell pairs six settings are enough: With $z=\pm1$, $\pm0.4$, $\pm\mathrm i$ and $q=0.10$, $0.26$, $0.90$, respectively, the filtered pairs reach more than $0.0526$ and LHS models less than $0.0492$.

Now let $v=0.98$, so that $a=0.9508$ and $b=0.0492$. Since $5r^2a\leq b$, Eq.~(\ref{settings}) of the article holds for $S=6$, and Bob cannot steer Alice with six settings, however many pairs he measures jointly. On single pairs eight settings are enough: With $z=\pm0.4$, $\pm\mathrm i$, $\pm1.3\pm0.7\,\mathrm i$ and $q=0.32$, $0.84$, $0.94$, respectively, the filtered pairs reach more than $0.0628$ and LHS models less than $0.0582$. Whether seven suffice on single pairs is open.

On blocks of two pairs seven settings are enough. We use the test of Sec.~\ref{secreach} of the article with $N=2$. The strings with a single one, $10$ and $01$, span a qubit with the Pauli operators $\bar\sigma_x$, $\bar\sigma_y$, and $\bar\sigma_z$. A setting is an axis $\vec n$ of this qubit: Bob measures whether his two qubits are in this space and, if so, in which of the two states along the axis. With $c=(1-p_{\rm f})v$ and $d=p_{\rm f}v$ these two results prepare on the range of $\Pi$, up to a common factor, the operators
\begin{equation}
 (a^2+b^2)\,\Pi\pm\bigl[(c^2+d^2)\,n_x\bar\sigma_x-(c^2-d^2)\,n_y\bar\sigma_y+(a^2-b^2)\,n_z\bar\sigma_z\bigr] .
 \label{twopairaxis}
\end{equation}
We take the three coordinate axes and the four directions $(1,\pm1,\pm1)/\sqrt3$. The largest overlap of states along different axes is $[(1+1/\sqrt3)/2]^{1/2}\simeq0.888$, so that $\zeta=0.89$ is allowed. For each coordinate the squares of the components of the seven axes add up to $\frac73$, so that the terms with $d$ cancel. The two sides of Eq.~(\ref{penalties}) of the article are
\begin{equation}
 \frac{7r^2}{(1+r^2)^2}\Bigl[(1-2\zeta)(a^2+b^2)+\frac{2c^2+a^2-b^2}3\Bigr]\simeq0.01260,\qquad
 \frac{2(1-\zeta)}{(1+r^2)^2}\,(b+r^2a)(a+r^2b)\simeq0.01204 ,
 \label{sevenaxes}
\end{equation}
so that Bob can steer Alice. Their ratio increases with $r<1$. For $0.0974\leq r\leq0.1017$ seven is thus exactly the least number of settings for every number $N\geq2$ of pairs per block, because he can ignore further pairs and six are excluded.

\run{The other direction} In the experiment of Sec.~\ref{secexperiment} of the article Alice steers Bob, who has $2\times10^4$ filtered pairs. He accepts if at least $300$ pairs pass his filter and at most $28$ of Alice's predictions for the first $300$ of them are wrong or missing. In an LHS model every prediction, given everything that happened before, is wrong or missing with a probability of at least $\frac12(1-1/\sqrt2)$ on average over the new setting. By comparison with independent errors Bob then accepts with a probability of at most $0.0041$. The probability that fewer than $300$ of the filtered pairs pass is below $2\times10^{-7}$. A prediction for them is wrong with the probability $0.01$ for $\sigma_x$ and $b=0.0492$ for $\sigma_z$. Even if every prediction, given everything that happened before, is wrong or missing with a probability of up to $6\%$ on average over the new setting, he rejects them with a probability of at most $0.0083$.

\section{Numbers for the example}
\label{smnumbers}

\subsection{Tests with few excitations}
\label{applow}

The tests of this section give the total numbers of pairs in Fig.~\ref{figexample}(b) of the article (Sec.~\ref{params}) and the thresholds for the optical implementation (Sec.~\ref{parametric}). With the weights of the next section they lead to the entries $r_{\rm yes}$ with $N\geq3$ in Table~\ref{tabthresholds} of the article. For each $N$ they work on the whole interval from this entry up to the one in the row above it.

\run{Tests in a subspace} Let $V$ be a space of dimension $d\geq2$ that is spanned by some of the strings of $N$ qubits. A setting is a random orthonormal basis of $V$. Bob announces one of its states or nothing. Alice measures whether her $N$ qubits are in $V$ and, if so, in which state of the complex conjugate basis. In each block put $R=1$ if Bob announces a state, $U=1$ if Alice finds $V$, and $H=1$ if she finds this state, and otherwise zero. Every LHS model obeys
\begin{equation}
 \Pr(H{=}1)-(1-\varepsilon)\Pr(RU{=}1)\leq\varepsilon^d\,\Pr(U{=}1),\qquad0<\varepsilon<1 .
 \label{subspace}
\end{equation}
To see this, let $x$ be the probability that Alice finds a given hidden state in $V$. It does not depend on the setting. If Bob announces state $j$, the mean of $H-(1-\varepsilon)RU$ is $x\,(z_j-1+\varepsilon)$, where $z_j$ is the probability that she finds this state once she has found $V$. For a pure hidden state and a random basis $z_j$ exceeds $z$ with the probability $(1-z)^{d-1}$, so that $(z_j-1+\varepsilon)_+$ has the mean $\varepsilon^d/d$. For mixed hidden states the mean is not larger, because the function is convex. However Bob chooses his announcement, the mean of $H-(1-\varepsilon)RU$ over the settings is thus at most $x\,\varepsilon^d$.

If $\Pr(RU{=}1)>0$, this inequality is strongest for $\varepsilon^{d-1}=\Pr(RU{=}1)/[d\Pr(U{=}1)]$. Bob can therefore steer Alice if
\begin{equation}
 \Bigl[\frac{\Pr(RU{=}1)}{d\,\Pr(U{=}1)}\Bigr]^{1/(d-1)}>\frac d{d-1}\Bigl[1-\frac{\Pr(H{=}1)}{\Pr(RU{=}1)}\Bigr] .
 \label{bestpenalty}
\end{equation}

\run{Filtered pairs} Let $P_{\rm a}$ be the probability that Bob announces a state. After he has found his qubits in $V$, let $t$ be the probability that Alice finds $V$, and let $f_V$ be the overlap with the maximally entangled state on $V\otimes V$. Averaging over the bases gives $\Pr(RU{=}1)=P_{\rm a}t$ and $\Pr(H{=}1)=P_{\rm a}(t+d\,f_V)/(d+1)$. With $u=\Pr(U{=}1)$ Eq.~\eqref{bestpenalty} reads
\begin{equation}
 \Bigl(\frac{P_{\rm a}t}{d\,u}\Bigr)^{1/(d-1)}>\frac{d^2}{d^2-1}\Bigl(1-\frac{f_V}t\Bigr) .
 \label{lowsharper}
\end{equation}

\run{Two kinds of spaces} (i) The space $V_k$ is spanned by the $d_k=\sum_{j\leq k}\binom Nj$ strings $\mathbf s$ with a number $|\mathbf s|\leq k$ of ones, and $\Pi_k$ projects on it. Bob first applies $G_k=\sum_{|\mathbf s|\leq k}r^{k-|\mathbf s|}\pr{\mathbf s}$. This operator has norm one, and $G_k\FN=r^k\Pi_k$. (ii) The space $L_k$ is spanned by the $\binom Nk$ strings with exactly $k$ ones. The filter multiplies its vectors by $r^k$, so that Bob need not undo it. In both cases $P_{\rm a}=r^{2k}d/(1+r^2)^N$, and Bob's announcement leaves the source state with his part projected on $V$. With the Hamming distance $l$ of two strings
\begin{equation}
 d\,f_V=\frac1d\sum_{\mathbf s,\mathbf s'\in V}\Bigl(\frac{1+v}2\Bigr)^{N-l}v^l,\qquad
 t=\frac1d\sum_{\mathbf s,\mathbf s'\in V}\Bigl(\frac{1+v}2\Bigr)^{N-l}\Bigl(\frac{1-v}2\Bigr)^l .
 \label{lowsums}
\end{equation}
Alice's qubits are in $\ket1$ independently with the probability $[\frac\nu2+r^2(1-\frac\nu2)]/(1+r^2)$, which gives $u$.

\subsection{Weights for excitations}
\label{appweights}

For few pairs and weak noise the tests can be improved, because the noise supplies only few hidden states with $k$ excitations. Let $Q$ be a uniformly random pure state in $V_k$, let $p_k(Q)$ be its weight on the strings with exactly $k$ ones, and write $d=d_k$. Bob measures whether his $N$ qubits are in the state proportional to $\FN^{-1}\ket Q$. The filter turns this projector into $w_QQ$ with $w_Q=1/\langle Q|\FN^{-2}|Q\rangle$, which is about $r^{2k}/p_k(Q)$. For a yes Alice evaluates the operator $g_Q[Q-(1-\varepsilon)\Pi_k]$ with $g_Q=[\sqrt{p_k(Q)}-\sqrt\varepsilon\,]_+^2$, again up to a complex conjugation. A pure hidden state $\lambda$ in $V_k$ contributes only if $Q$ lies in its cap $\langle Q|\lambda|Q\rangle\geq1-\varepsilon$. There $\sqrt{p_k(Q)}\leq\sqrt{p_k(\lambda)}+\sqrt\varepsilon$ and thus $g_Q\leq p_k(\lambda)$. Since the mean of $(\langle Q|\lambda|Q\rangle-1+\varepsilon)_+$ over $Q$ is $\varepsilon^d/d$, it contributes at most $p_k(\lambda)\,\varepsilon^d/d$. This bound holds for every hidden state $\lambda$ if $p_k(\lambda)$ is its weight on the strings with $k$ ones, because Alice's operator acts only on $V_k$. The hidden states add up to $\cD(\FN^2)$ with the map $\cD$ of Eq.~(\ref{product}) of the article, up to a constant factor. Bob can thus steer Alice if for some $\varepsilon$
\begin{equation}
 \bigl\langle g_Qw_Q\Tr\{[Q-(1-\varepsilon)\Pi_k]\,\cD(Q)\}\bigr\rangle_Q
 >\frac{\varepsilon^d}d\binom Nk\Bigl[\frac\nu2+r^2\Bigl(1-\frac\nu2\Bigr)\Bigr]^k\Bigl[1-\frac\nu2+r^2\,\frac\nu2\Bigr]^{N-k} .
 \label{weighted}
\end{equation}
Since $w_Q/r^{2k}$ lies between $1/[p_k(Q)+r^2]$ and $1/p_k(Q)$, we have $w_QA\geq r^{2k}(A/p_k-r^2/p_k^2)$ for the trace $A\leq1$, whatever its sign. The mean of $A$ for fixed $p_k$ is elementary, and one integral over $p_k$ remains. Values of $p_k$ for which this mean is negative are left out, that is, we put $g_Q=0$ there.

\subsection{Hidden states for three and more pairs}
\label{fewbetter}

The entries $r_{\rm no}$ with $N\geq3$ in Table~\ref{tabthresholds} of the article follow from Lemma~\ref{leblock} of the article with $K=D=2^N$, $\delta=\varepsilon=\nu^N$, and $\Pi=\id$, but with a better stock. Let $u_k(\lambda)$ be the weight of $\lambda$ on the basis strings with at least $k$ ones. As in Eq.~(\ref{near}) of the article,
\begin{equation}
 \sum_j\pi_ju_k(Q_j)\leq q_k=\binom Nk r^{2k},
 \label{excitations}
\end{equation}
because the left side is the probability of at least $k$ successes in $N$ trials that succeed with probability $r^2/(1+r^2)$. If the cap of a rare outcome $j$ contains $\lambda$, the triangle inequality for angles gives $\sqrt{u_k(\lambda)}\leq\sqrt{u_k(Q_j)}+\sqrt\delta$. The rare outcomes whose caps contain $\lambda$ thus have at most the weight $q_k/[\sqrt{u_k(\lambda)}-\sqrt\delta]^2$ if $u_k(\lambda)>\delta$. A stock with the density
\begin{equation}
 n(\lambda)=\delta^{1-D}\min\Bigl\{\frac{q_1}\theta,\ \min_{k:\,u_k(\lambda)>\delta}\frac{q_k}{[\sqrt{u_k(\lambda)}-\sqrt\delta]^2}\Bigr\}
 \label{stock}
\end{equation}
serves them all. By symmetry its operator is diagonal in the basis of the strings $i$. Equation~(\ref{likely}) of the article therefore applies with $w=q_1/\theta$ and $s=\max_i\int n\,|\lambda_i|^2d\lambda$, where $|\lambda_i|^2$ is the weight of $\lambda$ on string $i$.

To bound $s$ we choose numbers $x_k>0$, put $\theta_k=\delta(1+x_k)^2$, and require $\theta_k\leq1/D$. We divide the states according to the largest $k$ with $u_k(\lambda)>\theta_k$. If there is none, $u_1\leq\theta_1$, which holds for the share $\theta_1^{D-1}$ of all states, and we use the first term in Eq.~\eqref{stock}. Otherwise the density is at most $\delta^{1-D}q_k(1+1/x_k)^2/u_k$, and $u_{k+1}\leq\theta_{k+1}$ if $k<N$. This gives
\begin{equation}
 s\leq\frac{q_1}\theta\,(1+x_1)^{2(D-1)}+\delta^{1-D}\sum_{k=1}^Nq_k\Bigl(1+\frac1{x_k}\Bigr)^2I_k,\qquad
 I_k=\binom{D-1}{D-d_k}\frac{\theta_{k+1}^{D-d_k}}{\binom Nk-1}\quad(k<N),\qquad I_N=\log\frac1\delta ,
 \label{stockbound}
\end{equation}
because $I_k$ bounds the mean of $|\lambda_i|^2/u_k$ over these states for every string $i$, where all other states count as zero. To see this for $k<N$, let $T=u_{k+1}$. It is at most $\theta_{k+1}$ with a probability of at most $\binom{D-1}{D-d_k}\theta_{k+1}^{D-d_k}$. Let $X$ be the share of the strings with exactly $k$ ones in the remaining weight $1-T$. It has a beta distribution with the parameters $\binom Nk$ and $d_{k-1}$, and $u_k\geq(1-T)X$. For given $T$ the mean of $|\lambda_i|^2/u_k$ is therefore at most $\langle(1-X)/X\rangle/d_{k-1}=1/[\binom Nk-1]$ if $i$ has fewer than $k$ ones, $1/\binom Nk$ if it has $k$ ones, and $T\langle1/X\rangle/(1-T)\leq1/[\binom Nk-1]$ if it has more, because $T\leq1/D$. For $k=N$ the ratio is one for the string with $N$ ones, and its mean is at most $\int_{\theta_N}^1(1-u)^{D-1}du/u\leq\log(1/\delta)$ for the others. If $r$ decreases, all terms in Eq.~\eqref{stockbound} become smaller. The script \texttt{few\_pairs.py} contains rational numbers $\theta$ and $x_k$ with which Eq.~(\ref{likely}) of the article holds at the entries $r_{\rm no}$ in exact arithmetic.

\begin{table}[t]
\caption{Bob's tests for the source $\rho_v$ with $v=0.98$ and blocks of $N$ pairs (numerical results). A test uses $\lceil M_0/N\rceil$ blocks and thus about $M_0$ pairs. The other columns contain the number $k$ of excitations, $\varepsilon$ and $c$ in Eq.~\eqref{onestake}, and the mean number $\bar m$ of announcements, rounded to two or three digits.}
\label{tabtotal}
\small
\setlength{\tabcolsep}{4.2pt}
\begin{tabular}{@{}r|lcccc|lcccc|lcccc@{}}
\hline
 & \multicolumn{5}{c|}{$r=10^{-2}$} & \multicolumn{5}{c|}{$r=10^{-6}$} & \multicolumn{5}{c}{$r=10^{-10}$}\\
$N$ & \multicolumn{1}{c}{$M_0$} & $k$ & $\varepsilon$ & $c$ & $\bar m$ & \multicolumn{1}{c}{$M_0$} & $k$ & $\varepsilon$ & $c$ & $\bar m$ & \multicolumn{1}{c}{$M_0$} & $k$ & $\varepsilon$ & $c$ & $\bar m$\\ \hline
3 & $1.1\times10^{6}$ & 1 & 0.055 & 0.72 & 110 &  &  &  &  &  &  &  &  &  & \\
4 & $1.6\times10^{5}$ & 1 & 0.12 & 1.10 & 16 &  &  &  &  &  &  &  &  &  & \\
5 & $9.2\times10^{4}$ & 1 & 0.19 & 1.15 & 9.2 &  &  &  &  &  &  &  &  &  & \\
6 & $6.6\times10^{4}$ & 1 & 0.27 & 1.25 & 6.6 & $5.0\times10^{27}$ & 2 & 0.031 & 0.08 & 12500 &  &  &  &  & \\
7 & $5.4\times10^{4}$ & 1 & 0.33 & 1.30 & 5.4 & $2.3\times10^{25}$ & 2 & 0.085 & 0.60 & 69 &  &  &  &  & \\
8 & $4.1\times10^{4}$ & 1 & 0.37 & 1.55 & 4.1 & $1.3\times10^{15}$ & 1 & 0.027 & 0.28 & 1300 & $4.3\times10^{42}$ & 2 & 0.041 & 0.20 & 1500\\
9 & $4.1\times10^{4}$ & 1 & 0.42 & 1.50 & 4.1 & $2.3\times10^{14}$ & 1 & 0.043 & 0.50 & 230 & $2.0\times10^{41}$ & 2 & 0.085 & 0.60 & 80\\
10 & $4.1\times10^{4}$ & 1 & 0.46 & 1.55 & 4.1 & $9.8\times10^{13}$ & 1 & 0.059 & 0.68 & 98 & $6.1\times10^{40}$ & 2 & 0.14 & 0.74 & 27\\
12 & $2.8\times10^{4}$ & 1 & 0.52 & 1.80 & 2.8 & $3.8\times10^{13}$ & 1 & 0.097 & 0.82 & 38 & $1.3\times10^{40}$ & 2 & 0.26 & 1.25 & 7.15\\
13 & $2.8\times10^{4}$ & 1 & 0.54 & 1.95 & 2.8 & $1.8\times10^{13}$ & 1 & 0.12 & 1.05 & 18 & $3.3\times10^{23}$ & 1 & 0.025 & 0.18 & 3300\\
14 & $2.8\times10^{4}$ & 1 & 0.56 & 1.75 & 2.8 & $1.4\times10^{13}$ & 1 & 0.14 & 1.10 & 14 & $6.4\times10^{22}$ & 1 & 0.033 & 0.34 & 640\\
16 & $2.9\times10^{4}$ & 1 & 0.61 & 1.80 & 2.9 & $1.1\times10^{13}$ & 1 & 0.18 & 1.10 & 11 & $1.5\times10^{22}$ & 1 & 0.053 & 0.56 & 150\\
20 & $3.0\times10^{4}$ & 1 & 0.67 & 1.95 & 3.0 & $7.9\times10^{12}$ & 1 & 0.25 & 1.05 & 7.9 & $4.2\times10^{21}$ & 1 & 0.095 & 0.78 & 42\\
\hline
\end{tabular}
\end{table}

\subsection{Total number of pairs}
\label{params}

For Fig.~\ref{figexample}(b) of the article we computed how many pairs tests with exactly $k$ excitations (space $L_k$) need in total (Table~\ref{tabtotal} and script \texttt{total\_pairs.py}). Alice keeps a stake that begins at one. After every block she multiplies it by
\begin{equation}
 W=1+c\,\bigl[H-(1-\varepsilon)RU-\varepsilon^d\,U\bigr],\qquad d=\binom Nk,
 \label{onestake}
\end{equation}
where $0<\varepsilon<1$ and $c>0$ is so small that $W$ is always positive. By Eq.~\eqref{subspace} the mean of $W$ is at most one in an LHS model, whatever happened in earlier blocks. She accepts if the stake is at least three after the last block. By Markov's inequality an LHS model achieves this with a probability of at most $1/3$. For the filtered pairs the stake changes in three kinds of blocks: with $H=1$, with $RU=1$ and $H=0$, and with $U=1$ and $R=0$. Their numbers have a multinomial distribution, whose probabilities follow from Eq.~\eqref{lowsums}. After $\lceil M_0/N\rceil$ blocks the stake is at least three with a probability of at least $2/3$ for all entries of Table~\ref{tabtotal}. Figure~\ref{figexample}(b) shows the numbers $N\lceil M_0/N\rceil$ of pairs in these blocks. Settings are not counted, because every block uses a new random basis.

\run{A simpler rule} With larger blocks the first block with $RU=1$ can decide. The test has $N_{\rm b}=\lfloor c_{\rm t}/(Nr^2)\rfloor$ blocks and thus at most $c_{\rm t}/r^2$ pairs. Alice accepts if the first block with $RU=1$ has $H=1$, and she rejects if it has $H=0$ or if there is no such block. Equation~\eqref{subspace} holds for every block, whatever happened in earlier ones. At most one of the blocks up to the deciding one has $RU=1$, so that the sum over these blocks shows that she accepts an LHS model with a probability of at most $1-\varepsilon+N_{\rm b}\varepsilon^d$. Since $\Pr(RU{=}1)=P_{\rm a}t$, she accepts the filtered pairs with the probability $[1-(1-P_{\rm a}t)^{N_{\rm b}}]\Pr(H{=}1)/(P_{\rm a}t)$. For $v=0.98$, $k=1$, and $\varepsilon=0.68$ blocks of $30$, $80$, and $130$ pairs with $c_{\rm t}=1.6$, $2.6$, and $4.4$ are enough for $r=10^{-2}$, $10^{-6}$, and $10^{-10}$, respectively.

The unit of Fig.~\ref{figexample}(b) of the article is a simple test in the other direction. If Alice is untrusted, Bob undoes the filter, which succeeds with the probability $2r^2/(1+r^2)$. He measures each surviving pair in a new random basis, and Alice measures her qubit in the complex conjugate one. If her answers come from hidden states, they agree with his results with a probability of at most $3/4$ for each pair, whatever happened before. Bob uses $2.5/r^2$ pairs in total, of which five survive on average for small $r$. He accepts if at least four pairs survive and all results agree. An LHS model achieves this with a probability of at most $(3/4)^4<1/3$. The filtered pairs do so with the probability $0.692$ for all three filters.

\begin{table}[t]
\caption{Thresholds of the test with exactly one excitation for $N$ modes on each side, rounded up. From the given value of $r$ on Eq.~\eqref{bestpenalty} holds, and Bob can steer Alice. The source is $\rho_v$ or, in the last column, the parametric source of the text.}
\label{taboptical}
\setlength{\tabcolsep}{12pt}
\begin{tabular}{@{}rllll@{}}
\hline
$N$ & \multicolumn{1}{c}{$\nu=0.01$} & \multicolumn{1}{c}{$\nu=0.02$} & \multicolumn{1}{c}{$\nu=0.05$} & \multicolumn{1}{c}{Parametric}\\ \hline
2 & $8.3\times10^{-3}$ & $1.7\times10^{-2}$ & $4.4\times10^{-2}$ & $2.6\times10^{-2}$\\
3 & $9.4\times10^{-4}$ & $2.7\times10^{-3}$ & $1.1\times10^{-2}$ & $8.5\times10^{-3}$\\
4 & $1.1\times10^{-4}$ & $4.3\times10^{-4}$ & $2.9\times10^{-3}$ & $5.4\times10^{-3}$\\
6 & $1.3\times10^{-6}$ & $1.1\times10^{-5}$ & $1.9\times10^{-4}$ & $3.5\times10^{-3}$\\
8 & $1.5\times10^{-8}$ & $2.5\times10^{-7}$ & $1.3\times10^{-5}$ & $2.9\times10^{-3}$\\
12 & $1.9\times10^{-12}$ & $1.5\times10^{-10}$ & $5.7\times10^{-8}$ & $2.5\times10^{-3}$\\
16 & $2.5\times10^{-16}$ & $8.6\times10^{-14}$ & $3.0\times10^{-10}$ & $2.3\times10^{-3}$\\
20 & $3.3\times10^{-20}$ & $5.3\times10^{-17}$ & $1.8\times10^{-12}$ & $2.2\times10^{-3}$\\
\hline
\end{tabular}
\end{table}

\subsection{Exactly one excitation}
\label{parametric}

The optical test in Sec.~\ref{secoptics} of the article uses the space $L_1$, so that superpositions with $\ket{0\cdots0}$ are not needed. The states of a basis are the superpositions $\sum_i(\beta_k)_i\ket{1_i}$ with the columns $\beta_k$ of a random unitary matrix. For $\rho_v$ Eq.~\eqref{lowsharper} takes a closed form. With $\mu=(1+v)/(1-v)$ Bob can steer Alice if
\begin{equation}
 \frac{r^2\,(\mu^2+N-1)}{N\mu\,(1+\mu r^2)\,(1+r^2/\mu)^{N-1}}>\Bigl[\frac{N\,(2\mu+N-1)}{(N+1)(\mu^2+N-1)}\Bigr]^{N-1} .
 \label{oneLHS}
\end{equation}
Table~\ref{taboptical} lists the thresholds. For $N\nu\ll1$ every further mode lowers them by a factor of about $\sqrt\nu$, so that the number of modes grows only in proportion to $\log(1/r)$. At a fixed noise the test does not reach arbitrarily small $r$, because the right side tends to $\mathrm e^{-(\mu-1)^2}$ for $N\to\infty$. Equation~\eqref{subspace} also holds for several photons in Alice's modes, whose number interferometers conserve.

\run{Parametric sources} The last column of Table~\ref{taboptical} belongs to a parametric source, for which the sums over all photon numbers have a closed form. Let every pair of modes be in the state $\sqrt{1-\gamma^2}\sum_n\gamma^n\ket{nn}$. A photon of Bob's reaches the filter with the probability $\eta_1$. Behind the interferometers the photons are counted with the efficiencies $\eta_A$ and $\eta_B$, where $\eta_A$ includes all loss on Alice's side, and each of these detectors independently adds a dark count with the probability $p_{\rm d}$. Loss and filters that are the same for all modes commute with the interferometers, whose complex conjugate matrices on the two sides do not change the state. For every setting the counts in the $N$ pairs of outputs are thus independent and distributed as without interferometers. Let $p_{ij}$ be the probability of $i$ counts on Alice's side and $j$ counts on Bob's behind the filter. The photon pairs contribute independently, and the sum over their number gives
\begin{equation}
 \sum_{i,j}p_{ij}X^iY^j=\frac{\mathcal N\,(1-p_{\rm d}+p_{\rm d}X)(1-p_{\rm d}+p_{\rm d}Y)}{1-\gamma^2\,(1-\eta_A+\eta_AX)\,[1-\eta_1+\eta_1r^2(1-\eta_B+\eta_BY)]} ,
 \label{counts}
\end{equation}
where $\mathcal N$ makes the right side equal to one at $X=Y=1$. Bob announces $k$ if he has one count in output $k$ and none in the others, and Alice confirms $k$ if she finds the same. With the distributions $p^A_i$ and $p^B_j$ of the counts on one side alone, $\Pr(R{=}1)=Np^B_1(p^B_0)^{N-1}$, $\Pr(U{=}1)=Np^A_1(p^A_0)^{N-1}$, $\Pr(H{=}1)=Np_{11}\,p_{00}^{N-1}$, and $\Pr(RU{=}1)=\Pr(H{=}1)+N(N-1)\,p_{01}\,p_{10}\,p_{00}^{N-2}$. The loss on Alice's side counts as a part of the source. Her dark counts do not change Eq.~\eqref{subspace}: If $U=1$, she has detected one photon without dark counts or only one dark count, which is equally likely in all outputs. Neither probability depends on the setting, so that her result is distributed as for a state in $L_1$.

The example has $\gamma^2=0.02$, $\eta_1=0.9$, $\eta_A=0.8$, $\eta_B=0.5$, and $p_{\rm d}=10^{-6}$. At $r=0.05$ with ten modes $2.0\times10^4$ blocks are enough, with $\varepsilon=0.47$ and $c=1.6$ in Eq.~\eqref{onestake}. Only blocks in which all filters have succeeded are counted, $83\%$ of all blocks if the detectors that announce this success are perfect. If they miss each photon with the probability $1-\eta_{\rm h}$, $\eta_1(1-\eta_{\rm h})(1-r^2)$ has to be added in the square brackets of Eq.~\eqref{counts}, and $2.1\times10^4$ blocks are enough for all $\eta_{\rm h}\geq0.9$ (script \texttt{optical\_test.py}).

\section{Exempt sources, erasure, and LOCC before the settings}
\label{smremarks}

\subsection{Exempt sources}
\label{exemptsec}

As shown in Sec.~\ref{secupper} of the article, the exempt sources are the entangled states with a null vector of product form, and invertible filters preserve this property. With each of them one pair allows steering in both directions \cite{song,boundary}. The following proof, which extends the one in the companion Letter \cite{comp}, gives a number of settings.

Choose local bases in which $\ket{00}$ is a null vector of the state $\rho$, with Alice's qubit first. Then $z=\langle01|\rho|10\rangle\neq0$. Otherwise partial transposition on Bob's side would only conjugate $\langle10|\rho|11\rangle$, which a phase of Bob's $\ket1$ undoes, and $\rho$ would have a positive partial transpose and be separable \cite{ph}. We choose the phases of the basis states such that $z>0$ and assume that $\langle01|\rho|11\rangle=0$, because the invertible filter $\pr0+\ket1(\bra1+\xi\bra0)$ of Alice's with $\xi=-\langle11|\rho|01\rangle/\langle01|\rho|01\rangle$ achieves this without affecting Bob's steering. Let $p_{kl}$ be the diagonal elements of $\rho$ for the states $\ket{kl}$. Then $\rho_A=p_{01}\pr0+(p_{10}+p_{11})\pr1$.

In setting $0$ Bob asks whether his qubit is in $\ket0$, and in setting $j=1,\dots,S-1$ whether it is in the state proportional to $\ket0+t_j\ket1$, where $t_j=s^jt_0$ with $0<s<1$. For a yes in setting $j\geq1$ Alice evaluates
\begin{equation}
 W_j=\frac z{p_{01}t_j}\bigl(\ket0\!\langle1|+\ket1\!\langle0|\bigr)-\frac{z^2}{p_{01}^2t_j^2}\,\pr0 ,
 \label{purewitness}
\end{equation}
and all other answers score zero. For every set $\mathcal J$ of these settings $\bigl(\sum_{j\in\mathcal J}t_j^{-1}\bigr)^2\leq\frac{1+s}{1-s}\sum_{j\in\mathcal J}t_j^{-2}$, because all terms before a term of this geometric sequence add up to less than $s/(1-s)$ times this term. Hence $\sum_{j\in\mathcal J}W_j\leq\frac{1+s}{1-s}\pr1$. An LHS model has to reproduce the results of setting $0$, so that the hidden states with a yes in this setting add up to $p_{10}\pr1$ and thus score zero. The others add up to $p_{01}\pr0+p_{11}\pr1$ and reach at most the score $\frac{1+s}{1-s}\,p_{11}$. In the state a yes in setting $j\geq1$ prepares an operator $\sigma$ with $\langle0|\sigma|0\rangle=p_{01}t_j^2/(1+t_j^2)$ and $\langle0|\sigma|1\rangle=zt_j/(1+t_j^2)$, which contributes $z^2/[p_{01}(1+t_j^2)]$. For small $s$ and $t_0$ one pair and $S$ settings thus suffice if $(S-1)\,z^2>p_{01}p_{11}$. Behind erasure with the survival probability $\eta$ Bob measures the qubits that survive and reports a no for a loss. This multiplies $p_{10}$ and the score of the state by $\eta$, and the condition becomes $(S-1)\,\eta z^2>p_{01}[p_{11}+(1-\eta)\,p_{10}]$. One pair thus suffices for every $\eta>0$. If Bob's $\ket0$ is also that of the filter $F$, that is, if the operator $\rho_{00}$ of the article is singular, $F$ multiplies $z^2$ by $r^2$ and $p_{01}p_{11}$ by $r^4$, so that two settings suffice for small $r$. The parties can exchange their roles. \qed

\subsection{The entangled part of a filtered pair}
\label{weightsec}

After erasure a fraction $\eta$ of the pairs is intact and the others are useless. A strong filter does not leave such a mixture. Write $\omega=(1-\ew)\sigma+\ew\chi$ with a separable state $\sigma$ and any state $\chi$ \cite{ls}. For a given entangled source of two qubits, every invertible filter on Bob's qubit, and every such decomposition
\begin{equation}
 \ew\geq\frac{C(\rho)^2}{4\det\rho_B},
 \label{weight}
\end{equation}
where $C$ is the concurrence \cite{wootters} and $\rho_B$ is Bob's reduced state of the source, which is nonsingular. Indeed, the concurrence is convex, vanishes for separable states, and is $2\sqrt{\det\psi_B}$ for a pure state $\psi$. The functions $\det\varrho$ and $\sqrt{\det\varrho}$ are concave on qubit states. Hence $C(\omega)\leq\ew C(\chi)\leq2\ew\sqrt{\det\chi_B}$ and $\det\omega_B\geq\ew\det\chi_B$, so that $C(\omega)^2\leq4\ew\det\omega_B$. Since $C(\omega)=|\det F|\,C(\rho)/Z$ \cite{vdd} and $\det\omega_B=|\det F|^2\det\rho_B/Z^2$, the filter drops out. \qed

For the source $\rho_v$ with $v>\frac13$ the bound is $\ew\geq[(3v-1)/2]^2$, for example $0.94$ for $v=0.98$. After erasure $N$ pairs are separable up to a weight of at most $N\eta$. If this is smaller than the bound, LOCC cannot turn them into even one filtered pair with certainty, so that an LHS model for erasure does not provide one for a filter.

\subsection{How often LOCC undoes a strong filter}
\label{branchsec}

\begin{statement}{Proposition S4 (Rare branches)}
Let the source be an entangled two-qubit state that is not exempt. (a) There is a constant $c$, which depends only on the source, such that for all $N$ and $r$ and every LOCC operation on $N$ filtered pairs the branches in which Bob can steer Alice have together a probability of at most $r^2\mathrm e^{c2^{NE}}$. (b) For every sufficiently large $N$ Bob can measure his $N$ qubits such that one of the results lets him steer Alice and has a probability of at least $c_N'r^2$, where $c_N'>0$ does not depend on $r$.
\end{statement}

\run{Proof of part (a)} This part contains Theorem~\ref{thheralded}(d) of the article. We use the symbols of its Appendixes~\ref{appstock} and \ref{appsplit}. In branch $k$ LOCC acts as $A_k\otimes B_k$, Alice's part can be left out, and $H_k=\FN B_k^\dagger B_k\FN$. Bob's operators $Q_j$ in this branch have the average $H_k/\Tr H_k$ in place of Eq.~(\ref{average}) of the article. Let $u_k$ and $u_k'$ be the weights of this operator outside $\ket{0\cdots0}$ and outside $V$, the span of strings with at most $\alpha N$ ones. In the proof of Lemma~\ref{leblock} and in Appendix~\ref{appstock} they take the place of $Nr^2$ and $2^Nr^{2\alpha N}$. For $w=u_k/\theta$ then $s+w\leq u_kL_1+u_k'L_2$ with
\begin{equation}
 L_1=\frac{2^K+2+8^K\varepsilon^{1-d_V}}\theta,\qquad L_2=\varepsilon^{-K-1} ,
 \label{branchweights}
\end{equation}
where the dimension $d_V$ of $V$ is an upper bound on all numbers $d'$. If $u_kL_1+u_k'L_2$ is at most $\tau_0=\delta/(16DK)$, Eq.~(\ref{likely}) of the article holds, and Bob cannot steer Alice in branch $k$. For a source of rank three an invertible filter of Alice's, which does not change whether Bob can steer her, first leads to Eq.~(\ref{rankthreen}) of the article. The argument then applies to both parts, because a transposition of $H_k$ changes neither $u_k$ nor $u_k'$.

For the original source the probability of branch $k$ is at most $Z^{-N}\Tr H_k\Tr A_k^\dagger A_k\rho_A^{\otimes N}$. If Bob can steer Alice in this branch, we may multiply this bound by $(u_kL_1+u_k'L_2)/\tau_0>1$. The numbers $u_k\Tr H_k$ and $u_k'\Tr H_k$ are at most $r^2\Tr B_k^\dagger B_k$ and $r^{2m}\Tr B_k^\dagger B_k$, where $m=\lfloor\alpha N\rfloor+1$ is the least number of ones in the strings outside $V$. Since $\sum_kA_k^\dagger A_k\otimes B_k^\dagger B_k\leq\id$, the branches in which Bob can steer Alice have together at most the probability
\begin{equation}
 \frac{2^N}{\tau_0Z^N}\bigl(r^2L_1+r^{2m}L_2\bigr)\leq r^2\,\mathrm e^{c_12^{NE}}+r^{2m}\,\mathrm e^{c_2N2^{NE}} .
 \label{branchsum}
\end{equation}
The constants $c_1$ and $c_2$ exist because $K<4\cdot2^{NE}$, because $Nd_V$ is at most a multiple of $2^{NE}$, and because the logarithms of $1/\varepsilon$, $1/\theta$, $1/\tau_0$, and $Z^{-N}$ are at most of order $N$. Let $N\geq2/\alpha$, so that $m-1\geq\alpha N/2$. If $\log(1/r)\geq(c_2/\alpha)\,2^{NE}$, the last term is at most $r^2$. Otherwise $r^2\mathrm e^{c2^{NE}}$ exceeds one for $c\geq2c_2/\alpha$. For the finitely many smaller $N$ the bound $m\geq1$ is enough. Some $c$ thus serves for all $N$ and $r$. For continuous records the sums become integrals. \qed

\run{Proof of part (b)} If the source does not have full rank, Alice adds a little white noise to her qubits, which preserves LHS models and leaves the source entangled. Choose a small $r_0$ at which the test of Appendix~\ref{appone} of the article shows steering, and let $L_0$ be the number of pairs in a block that has passed Alice's filter, without the pairs that failed. Bob announces only states of these $L_0$ qubits in which exactly one of them is in $\ket1$. Let $\mathcal Q$ project on the strings with this property. Suppose that for $r=r_0$ Bob could not steer Alice after he has found $\mathcal Q$ on $L_0$ filtered pairs. Alice's preparation succeeds for all of these pairs with a nonzero probability and preserves LHS models, the random phases commute with $\mathcal Q$, and with the other result Bob announces nothing in all settings. The blocks of the test would therefore have an LHS model, which is a contradiction. Since $\mathcal Q\FN=r\mathcal Q$, the state after the result $\mathcal Q$ does not depend on $r$. Bob thus can steer Alice after this result for every $r$. It has the probability $L_0t_0r^2/(1+t_0r^2)^{L_0}$ with $t_0=\langle1|\rho_B|1\rangle/\langle0|\rho_B|0\rangle$. In a block of $N\geq L_0$ pairs he uses $L_0$ of them. \qed

\subsection{One Werner pair behind any filter}
\label{onepairsec}

Appendix~\ref{appsplit} of the article uses the following statement. Without a filter it was known \cite{zhangw,renner}. The proof is independent of that in the companion Letter \cite{comp} and gives simple hidden states.

\begin{statement}{Proposition S5 (One filtered pair)}
Let a Werner pair with $v\leq\frac12$ pass Bob's invertible filter $F_B$ and leave Alice with the reduced operator $T$. Then $2\sqrt T\pr\lambda\sqrt T$ with uniformly random $\ket\lambda$ are hidden states for all his measurements.
\end{statement}

\run{Proof} First let a measurement $\{M_i\}$ behind the filter have finitely many outcomes. We may assume that the operators $F_B^\dagger M_iF_B=w_i\pr{n_i}$ have rank one, because outcomes can be merged. Up to complex conjugation and the common factor $1/\Tr F_B^\dagger F_B$, outcome $i$ prepares $w_i[v\pr{n_i}+\frac12(1-v)\id]$. The scale of $T$ does not matter below.

\run{Vectors} We write $\frac12(y_0\id+\vec y\cdot\vec\sigma)$ as the vector $Y=(y_0,\vec y)$ with $|Y|^2=y_0^2-\vec y^{\,2}$. Positive operators form the forward cone of Minkowski space, pure states lie on its boundary, and maps $Y\mapsto JYJ^\dagger$ with an invertible $J$ are Lorentz transformations up to a factor. For $X$ inside the cone let $\mathcal C(X)$ be the cone of all vectors with $|\vec y|\leq\frac12y_0$ in the rest frame of $X$. The vectors $Y_i=w_i(1,v\vec n_i)$ of the outcomes, with unit vectors $\vec n_i$, belong to $\mathcal C(X)$ for $X=(1,0)$. Their sum $T$ is the same for all measurements. The hidden states $\Lambda=2\sqrt T\pr\lambda\sqrt T$ add up to $T$. Since $J\sqrt T$ is $\sqrt{JTJ^\dagger}$ times a unitary operator, $J$ turns the hidden states for $T$ into those for $JTJ^\dagger$, and their directions are uniform in the rest frame of $T$. We show that they supply all $Y_i\in\mathcal C(X)$ with the sum $T$, for every $X$.

\run{A maximum} The tuples of vectors that the hidden states can supply form a compact convex set. By duality they include all these $Y_i$ if and only if $\sum_iA_i\cdot Y_i\leq f(T)$ for all linear $A_i$, where $f(T)$ is the integral of $\max_iA_i\cdot\Lambda$ over the hidden states. For fixed $A_i$ let $g(T)$ be the largest value of $\sum_iA_i\cdot Y_i$ for all $X$ and $Y_i\in\mathcal C(X)$ with the sum $T$. It is reached, because $T\in\mathcal C(X)$ restricts $X$ to a compact set of directions. Both functions are homogeneous of degree one. If $T$ approaches the boundary of the cone at fixed $T_0$, all $Y_i$ become parallel to $T$, and the excess of $g(T)$ over $\max_iA_i\cdot T\leq f(T)$ vanishes. Suppose that $g>f$ somewhere, and put $h(T)=T_0+|T|$. Then $(g-f)/h$, which is upper semicontinuous, has its largest value $\gamma>0$ at some $T$ inside the cone. We use the rest frame of this $T$ and the unit $|T|=1$. Then $g\leq\bar f=f+\gamma h$, with equality at $T$. For $(1,\vec x)$ in place of $T$ the hidden states, weighted with their traces, have the density $(1-\vec x^{\,2})^2/(1-\vec x\cdot\vec u)^3$ relative to a uniform distribution of their directions $\vec u$. (The trace contributes $(1-\vec x^{\,2})/(1-\vec x\cdot\vec u)$, the change of the directions the rest.) The best $i$ depends only on $\vec u$, so that derivatives of $f$ act on this smooth density. Its terms of second order, $6(\vec x\cdot\vec u)^2-2\vec x^{\,2}$, have zero Laplacian, while that of $|(1,\vec x)|$ is $-3$ and $T_0$ is linear in every frame. The second derivatives of $\bar f$ at $T$ thus form a matrix $H$ with $HT=0$ and negative trace.

Let $X$ and $Y_i$ belong to the value $g(T)$, with as few nonzero $Y_i$ as possible. These are linearly independent, because otherwise weight could be shifted between them until one vanishes. Let $L$ be the gradient of $\bar f$ at $T$, and $B_i=A_i-L$. If $X$ and $Y_i$ change with a parameter $t$ such that $Y_i(t)\in\mathcal C(X(t))$ and $\sum_iY_i(t)=T+tT'+O(t^2)$, then $g\leq\bar f$ gives
\begin{equation}
 \sum_iB_i\cdot Y_i(t)\leq\tfrac12t^2\,T'\cdot HT'+O(t^3) .
 \label{secondorder}
\end{equation}
Terms of order $t$ vanish on the left if both signs of $t$ are allowed. A change of the weight of $Y_i$, for example, gives $B_i\cdot Y_i=0$. We look for changes in three directions $T'\perp T$, orthogonal and of unit length in the Minkowski metric, whose coefficients of $t^2$ on the left have a nonnegative sum, contradicting the negative trace.

\run{One, two, or four outcomes} If four $Y_i$ are nonzero, the changes $(1+ta_i)Y_i$ allow every $T'$, and the left side vanishes. If only $Y_1=T$ is nonzero, $g(T)=A_1\cdot T\leq f(T)$, which contradicts $\gamma>0$. Let two be nonzero, $Y_1=(p_1,\vec w)$ and $Y_2=(p_2,-\vec w)$ with $p_1+p_2=1$. Their rapidities $\xi_i$, with $\tanh\xi_i=|\vec w|/p_i$, add up to at most $2\tanh^{-1}\frac12$, because relative to $X$ both are at most $\tanh^{-1}\frac12$. Since $\tanh$ is concave, $|\vec w|/(p_1p_2)=\tanh\xi_1+\tanh\xi_2\leq1$. The hidden states in a cap with the share $p_1$ add up to $(p_1,p_1p_2\vec e)$ with a unit vector $\vec e$. Such a cap mixed with a constant response supplies $Y_1$ and $Y_2$. Hence $g(T)\leq f(T)$, again a contradiction.

\run{Three outcomes} Let $Y_1,Y_2,Y_3$ span the space $V$, which contains $T$. We may project $X$ on $V$, because this reduces all rapidities. In the rest frame of $X$ let $Y_i=p_i(1,\vec y_i)$ with $|\vec y_i|\leq\frac12$, and let $\vec e$ be the unit vector perpendicular to $V$. For $Y\in\mathcal C(X)$ and $t>0$ we may add $tY$ to $Y_i$, so that $B_i\cdot Y\leq0$. With $B_i\cdot Y_i=0$ this means $B_i\cdot Y=\alpha_i(\vec n_i\cdot\vec y-\frac12y_0)$ with $\alpha_i\geq0$ and a unit vector $\vec n_i$ in the plane of the $\vec y_i$, where $\vec y_i=\frac12\vec n_i$ or $\alpha_i=0$. Put $q_i=\alpha_ip_i$, $q=\sum_iq_i$, and $p=\sum_ip_i$. If $q=0$, the left side of Eq.~\eqref{secondorder} vanishes, and weights and a boost along $\vec e$ reach every $T'$. Hence $q>0$.

A boost of $X$ and the $Y_i$ along $\vec e$ with rapidity $t/p$ gives $T'=\vec e$ and the left side $\frac12q[1-\cosh(t/p)]$ with coefficient $-q/(4p^2)$. Next we boost them along $\vec b$ in the plane, with the generator $G(y_0,\vec y)=(\vec b\cdot\vec y,y_0\vec b)$, and multiply $Y_i$ by $1+ta_i$. Since $\frac34t\sum_iq_i\vec n_i\cdot\vec b$ has to vanish, $\sum_iq_i\vec n_i=0$. Then $T'=GT+\sum_ia_iY_i\in V$ is arbitrary, with coefficient
\begin{equation}
 \tfrac34\sum_ia_iq_i\,\vec n_i\cdot\vec b-\tfrac14\sum_iq_i\bigl[\vec b^{\,2}-(\vec n_i\cdot\vec b)^2\bigr] .
 \label{boostterm}
\end{equation}
Let $\mathsf C$ be the covariance matrix of the $\vec y_i$ in this plane with the weights $p_i/p$ and the mean $\bar y$, and $\mathsf N$ the mean of the projectors on the $\vec n_i$ with the weights $q_i/q$. Since $\mathsf C$ is positive definite, $\Tr\mathsf C\leq\frac14$, and $\Tr\mathsf N=1$, the largest number $c$ with $\mathsf C\geq c\,\mathsf N$ obeys $0<c\leq\frac14$, and $\mathsf C\vec k=c\,\mathsf N\vec k$ for some unit vector $\vec k$. Take $\vec b=(8pcs/3q)\,\vec k$ with $s>0$, and put $k(Y)=\vec k\cdot(\vec y-\bar yy_0)$. Then $\frac34q_i\vec n_i\cdot\vec b=s\,k(Y_i)$. Indeed, both sides add up to zero. Multiplied by $\vec y_i$, which is $\frac12\vec n_i$ if $q_i>0$, they add up to $psc\,\mathsf N\vec k$ and $ps\,\mathsf C\vec k$, which are equal. Since the vectors $(1,\vec y_i)$ are linearly independent, the two sides agree for each $i$. The first sum in Eq.~\eqref{boostterm} is therefore $s\,k(T'-GT)$. With $\mu=1-(\vec k\cdot\bar y)^2\geq\frac34$ we find $k(GT)=(8p^2cs/3q)\,\mu$, and the term that is subtracted is at most $\frac14q\vec b^{\,2}=16p^2c^2s^2/(9q)$. Since $c\leq\frac14$ and $\frac23\mu+\frac19\leq\mu$, the coefficient is at least $s\,k(T')-s^2p^2\mu/q$. The functional $k$ vanishes at $T$ and has the length $\sqrt\mu$. For the unit vector $T'\perp T$ in $V$ that belongs to it, $s=q/(2p^2\sqrt\mu)$ gives $q/(4p^2)$, which compensates the first direction. In the third direction, which also lies in $V$, a change of the weights gives zero. The sum is thus nonnegative, a contradiction.

\run{Infinitely many outcomes} Let the outcomes form a standard Borel space, which we may take to be a compact metric space. Divide it into finitely many sets and choose a point in each of them. The responses for these sets give a joint distribution of the random $\lambda$ and the chosen points. If the diameters of the sets tend to zero, a subsequence of these distributions converges weakly. In the limit $\lambda$ is still uniformly distributed, and for every continuous function $f$ of the outcome $b$ the model yields the right operator $\int f(b)\,\sigma(db)$ on Alice's side, because the hidden states depend continuously on $\lambda$. This fixes $\sigma$, and the conditional distributions of $b$ for given $\lambda$ are the responses. \qed

\end{document}